\pdfoutput=1
\documentclass[11pt,letterpaper]{article}

\usepackage[margin=1in]{geometry}
\usepackage[T1]{fontenc}
\usepackage{lmodern}
\usepackage{microtype}
\usepackage[round,sort]{natbib}
\usepackage{amsmath,amssymb,amsthm,mathtools}
\usepackage{booktabs}
\usepackage{enumitem}
\usepackage{graphicx}
\usepackage{tikz}
\usetikzlibrary{calc,arrows.meta,positioning,decorations.pathmorphing,patterns}
\usepackage[hidelinks]{hyperref}
\usepackage[capitalize,noabbrev]{cleveref}

\newtheorem{theorem}{Theorem}
\newtheorem{lemma}{Lemma}
\newtheorem{corollary}[lemma]{Corollary}
\newtheorem{fact}{Fact}
\newtheorem{proposition}{Proposition}
\newtheorem{claim}{Claim}
\theoremstyle{definition}
\newtheorem{definition}{Definition}
\theoremstyle{remark}
\newtheorem{remark}{Remark}
\crefname{fact}{Fact}{Facts}
\crefname{proposition}{Proposition}{Propositions}
\crefname{claim}{Claim}{Claims}

\newenvironment{formalthm}[1]
  {\par\addvspace{\topsep}\noindent\textbf{Theorem~\ref{#1} (formal version).}\itshape\ }
  {\par\addvspace{\topsep}}

\newcommand{\RR}{\mathbb{R}}
\newcommand{\NN}{\mathbb{N}}
\newcommand{\EE}{\mathbb{E}}
\newcommand{\norm}[1]{\lVert #1\rVert}
\newcommand{\Norm}[1]{\bigl\lVert #1\bigr\rVert}
\newcommand{\ip}[2]{\langle #1,#2\rangle}
\newcommand{\Ip}[2]{\bigl\langle #1,\,#2\bigr\rangle}
\newcommand{\abs}[1]{\lvert #1\rvert}
\newcommand{\Abs}[1]{\bigl\lvert #1\bigr\rvert}
\newcommand{\rad}{\rho}
\newcommand{\bfun}{\beta}
\newcommand{\eps}{\varepsilon}
\newcommand{\cC}{\mathcal{C}}
\newcommand{\minpts}{\mathrm{MinPts}}
\newcommand{\polylog}{\operatorname{polylog}}

\newcommand{\stepname}[1]{\smallskip\noindent\textbf{#1}}
\newcommand{\K}{K}

\title{Euclidean Minimum Spanning Trees in Three Dimensions\\ in Near-Linear Time}
\author{%
  Kangke Cheng\textsuperscript{1,\dag}\\ {\small\texttt{ke314159@mail.ustc.edu.cn}}
  \and
  Guanlin Mo\textsuperscript{1,\dag}\\ {\small\texttt{moguanlin@mail.ustc.edu.cn}}
  \and
  Hu Ding\textsuperscript{1,*}\\ {\small\texttt{huding@ustc.edu.cn}}%
}
\date{\textsuperscript{1}University of Science and Technology of China, Hefei, China}

\begin{document}
\maketitle
\begingroup
\renewcommand{\thefootnote}{\fnsymbol{footnote}}%
\footnotetext[2]{These authors contributed equally to this work.}%
\footnotetext[1]{Corresponding author.}%
\endgroup

\begin{abstract}
A Euclidean minimum spanning tree (EMST) of a set of points is a minimum spanning tree of the complete graph on the points, with Euclidean distances as edge lengths; it is a classical object of computational geometry and the basis of single-linkage clustering.
In three dimensions, the fastest exact algorithms take about $n^{4/3}$ time; the exponent $4/3$ comes from a reduction to range searching and has not been improved since 1991.
We replace the range-searching queries by the endpoint test, a cheaper test that treats whole groups of points at once, and we show that it leaves only a near-linear amount of work.
The proof rests on the five-pair lemma, which shows that pairs of points at almost equal distances cannot be combined freely in $\mathbb{R}^3$.
We obtain the first exact algorithm for the EMST in three dimensions whose running time is near-linear: a Las Vegas algorithm with $O(n\,\mathrm{polylog}\,n)$ expected running time.
Near-linear bounds follow for exact single-linkage clustering, for exact DBSCAN with a constant value of MinPts, and for the decision version of the bichromatic closest pair problem in three dimensions, for which a running time of $o(n^{4/3})$ was believed to be impossible.
As a combinatorial consequence, among $n$ distinct red and blue points in $\mathbb{R}^3$ only $O(n\,\mathrm{polylog}\,n)$ red--blue pairs are at the smallest red--blue distance; the best previous bound was $O(n^{4/3})$.

\end{abstract}

\section{Introduction}\label{sec:intro}

A \emph{Euclidean minimum spanning tree} (EMST) of a finite set of points in $\RR^d$ is a minimum spanning tree of the complete graph on the points, where the length of an edge is the Euclidean distance between its endpoints.
Computing it is one of the oldest problems of computational geometry \citep{shamoshoey1975,yao1982,aesw1991,eppstein2000}.
The EMST is used to connect and to group points: it connects given terminals by direct wires of minimum total length \citep{loberman1957}, single-linkage clustering is read off from it \citep{gowerross1969}, and it is used in the reconstruction of surfaces from point clouds \citep{hoppe1992} and in the description of the distribution of galaxies in space \citep{barrow1985}.
In many of these applications the points lie in $\RR^3$.
Moreover, the complexity of the EMST problem is tied to that of other basic problems.
Up to polylogarithmic factors it equals the complexity of the \emph{bichromatic closest pair} (BCP) problem, which asks for a closest pair between a set of red points and a set of blue points \citep{aesw1991}, and computing the density-based clustering DBSCAN \citep{ester1996} exactly in $\RR^3$ is at least as hard as deciding whether some red point lies within a given distance of some blue point \citep{gantao2015}.

In the plane, an EMST can be computed in $O(n\log n)$ time, because it is a subgraph of the Delaunay triangulation, a planar graph with $O(n)$ edges \citep{shamoshoey1975}.
In $\RR^3$ the Delaunay triangulation can have $\Theta(n^2)$ edges, and this approach fails.
\Cref{tab:history} lists the main worst-case bounds for exact algorithms in three dimensions.
\citet{yao1982} gave the first subquadratic algorithm, \citet{aesw1991} obtained expected time $O(n^{4/3}\log^{4/3}n)$, and \citet{chanzheng2022} removed the logarithmic factor.
Thus the exponent $4/3$ has not been improved since 1991, although a spanning tree that is longer than an EMST by a factor of at most $1+\varepsilon$ can be computed in $O(n\log n)$ time for every fixed $\varepsilon>0$ \citep{callahankosaraju1993,aryamount2016}.
Whether an exact EMST in dimension $d\ge3$ can be computed in time close to $n\log n$ is Problem~5 of The Open Problems Project \citep{mitchellorourke2001}.

\begin{table}[t]
\caption{Exact algorithms for the EMST of $n$ points in $\RR^3$.}
\label{tab:history}
\centering
\small
\begin{tabular}{@{}ll@{}}
\toprule
Reference & Running time\\
\midrule
\citet{yao1982} & $O\bigl((n\log n)^{1.8}\bigr)$\\
\citet{aesw1991} & $O\bigl(n^{4/3}\log^{4/3}n\bigr)$ expected\\
\citet{chanzheng2022} & $O\bigl(n^{4/3}\bigr)$ expected\\
This paper (\cref{thm:main}) & $O\bigl(n\log^{25}n\bigr)$ expected\\
\bottomrule
\end{tabular}
\end{table}

Why has the exponent $4/3$ persisted?
The algorithms that achieve it reduce the problem to \emph{range searching}, in essentially three steps \citep{aesw1991,chan1999,chanzheng2022}.
First, every edge of an EMST is a closest pair between two suitably chosen subsets of the points, so that computing an EMST reduces to solving BCP for these subsets.
Second, BCP reduces to its decision version: given a set $R$ of red points, a set $B$ of blue points and a distance $r$, decide whether some pair $(x,y)\in R\times B$ satisfies $\norm{x-y}<r$.
Third, in the decision version every red point $x$ poses one query to the set of blue points: does the ball of radius $r$ around $x$ contain a point of $B$?
Answering many such queries on a fixed point set is the task of a range-searching data structure, which stores $B$ such that every possible ball can be queried quickly.
Hence computing an EMST of $n$ points is reduced, up to polylogarithmic factors, to answering $n$ ball queries on $n$ points.
A data structure for such queries answers each query faster if more time is spent on building it, and the exponent $4/3$ arises from balancing the two costs.
For a related problem, the detection of incidences between points and lines in the plane, the bound $n^{4/3}$ is conjectured to be optimal \citep[see][]{chanzheng2022}, and \citet{gantao2015} write that an algorithm with running time $o(n^{4/3})$ for the decision version of BCP in $\RR^3$ ``is widely believed to be impossible''.
The difficulty is therefore to decide whether a close red--blue pair exists without the help of range searching.

\begin{figure}[t]
\centering
\begin{tikzpicture}[x={(1cm,0cm)},y={(0.62cm,0.36cm)},z={(0cm,1cm)},scale=0.74,baseline=(lab.base),
  redpt/.style={circle,fill=red!75!black,inner sep=0pt,minimum size=3.2pt},
  bluept/.style={rectangle,fill=blue!75!black,inner sep=0pt,minimum size=3.2pt}]
  \fill[red!5] (-2.4,-2.2,0) -- (2.4,-2.2,0) -- (2.4,2.2,0) -- (-2.4,2.2,0) -- cycle;
  \draw[red!35] (-2.4,-2.2,0) -- (2.4,-2.2,0) -- (2.4,2.2,0) -- (-2.4,2.2,0) -- cycle;
  \fill[blue!5] (-2.4,-2.2,3) -- (2.4,-2.2,3) -- (2.4,2.2,3) -- (-2.4,2.2,3) -- cycle;
  \draw[blue!35] (-2.4,-2.2,3) -- (2.4,-2.2,3) -- (2.4,2.2,3) -- (-2.4,2.2,3) -- cycle;
  \coordinate (p1) at (-1.80,0.10,0);  \coordinate (p2) at (-1.35,-0.08,0);
  \coordinate (p3) at (-0.90,0.08,0);  \coordinate (p4) at (-0.45,-0.10,0);
  \coordinate (p5) at (0.00,0.04,0);   \coordinate (p6) at (0.45,0.10,0);
  \coordinate (p7) at (0.90,-0.08,0);  \coordinate (p8) at (1.35,0.08,0);
  \coordinate (p9) at (1.80,-0.05,0);
  \foreach \a/\b in {1/3,4/6,7/9} {\draw[red!22,line width=7pt,line cap=round] (p\a)--(p\b);}
  \draw[red!60!black,line width=0.3pt] (p1)--(p2)--(p3)--(p4)--(p5)--(p6)--(p7)--(p8)--(p9);
  \coordinate (q1) at (0.07,-1.80,3);  \coordinate (q2) at (-0.07,-1.35,3);
  \coordinate (q3) at (0.06,-0.90,3);  \coordinate (q4) at (-0.06,-0.45,3);
  \coordinate (q5) at (0.04,0.00,3);   \coordinate (q6) at (-0.07,0.45,3);
  \coordinate (q7) at (0.06,0.90,3);   \coordinate (q8) at (-0.05,1.35,3);
  \coordinate (q9) at (0.06,1.80,3);
  \foreach \a/\b in {1/3,4/6,7/9} {\draw[blue!20,line width=7pt,line cap=round] (q\a)--(q\b);}
  \draw[blue!60!black,line width=0.3pt] (q1)--(q2)--(q3)--(q4)--(q5)--(q6)--(q7)--(q8)--(q9);
  \draw[line width=0.6pt] (p5)--(q5);
  \fill[white] (-1.75,0,1.33) rectangle (1.75,0,1.63);
  \draw[black!55,line width=0.4pt,decorate,decoration={snake,amplitude=0.7pt,segment length=6pt}] (-1.75,0,1.33) -- (1.75,0,1.33);
  \draw[black!55,line width=0.4pt,decorate,decoration={snake,amplitude=0.7pt,segment length=6pt}] (-1.75,0,1.63) -- (1.75,0,1.63);
  \foreach \i in {1,...,9} {\node[redpt] at (p\i) {};}
  \foreach \i in {1,...,9} {\node[bluept] at (q\i) {};}
  \draw[-{Stealth[length=5pt]},red!60!black,line width=0.7pt] (-2.2,-1.7,0) -- (-1.2,-1.7,0) node[right,font=\small,inner sep=1.5pt] {$e_1$};
  \draw[-{Stealth[length=5pt]},blue!60!black,line width=0.7pt] (-2.1,-1.9,3) -- (-2.1,-0.6,3) node[above,font=\small,inner sep=1.5pt] {$e_2$};
  \draw[-{Stealth[length=5pt]},black!70,line width=0.7pt] (3.15,0,0.95) -- (3.15,0,2.15) node[right,font=\small,inner sep=2pt,pos=0.6] {$e_3$};
  \node[font=\footnotesize,red!60!black,anchor=west] at (0.3,1.05,0) {red chain};
  \node[font=\footnotesize,blue!60!black,anchor=west] at (0.75,-0.55,3) {blue chain};
  \node[font=\small] (lab) at (0,-2.2,-0.75) {(a)};
\end{tikzpicture}%
\hspace{0.25cm}%
\begin{tikzpicture}[x={(1cm,0cm)},y={(0.62cm,0.36cm)},z={(0cm,1cm)},scale=0.74,baseline=(lab.base),
  bigred/.style={circle,fill=red!75!black,draw=black,line width=0.4pt,inner sep=0pt,minimum size=5pt},
  bigblue/.style={rectangle,fill=blue!75!black,draw=black,line width=0.4pt,inner sep=0pt,minimum size=5pt}]
  \fill[red!5] (-2.4,-2.2,0) -- (2.4,-2.2,0) -- (2.4,2.2,0) -- (-2.4,2.2,0) -- cycle;
  \draw[red!35] (-2.4,-2.2,0) -- (2.4,-2.2,0) -- (2.4,2.2,0) -- (-2.4,2.2,0) -- cycle;
  \fill[blue!5] (-2.4,-2.2,3) -- (2.4,-2.2,3) -- (2.4,2.2,3) -- (-2.4,2.2,3) -- cycle;
  \draw[blue!35] (-2.4,-2.2,3) -- (2.4,-2.2,3) -- (2.4,2.2,3) -- (-2.4,2.2,3) -- cycle;
  \coordinate (x0) at (-1.70,0.00,0);
  \coordinate (x1) at (1.00,0.00,0);
  \coordinate (x2) at (1.54,0.00,0);
  \coordinate (y0) at (0.00,-1.70,3);
  \coordinate (y1) at (0.00,0.90,3);
  \coordinate (y2) at (0.00,1.42,3);
  \draw[red!60!black,line width=0.3pt] (-2.15,0,0) -- (2.15,0,0);
  \draw[blue!60!black,line width=0.3pt] (0,-2.05,3) -- (0,2.05,3);
  \draw[line width=0.7pt] (x0)--(y0);
  \draw[line width=0.7pt] (x1)--(y0);
  \draw[line width=0.7pt] (x0)--(y1);
  \draw[line width=0.7pt] (x2)--(y1);
  \draw[line width=0.7pt] (x1)--(y2);
  \draw[line width=1.0pt,dash pattern=on 3pt off 2.2pt] (x2)--(y2);
  \node[bigred,label={[font=\small,inner sep=2.5pt]below:$x_0$}] at (x0) {};
  \node[bigred,label={[font=\small,inner sep=2.5pt]below left:$x_1$}] at (x1) {};
  \node[bigred,label={[font=\small,inner sep=2.5pt]below right:$x_2$}] at (x2) {};
  \node[bigblue,label={[font=\small,inner sep=2.5pt]left:$y_0$}] at (y0) {};
  \node[bigblue,label={[font=\small,inner sep=2.5pt]left:$y_1$}] at (y1) {};
  \node[bigblue,label={[font=\small,inner sep=2.5pt]right:$y_2$}] at (y2) {};
  \node[font=\small] (lab) at (0,-2.2,-0.75) {(b)};
\end{tikzpicture}%
\hspace{0.45cm}%
\begin{tikzpicture}[scale=0.8,baseline=(lab.base)]
  \draw[black!45,step=1] (0,0) grid (3,3);
  \draw[line width=0.6pt] (0,0) rectangle (3,3);
  \foreach \j/\n in {1/0,2/1,3/2} {\node[font=\small] at (\j-0.5,3.36) {$y_\n$};}
  \node[font=\small] at (-0.42,2.5) {$x_0$};
  \node[font=\small] at (-0.42,1.5) {$x_1$};
  \node[font=\small] at (-0.42,0.5) {$x_2$};
  \draw[black!40,line width=2.2pt,line cap=round] (1.5,0.5) .. controls (2.12,1.1) and (2.12,1.9) .. (1.5,2.5);
  \draw[black!40,line width=2.2pt,line cap=round] (1.5,2.5) -- (0.5,2.5);
  \draw[black!40,line width=2.2pt,line cap=round] (0.5,2.5) -- (0.5,1.5);
  \draw[black!40,line width=2.2pt,line cap=round] (0.5,1.5) .. controls (1.1,0.88) and (1.9,0.88) .. (2.5,1.5);
  \fill (0.5,2.5) circle (4.2pt);
  \fill (1.5,2.5) circle (4.2pt);
  \fill (0.5,1.5) circle (4.2pt);
  \fill (2.5,1.5) circle (4.2pt);
  \fill (1.5,0.5) circle (4.2pt);
  \draw[line width=0.8pt] (2.28,0.28) -- (2.72,0.72);
  \draw[line width=0.8pt] (2.28,0.72) -- (2.72,0.28);
  \node[font=\small] (lab) at (1.5,-1.35) {(c)};
\end{tikzpicture}
\caption{(a) Crossed chains. The red points advance roughly in a direction $e_1$, the blue points roughly in a direction $e_2$, and $e_1$ and $e_2$ are perpendicular to each other and to the direction $e_3$ from the red to the blue points. The shaded bands are groups of consecutive points, and the black segment is one red--blue pair. The drawing is not to scale: the two chains are much farther apart than they are long (the wavy lines mark the omitted part), so that all red--blue distances are nearly equal, and the chains deviate much less from straight lines than in the drawing.
(b) The five-pair lemma. The red points $x_1$ and $x_2$ lie on the same side of $x_0$, at almost the same distance from it, and so do $y_1$ and $y_2$ with respect to $y_0$; the drawing exaggerates the difference of the two distances. If the five pairs that are drawn as solid segments belong to a marking, the distances from $x_0$ to $x_1$ and from $y_0$ to $y_1$ are small compared with $r$, and the marking contains further pairs close to three of the five, then the sixth pair $(x_2,y_2)$ (dashed) is closer than $r$.
(c) The same six points as a table of the nine red--blue pairs. The five pairs of the marking are the black entries. They form a zigzag (gray): each of them shares a row or a column with the next one. The crossed entry is the pair that is forced to be closer than $r$.}
\label{fig:lemma}
\end{figure}
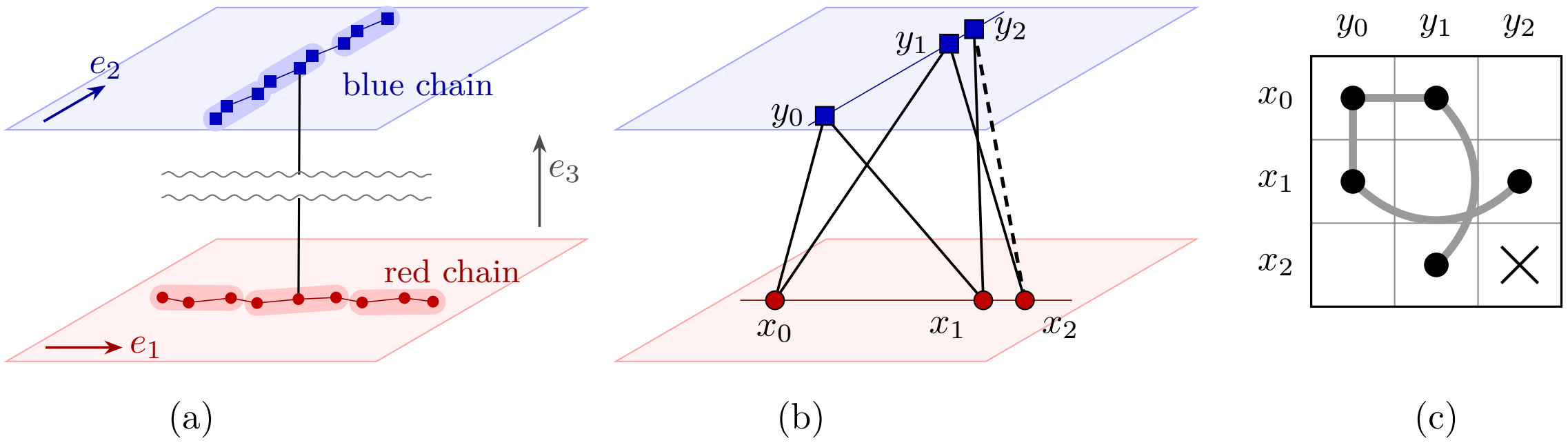

Our key insight is that the ball queries can be replaced by a cheaper test that treats whole groups of points at once: the test leaves some pairs of points undecided, but all of them together cause only a near-linear amount of additional work.
We arrange the red points in a sequence and the blue points in a sequence (\cref{sec:results} describes how), and we cut each sequence into \emph{groups} of consecutive points.
We replace the condition $\norm{x-y}\ge r$ by a slightly stronger condition, which we call the \emph{endpoint test}; it is chosen such that the red points of one group can be tested against the blue points of another group in bulk.
A pair that passes the test is at distance at least $r$ and needs no further attention.
When no red--blue pair is closer than $r$, a pair that fails the test is \emph{nearly tight}: its squared distance exceeds $r^2$ by less than a small tolerance, which is determined by the positions of the two points in their groups.
There can be many nearly tight pairs, so the algorithm does not inspect the failing pairs one by one; it only finds a set of points that contains a point of every failing pair, and it continues with these points and smaller groups.
When no red--blue pair is closer than $r$, the running time of this procedure is governed by the size of a \emph{marking}, that is, a set of nearly tight pairs in which no two pairs between the same two groups share a point.
Our main technical contribution is to prove that in this case every marking on $m$ points has only $O(m\polylog m)$ pairs, unless $r$ is \emph{trivially small}, that is, smaller than all red--blue distances merely because the red points are far from the blue points.
At the heart of the proof is the \emph{five-pair lemma}: in $\RR^3$, five pairs of a marking among three red and three blue points, in a certain position and with further pairs of the marking nearby, force a sixth pair to be closer than $r$ (\cref{fig:lemma}).

\subsection{Our Results}\label{sec:results}

Our main result is the first exact algorithm for the EMST in three dimensions whose running time is near-linear, that is, $O(n\polylog n)$.

\begin{theorem}\label{thm:main}
There is a Las Vegas algorithm that computes a Euclidean minimum spanning tree of any $n$ points in $\RR^3$ in $O\bigl(n\log^{25}n\bigr)$ expected time.
\end{theorem}

A Las Vegas algorithm always returns a correct answer, and only its running time is random; our model of computation is the real RAM (\cref{sec:prelim}).
The input may be degenerate: points may coincide, and distances may be equal.
We have made no attempt to optimize the exponent of the logarithm or the constant factor, which is very large; the end of \cref{sec:reductions} shows where the exponent comes from.
For $d=3$, \cref{thm:main} answers Problem~5 of The Open Problems Project up to polylogarithmic factors.

The proof of \cref{thm:main} has two parts: the running time of the algorithm is governed by the size of markings, and markings are small.
We state the two parts informally here; \cref{sec:prelim} contains the formal statements under the same numbers.

\begin{theorem}[informal]\label{thm:alg}
Suppose that, for a constant $a\ge0$, every marking on $m$ points in $\RR^3$ has $O(m\log^am)$ pairs when no red--blue pair is closer than $r$ and $r$ is not trivially small.
Then there is a Las Vegas algorithm that computes an EMST of $n$ points in $\RR^3$ in $O\bigl(n\log^{a+7}n\bigr)$ expected time.
\end{theorem}

\begin{theorem}[informal]\label{thm:count}
In $\RR^3$, every marking on $m$ points has $O(m\log^{18}m)$ pairs when no red--blue pair is closer than $r$ and $r$ is not trivially small.
\end{theorem}

\Cref{thm:main} follows by taking $a=18$ in \cref{thm:alg}.
Since \cref{thm:alg} holds for every $a$, any improvement of the exponent in \cref{thm:count} immediately yields a faster algorithm.

\Cref{thm:main} also yields exact algorithms with near-linear expected running time for BCP and its decision version, for single-linkage clustering, and for DBSCAN with a constant value of its parameter $\minpts$ in $\RR^3$ (\cref{cor:clustering} in \cref{sec:reductions}).
In particular, the decision version of BCP in $\RR^3$ can be solved in $O(n\polylog n)$ expected time, although a running time of $o(n^{4/3})$ was believed to be impossible \citep{gantao2015}.

\Cref{thm:count} and one of our reductions also have a consequence that does not involve algorithms: among $n$ distinct points in $\RR^3$, each colored red or blue, only $O(n\log^{20}n)$ pairs of a red and a blue point are at the smallest distance between a red and a blue point (\cref{cor:count} in \cref{sec:reductions}).
The best previous bound was $O(n^{4/3})$ \citep{edelsbrunnersharir1990}, and \citet{edelsbrunnerpach2026} stated the determination of the largest number of such pairs as an open problem.

In the rest of this subsection we describe the algorithm and the two parts of the proof.

\stepname{From the EMST to crossed chains.}
As in earlier work \citep{aesw1991,callahankosaraju1993,krznaric1997}, we first reduce the EMST problem to BCP on \emph{well-separated pairs} \citep{callahankosaraju1995}: we compute pairs $(R_i,B_i)$ of subsets of the input such that the red set $R_i$ and the blue set $B_i$ are far apart compared with their diameters and such that closest red--blue pairs of all pairs $(R_i,B_i)$ together contain an EMST.
As in the reduction of \citet{krznaric1997}, no logarithmic factor is lost in this step: the sizes $|R_i|+|B_i|$ sum to $O(n)$.
Our first new step reduces BCP on a well-separated pair to BCP on \emph{crossed chains}.
In crossed chains the points are, in addition, lined up: the red points form a sequence that advances roughly in one direction, the blue points form a sequence that advances roughly in another direction, and the two directions are perpendicular to each other and to the direction from the red points to the blue points, which is almost the same for all pairs because the two sets are far apart.
The two chains are like the two bars of a cross that are drawn on two parallel sheets of paper (\cref{fig:lemma}a).
This step is based on two subdivisions of a plane between the two sets, one for each color, which tell which red and which blue points can form a closest pair; it costs only polylogarithmic factors and isolates the hard core of the problem (\cref{sec:reductions}).
Finally, BCP on crossed chains reduces to its decision version by a variant of the randomized optimization technique of \citet{chan1999}; in our variant, a decision that takes too long is stopped and replaced by a recursive call, so that the decision algorithm has to be fast only when the answer is ``no''.

\stepname{The endpoint test.}
It remains to solve the decision problem on crossed chains.
Our algorithm cuts both chains into groups of consecutive points and compares the red points of one group with the blue points of another.
For a fixed red point $x$, the exact condition $\norm{x-y}\ge r$ is a linear condition on the point $(y,\norm{y}^2)\in\RR^4$, so that a ball query is a halfspace query in $\RR^4$ in disguise; this is why range searching is expensive here.
The endpoint test asks for slightly more: $\norm{x-y}^2$ has to exceed $r^2$ by an amount that is determined by the endpoints of the two groups, namely by the distances from $x$ and from $y$ to the nearest endpoint of their own group and by the distance between these two endpoints.
With this choice, the question whether $x$ fails the test against some blue point of a set becomes a query to the \emph{lower envelope} of planes in $\RR^3$, that is, the question which of several affine functions is smallest at a given point of $\RR^2$; classical methods answer such queries in logarithmic time \citep{preparatahong1977,kirkpatrick1983}.
When no red--blue pair is closer than $r$, the amount by which the test asks for more is at most the tolerance, and this is why every failing pair is then nearly tight.
With $O(\log n)$ rounds of such queries against random samples, the algorithm finds a set of points that contains a point of every failing pair, and it tests each of these points again, against the two halves of the other group.
As the groups shrink, so does the tolerance, and for a group that consists of a single point the test is exact.
When no pair is closer than $r$, the points that are found in this way are charged to markings: for all pairs of groups that arise after $i$ halvings of the red chain and $j$ halvings of the blue chain, their expected number is at most seven times the size of one marking, and this is how markings govern the running time (\cref{sec:decision}).

\stepname{The five-pair lemma.}
Why are markings small?
The pairs of a marking are pairs of points at distance almost exactly $r$, and in $\RR^3$ such pairs cannot be combined freely.
The five-pair lemma makes this precise for three red and three blue points of crossed chains (\cref{fig:lemma}b).
Suppose that five of the nine red--blue pairs among them belong to a marking and form the zigzag shown in the figure, that the steps of the zigzag along the two chains are short compared with $r$, that the two red steps have almost the same length, and that the same holds for the two blue steps.
Then, provided that the marking contains further pairs that are much closer to three of the five than the steps are long, the sixth pair of the figure is closer than $r$.
Hence this configuration does not occur in a marking when no red--blue pair is closer than $r$.
The proof expands the squared distances exactly, and it uses that the directions perpendicular to the line through a red and a blue point form a plane; this is one of the places where the dimension enters.
The rest of the proof of \cref{thm:count} is a counting argument that turns this local obstruction into the bound $O(m\log^{18}m)$ on the size of a marking; it is outlined in \cref{sec:lemmatothm} and carried out in \cref{app:counting}.

\subsection{Related Work}\label{sec:related}

\Cref{thm:main} contradicts no known lower bound.
For the detection of incidences between points and lines in the plane, \citet{erickson1996} proved the lower bound $\Omega(n^{4/3})$ for a restricted class of algorithms; this bound concerns a different problem.
In dimension $d\ge5$, an algorithm with running time $o(n^{4/3})$ for the decision version of BCP would yield such an algorithm for that problem, whereas for $d=3$ the hardness was only a belief \citep{gantao2015}.
Practical algorithms for the EMST \citep{march2010,wang2021} are fast on typical data, but they do not improve the worst-case bounds of \cref{tab:history}.
Further related work is discussed in \cref{app:related}.

\section{Preliminaries and Overview}\label{sec:prelim}

This section makes the outline of \cref{sec:results} precise: it fixes the objects that the proof works with, states \cref{thm:alg,thm:count} formally, and derives \cref{thm:main} from them.

\stepname{Conventions.}
Throughout, $\log$ is the binary logarithm, $\NN=\{1,2,\dots\}$, all points lie in $\RR^3$, $\ip{\cdot}{\cdot}$ is the standard inner product, and $\norm{\cdot}$ is the Euclidean norm.
In proofs we measure sizes by the function $\K(u)=\lceil\log(2u)\rceil$, which, unlike $\log u$, is at least $1$ for every $u\ge1$; it is an integer, and $\K(u)=O(\log u)$ for $u\ge2$.
In the statements of running times, every logarithm is understood to be at least $1$.
Our model of computation is the real RAM: arithmetic operations and comparisons of real numbers take unit time, and an algorithm may draw independent fair random bits.
Our algorithms use no other operations on real numbers; square roots and unit vectors occur only in the analysis.
The expected running time of a Las Vegas algorithm is taken over its random bits, for a fixed input.
The $n$ input points of \cref{thm:main} are arbitrary: points may coincide, distances may be equal, and no general position is assumed.
We denote red points by $x$, blue points by $y$, and points of either color by $z$.

\stepname{The four steps.}
The proof of \cref{thm:main} follows the outline of \cref{sec:results}.
The first three steps are reductions, and they are carried out in \cref{sec:reductions}: the EMST problem reduces to BCP on separated pairs (\cref{lem:wspd}), BCP on a separated pair reduces to BCP on crossed chains (\cref{lem:cover}), and BCP on crossed chains reduces to the decision whether some red--blue pair is closer than a given distance (\cref{lem:opt}).
The fourth step is the algorithm for this decision (\cref{lem:decision} in \cref{sec:decision}).
Its running time is governed by the size of markings, and \cref{sec:lemma} bounds this size.
The rest of this section defines separated pairs, crossed chains and markings.

\stepname{Separated pairs.}
The reduction of the EMST problem leads to pairs of point sets of the following kind.

\begin{definition}[separated pair]\label{def:separated}
A \emph{separated pair} $(R,B)$ consists of two nonempty finite sets of points, the \emph{red} points $R$ and the \emph{blue} points $B$, together with two closed axis-parallel cubes of the same side length $s>0$, one containing $R$ and the other containing $B$, whose centers are at distance greater than $10^4s$.
The \emph{size} of the pair is $|R|+|B|$.
A \emph{closest red--blue pair} is a pair $(x,y)\in R\times B$ that minimizes $\norm{x-y}$.
\end{definition}

Separated pairs are the well-separated pairs of \cref{sec:results} in the form that we use: the two sets lie in cubes of the same size, and the distance between the cubes is larger than their side length by a fixed large factor.

\stepname{Crossed chains.}
The endpoint test and the five-pair lemma need the points to be lined up as described in \cref{sec:results} and shown in \cref{fig:lemma}a: the red points advance roughly in one direction, the blue points advance roughly in a second direction, and these two directions are perpendicular to each other and to the direction from the red points to the blue points.

\begin{definition}[crossed chains]\label{def:chains}
Let $R$ and $B$ be nonempty finite sets of points, each with a linear order, together with two closed axis-parallel cubes of the same side length $s>0$, one containing $R$ and the other containing $B$, whose centers are at distance greater than $16s$.
They form \emph{crossed chains} if there are orthonormal vectors $e_1,e_2,e_3$ such that
\begin{align*}
\Norm{\frac{x''-x'}{\norm{x''-x'}}-e_1}&\le0.05
&&\text{whenever $x'$ precedes $x''$ in $R$,}\\
\Norm{\frac{y''-y'}{\norm{y''-y'}}-e_2}&\le0.05
&&\text{whenever $y'$ precedes $y''$ in $B$, and}\\
\Norm{\frac{y-x}{\norm{y-x}}-e_3}&\le0.11
&&\text{for all $x\in R$ and $y\in B$.}
\end{align*}
We call $R$ and $B$ with their orders the \emph{red chain} and the \emph{blue chain}, and $|R|+|B|$ is the \emph{size} of the crossed chains.
The two cubes are part of the crossed chains.
\end{definition}

The numerical constants of \cref{def:separated,def:chains} are chosen for convenience and are not optimized: the arguments of \cref{sec:decision,sec:lemma} work for chains that deviate little from three perpendicular directions and whose cubes are at a distance of at least $16s$, and the reduction to crossed chains needs the larger distance of \cref{def:separated}.

If $z'$ precedes $z''$ in a chain, we call the vector $z''-z'$ a \emph{forward chord} of the chain.
We use two immediate consequences of \cref{def:chains}.
First, if we delete points from the two chains such that both remain nonempty, and keep the orders and the cubes, the remaining points again form crossed chains; we call them \emph{subchains}.
Second, the unit vectors in the directions of two forward chords $u$ and $v$ of the same chain are at distance at most $0.1$ from each other, so that
\begin{equation}\label{eq:chords}
\ip{u}{v}\ \ge\ \bigl(1-0.1^2/2\bigr)\norm{u}\,\norm{v}\ =\ 0.995\,\norm{u}\,\norm{v}.
\end{equation}

\stepname{Nearly tight pairs and markings.}
Consider the decision problem on crossed chains for a distance $r$.
We work with squared distances and call $T=r^2$ the \emph{threshold}; a pair $(x,y)$ is \emph{closer than the threshold} if $\norm{x-y}^2<T$.
The algorithm of \cref{sec:decision} cuts the two chains into the groups of consecutive points of \cref{sec:intro}, which we call intervals, and the tolerance of a nearly tight pair depends on the intervals that contain its two points.

\begin{definition}[intervals, radius, cells]\label{def:intervals}
An \emph{interval} of a chain is a nonempty set of consecutive points of the chain.
Suppose that each of the two chains is partitioned into intervals.
The first and the last point of an interval are its \emph{endpoints}.
For a point $z$ of either chain, let $\underline z$ and $\overline z$ be the first and the last point of the interval that contains $z$.
The \emph{radius} of $z$ is
\[
\rad(z)=\min\bigl\{\norm{z-\underline z},\ \norm{z-\overline z}\bigr\}.
\]
A \emph{cell} is a product $I\times J$ of an interval $I$ of the partition of the red chain and an interval $J$ of the partition of the blue chain.
\end{definition}

\begin{figure}[t]
\centering
\begin{tikzpicture}[scale=0.92,
  pt/.style={circle,fill=black,inner sep=0pt,minimum size=3.2pt}]
  \coordinate (z1) at (0.00,0.10);  \coordinate (z2) at (0.42,0.24);
  \coordinate (z3) at (0.80,0.14);  \coordinate (z4) at (1.22,0.30);
  \coordinate (z5) at (1.66,0.20);  \coordinate (z6) at (2.24,0.46);
  \coordinate (z7) at (2.70,0.32);  \coordinate (z8) at (3.08,0.46);
  \coordinate (z9) at (3.55,0.36);  \coordinate (z10) at (3.95,0.52);
  \draw[black!45,line width=0.3pt] (z1)--(z2)--(z3)--(z4)--(z5)--(z6)--(z7)--(z8)--(z9)--(z10);
  \foreach \i in {1,...,10} {\node[pt] at (z\i) {};}
  \draw[line width=0.5pt] (-0.12,-0.18) -- (-0.12,-0.28) -- (1.32,-0.28) -- (1.32,-0.18);
  \draw[line width=0.5pt] (1.58,-0.18) -- (1.58,-0.28) -- (3.17,-0.28) -- (3.17,-0.18);
  \draw[line width=0.5pt] (3.43,-0.18) -- (3.43,-0.28) -- (4.07,-0.28) -- (4.07,-0.18);
  \node[font=\scriptsize] at (2.37,-0.52) {interval of $z$};
  \node[font=\small,above=1.5pt] at (z5) {$\underline z$};
  \node[font=\small,above=1.5pt] at (z6) {$z$};
  \node[font=\small,above=1.5pt] at (z8) {$\overline z$};
  \draw[{Stealth[length=3pt]}-{Stealth[length=3pt]},line width=0.5pt] ($(z5)+(0.07,-0.13)$) -- node[below right=-1pt and -4pt,font=\scriptsize,inner sep=1.5pt] {$\rad(z)$} ($(z6)+(0.07,-0.13)$);
\end{tikzpicture}%
\hspace{0.45cm}%
\begin{tikzpicture}[x=0.2cm,y=0.2cm,baseline={(0,-0.55cm)}]
  \fill[black!12] (4,4) rectangle (9,8);
  \draw[black!35,line width=0.2pt,step=1] (0,0) grid (13,13);
  \draw[line width=0.7pt] (0,0) rectangle (13,13);
  \foreach \x in {4,9} {\draw[line width=0.7pt] (\x,0) -- (\x,13);}
  \foreach \y in {4,8} {\draw[line width=0.7pt] (0,\y) -- (13,\y);}
  \foreach \r/\c in {2/3,4/2,2/7,3/6,3/12,7/2,7/7,8/6,8/11,11/3,12/8,11/12,12/11} {\fill (\c-0.5,13.5-\r) circle (1.5pt);}
  \node[font=\scriptsize,rotate=90] at (-1.2,6.5) {red chain};
  \node[font=\scriptsize] at (6.5,14.2) {blue chain};
  \node[font=\scriptsize,anchor=west] at (13.5,6) {cell};
  \draw[line width=0.3pt] (13.6,6) -- (9.05,6);
\end{tikzpicture}
\caption{Left: a chain that is partitioned into intervals (the bends of the chain are exaggerated). The radius $\rad(z)$ is the distance from $z$ to the nearer of the two endpoints $\underline z$ and $\overline z$ of its interval.
Right: a marking, drawn as a table whose rows are the red points and whose columns are the blue points, in the order of the chains. Thick lines separate the intervals, and the rectangles between them are the cells. The black entries are the pairs of the marking. No two of them in the same cell share a row or a column, whereas two of them in different cells may do so, as in the second row. The endpoints of an interval have radius $0$ and belong to no nearly tight pair, so that no entry lies in the first or the last row or column of a cell.}
\label{fig:intervals}
\end{figure}
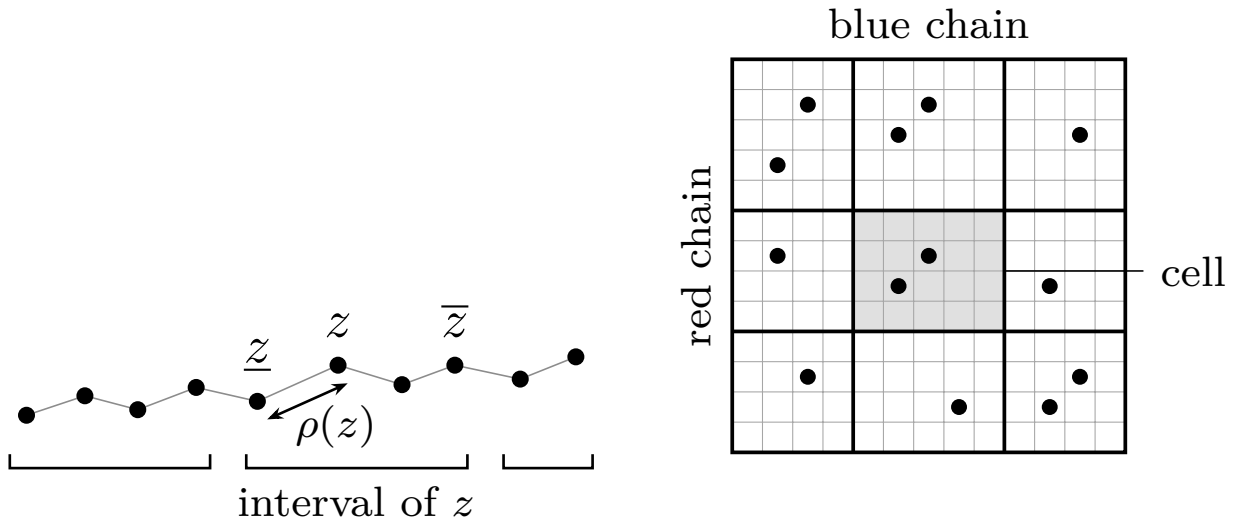

\Cref{fig:intervals} (left) illustrates the radius.
The endpoints of an interval have radius $0$.
The proof of \cref{thm:count} uses the partitions and the radius only through \cref{def:marking} below and the following inequality.

\begin{fact}\label{fact:radius}
If $z$ and $z'$ lie in different intervals of the same chain, then $\rad(z)\le\norm{z-z'}$ and $\rad(z')\le\norm{z-z'}$.
\end{fact}

\begin{proof}
Let $z$ precede $z'$, and let $w=\overline z$ be the last point of the interval of $z$, so that $w$ precedes $z'$.
Then $z'-z=(w-z)+(z'-w)$.
The second summand is a forward chord, and the first summand is a forward chord or zero, so that their inner product is nonnegative by \eqref{eq:chords}.
Hence $\norm{z'-z}\ge\norm{w-z}\ge\rad(z)$.
The inequality for $z'$ follows in the same way with the first point of the interval of $z'$.
\end{proof}

A pair is nearly tight if its squared distance is at least the threshold and exceeds the threshold by less than a tolerance that is determined by the two radii; the shorter the intervals, the smaller the tolerance.

\begin{definition}[nearly tight pairs and markings]\label{def:marking}
Fix a threshold $T>0$ and partitions of the two chains into intervals.
A pair $(x,y)\in R\times B$ is \emph{nearly tight} if
\[
0\ \le\ \norm{x-y}^2-T\ <\ \frac{\rad(x)^2\,\rad(y)^2}{2T}.
\]
We call the right-hand side the \emph{tolerance} of the pair.
A \emph{marking} is a set $M$ of nearly tight pairs such that no two pairs of $M$ in the same cell share a point.
\end{definition}

\Cref{fig:intervals} (right) shows a marking.
A pair that contains an endpoint of an interval has tolerance $0$ and is never nearly tight.
The condition on shared points is what keeps markings small: nearly tight pairs alone can be numerous, and in a single cell a constant fraction of all pairs can be nearly tight (\cref{rem:manytight} in \cref{app:decision}).
Our algorithm does not compute markings; they are a device of its analysis.
We show in \cref{sec:decision} that, when no red--blue pair is closer than the threshold, the running time of the decision on crossed chains of size $m$ is governed by the sizes of $O(\log^2m)$ markings: the algorithm halves the intervals repeatedly, and there is one marking for every pair of a number of halvings of the red chain and a number of halvings of the blue chain.

\stepname{The largest size of a marking.}
We bound the size of a marking under two conditions.
First, no red--blue pair is closer than the threshold.
Second, the threshold is not trivially small: the tolerance grows without bound as $T$ decreases, and for very small $T$ there are markings with a quadratic number of pairs.
The algorithm never uses such thresholds.
We therefore measure the size of markings as follows.

\begin{definition}[admissible thresholds, the function $\bfun$]\label{def:beta}
Consider crossed chains whose cubes have side length $s$.
A threshold $T$ is \emph{admissible} if $T>196s^2$ and $\norm{x-y}^2\ge T$ for all $(x,y)\in R\times B$.
For $m\ge2$, let $\bfun(m)$ be the largest size of a marking, where the maximum is taken over all crossed chains of size at most $m$, all partitions of the two chains into intervals, and all admissible thresholds.
\end{definition}

The condition $\norm{x-y}^2\ge T$ says that no red--blue pair is closer than $r$, as in the informal statements of \cref{sec:results}.
The condition $T>196s^2$ says that $r$ is not trivially small: the centers of the two cubes are at distance greater than $16s$, and every point is at distance at most $\sqrt3s/2$ from the center of its cube, so that all red--blue distances exceed $14s$.
A distance $r\le14s$ is thus smaller than all red--blue distances merely because the two chains are far apart.
We can now state the two parts of the proof formally.

\begin{formalthm}{thm:alg}
Let $a\ge0$ be a constant such that $\bfun(m)=O(m\log^{a}m)$.
Then there is a Las Vegas algorithm that computes a Euclidean minimum spanning tree of any $n$ points in $\RR^3$ in $O\bigl(n\log^{a+7}n\bigr)$ expected time.
\end{formalthm}

\begin{formalthm}{thm:count}
$\bfun(m)=O(m\log^{18}m)$.
\end{formalthm}

\begin{proof}[Proof of \cref{thm:main}]
By \cref{thm:count}, the hypothesis of \cref{thm:alg} holds with $a=18$, and $a+7=25$.
\end{proof}

\Cref{sec:decision,sec:reductions}, together with \cref{app:decision,app:opt,app:cover,app:separated,app:assembly,app:envelopes}, prove \cref{thm:alg}, and \cref{sec:lemma} together with \cref{app:counting} proves \cref{thm:count}; the two proofs are independent of each other.
The two corollaries of \cref{sec:reductions} are proved in \cref{app:assembly}.

\section{The Threshold Decision}\label{sec:decision}

This section presents the algorithm for the decision problem on crossed chains: it decides whether some red--blue pair is closer than the threshold, and when there is no such pair, its running time is governed by the size of markings.

\begin{lemma}[threshold decision]\label{lem:decision}
There is a Las Vegas algorithm that, given crossed chains of size $m$ and a threshold $T>0$, decides whether some pair $(x,y)\in R\times B$ satisfies $\norm{x-y}^2<T$.
If there is no such pair, its expected running time is $O\bigl(m\log^3m+\bfun(m)\log^5m\bigr)$.
\end{lemma}

The input consists of the two chains as ordered lists and of the two cubes of \cref{def:chains}; the vectors $e_1,e_2,e_3$ are not needed by the algorithm.
The time bound is one-sided: it is claimed only when the answer is ``no''.
\Cref{lem:opt} in \cref{sec:reductions} shows that such a bound suffices.

\stepname{High-level idea.}
The algorithm cuts both chains into intervals and treats one cell $I\times J$ at a time.
In a cell it has to compare a red point $x$ with all blue points $y$ of $J$ at once.
For the exact condition $\norm{x-y}^2\ge T$ this is expensive: for a fixed $x$, the quantity $\norm{x-y}^2-T$ is an affine function of the four numbers $(y,\norm{y}^2)$, so that comparing $x$ with a whole interval is a query in $\RR^4$.
The endpoint test subtracts from $\norm{x-y}^2-T$ one more term, the margin, which depends only on the distances between $x$, $y$ and the endpoints of $I$ and $J$.
The margin is chosen such that the result is a linear function of four numbers that describe $y$, with no constant term.
Such a function keeps its sign when the four numbers are divided by one of them, provided that this number is positive.
The three quotients are the coefficients of an affine function $f_y$ of two variables, the point $x$ determines a point $u_x$ of the plane and a value, and the pair $(x,y)$ fails the test if and only if $f_y(u_x)$ is smaller than this value.
The comparison of $x$ with a set of blue points thus becomes the question which of several affine functions is smallest at a given point of the plane.
Questions of this kind can be answered for many points together in near-linear time.

The price is that a pair can fail the test although it is not closer than the threshold.
When no red--blue pair is closer than the threshold, every failing pair is nearly tight, and there can be very many of them.
The algorithm therefore never lists the failing pairs.
Instead it finds a set of points, a cover, that contains a point of every failing pair, and it passes each point of the cover on to the two halves of the opposite interval, where the test is repeated with the endpoints of the smaller cell.
The intervals shrink until one of them is a single point, and then the distances are computed directly.
The cover that the algorithm finds is not much larger than a maximal matching of the failing pairs, and when no red--blue pair is closer than the threshold, the maximal matchings of all cells that arise after the same numbers of halvings of the two chains form a marking.

\subsection{The endpoint test}

The test is defined for one cell.

\begin{lemma}[endpoint test]\label{lem:test}
Consider crossed chains whose cubes have side length $s$, partitions of the two chains into intervals, a threshold $T>196s^2$, and a cell $I\times J$.
For $x\in I$ and $y\in J$, let $\hat x$ be the endpoint of $I$ nearest to $x$ and $\hat y$ the endpoint of $J$ nearest to $y$ (in case of a tie, the first point of the interval), so that $\rad(x)=\norm{x-\hat x}$ and $\rad(y)=\norm{y-\hat y}$, and let
\begin{equation}\label{eq:H}
H(x,y)=\norm{x-y}^2-T-\frac{\rad(x)^2\,\rad(y)^2}{T+\norm{\hat x-\hat y}^2}.
\end{equation}
\begin{enumerate}[label=(\roman*),nosep,leftmargin=*]
\item If $H(x,y)\ge0$, then $\norm{x-y}^2\ge T$.
\item If the threshold $T$ is admissible and $H(x,y)<0$, then $(x,y)$ is nearly tight.
\item Fix an endpoint $p$ of $I$ and an endpoint $q$ of $J$.
For each $y\in J$ with $\hat y=q$ there is an affine function $f_y\colon\RR^2\to\RR$, and for each $x\in I$ with $\hat x=p$ there are a point $u_x\in(-1,1)^2$ and numbers $\kappa_x>0$ and $\gamma_x$, all depending on $p$ and $q$ and computable in constant time, such that $H(x,y)$ has the same sign as $\kappa_xf_y(u_x)-\gamma_x$.
The same holds with the roles of the two chains exchanged.
\end{enumerate}
\end{lemma}

We say that the pair $(x,y)$ \emph{passes} the endpoint test if $H(x,y)\ge0$ and that it \emph{fails} the test otherwise; the last term of \eqref{eq:H} is the \emph{margin} of the pair.
If $\norm{\hat x-\hat y}^2\ge T$, the margin is at most the tolerance of \cref{def:marking}.
By (i), a pair that passes is not closer than the threshold.
By (ii), when no red--blue pair is closer than the threshold, every pair that fails is nearly tight.
By (iii), for a fixed $x$ the sign of $H(x,y)$ depends on $y$ only through the number $f_y(u_x)$, and $H(x,y)<0$ if and only if $f_y(u_x)<\gamma_x/\kappa_x$.
Hence a set of blue points $y$ with $\hat y=q$ contains a point that fails the test against $x$ if and only if the point $y$ of the set that minimizes $f_y(u_x)$ fails it.

\begin{proof}
Part (i) holds because the margin is nonnegative.
For (ii), admissibility gives $\norm{x-y}^2\ge T$ and $\norm{\hat x-\hat y}^2\ge T$, so that $H(x,y)<0$ implies $\norm{x-y}^2-T<\rad(x)^2\rad(y)^2/(2T)$.

For (iii), let $w=y-p$, $d=x-p$ and $v=q-p$, so that $\rad(x)=\norm{d}$ and $\rad(y)=\norm{w-v}$.
With $\theta=\norm{d}^2/(T+\norm{v}^2)$ we have $H(x,y)=\norm{w-d}^2-T-\theta\norm{w-v}^2$, and expanding the two squares gives
\[
H(x,y)=(1-\theta)\norm{w}^2-2\ip{w}{d-\theta v}+\norm{d}^2-\theta\norm{v}^2-T.
\]
By the choice of $\theta$, we have $\norm{d}^2-\theta\norm{v}^2=\theta T$.
Hence, with $A=d-\theta v$,
\begin{equation}\label{eq:Hlinear}
H(x,y)=(1-\theta)\bigl(\norm{w}^2-T\bigr)-2\ip{w}{A}.
\end{equation}
The right-hand side is a linear function of the four numbers $(w,\norm{w}^2-T)$ without constant term.
We divide by one of the coordinates of $w$.
Let $i\in\{1,2,3\}$ be a coordinate in which the centers of the two cubes differ most, and let $\xi\in\{1,-1\}$ be the sign of this difference, from the cube of $R$ to the cube of $B$.
The centers differ by more than $16s/\sqrt3$ in the coordinate $i$, and every point differs from the center of its cube by at most $s/2$ in every coordinate.
Hence $c_y=\xi w_i>16s/\sqrt3-s>0$ for all red points $p$ and all blue points $y$.
For a vector $b\in\RR^3$ we write $b_-\in\RR^2$ for the vector of its other two coordinates.
Let
\[
f_y(u)=\frac{16s\,\ip{w_-}{u}+\norm{w}^2-T}{c_y},\qquad u_x=\frac{-2A_-}{16s\,(1-\theta)},\qquad\kappa_x=1-\theta,\qquad\gamma_x=2\xi A_i .
\]
Since $\ip{w}{A}=\ip{w_-}{A_-}+\xi c_yA_i$, the identity \eqref{eq:Hlinear} reads $H(x,y)=c_y\bigl(\kappa_xf_y(u_x)-\gamma_x\bigr)$.
It remains to check that $\kappa_x>0$ and $u_x\in(-1,1)^2$.
Two points of the same cube are at distance at most $\sqrt3s$, so that $\norm{d}^2\le3s^2$ and $\theta<3/196$.
Moreover, $\theta\norm{v}\le\norm{d}^2/(2\sqrt T)<s$, because $T+\norm{v}^2\ge2\sqrt T\norm{v}$ and $\sqrt T>14s$.
Hence $\norm{A}<(\sqrt3+1)\,s$, and every coordinate of $u_x$ has absolute value less than $2\,(\sqrt3+1)/(16\cdot193/196)<1$.
The statement with the roles of the chains exchanged follows in the same way.
\end{proof}

Minima of affine functions can be found for many points at once.

\begin{proposition}[lower envelopes of planes]\label{prop:envelope}
There is a Las Vegas algorithm that, given $h\ge1$ affine functions on $\RR^2$ and $g$ points of a given open axis-parallel square, finds for each of the points one of the functions that is smallest at this point, in $O\bigl((h+g)\log(h+g+1)\bigr)$ expected time.
\end{proposition}

The graph of the minimum of the $h$ functions is the lower envelope of $h$ planes in $\RR^3$.
It has $O(h)$ faces, edges and vertices, it can be computed in $O(h\log h)$ time \citep{preparatahong1977,clarksonshor1989}, and the points are then located in its projection to the plane \citep{kirkpatrick1983}.
\Cref{app:envelopes} gives a self-contained proof of \cref{prop:envelope} that also covers degenerate inputs, which cannot be excluded in our application.

\subsection{One task: a cover of the failing pairs}

If $T\le196s^2$, the algorithm answers ``no'', because all red--blue distances exceed $14s$ (see the text after \cref{def:beta}).
From now on let $T>196s^2$.

\stepname{Cells and tasks.}
The algorithm halves each chain recursively: the whole chain is a node of depth $0$, and every node with $h\ge2$ points has two children of depth one larger, the interval of its first $\lceil h/2\rceil$ points and the interval of the remaining points.
The nodes of a chain form a binary tree with at most $\K(m)$ different depths.
From now on, a cell is a product $I\times J$ of a node $I$ of the red chain and a node $J$ of the blue chain; it is a cell in the sense of \cref{def:intervals} for all partitions of the two chains that contain $I$ and $J$, and the endpoint test of the cell refers to the endpoints of $I$ and $J$.
A \emph{task} for a cell $I\times J$ is a pair $(U,V)$ of nonempty sets $U\subseteq I$ and $V\subseteq J$, the \emph{active points} of the task; it asks for a pair in $U\times V$ with squared distance less than $T$.
The algorithm starts with the task $(R,B)$ for the cell $R\times B$.

\stepname{The failure graph and its covers.}
Consider a task $(U,V)$ for a cell $I\times J$ with $|U|,|V|\ge2$.
Its \emph{failure graph} $\Gamma$ is the bipartite graph on the vertex set $U\cup V$ in which $x\in U$ and $y\in V$ are joined by an edge if the pair $(x,y)$ fails the endpoint test of the cell.
A \emph{cover} of $\Gamma$ is a vertex cover, that is, a set $\cC\subseteq U\cup V$ that contains at least one of the two vertices of every edge.
The algorithm does not construct $\Gamma$.
It only needs the following operation, which we call a \emph{batched query}: given sets $U'\subseteq U$ and $V'\subseteq V$, determine all points of $U'$ that have a neighbor in $V'$.
By \cref{lem:test}(iii), this amounts to four applications of \cref{prop:envelope}, one for each choice of an endpoint $p$ of $I$ and an endpoint $q$ of $J$: the functions are the $f_y$ of the points $y\in V'$ with $\hat y=q$, the points are the $u_x$ of the points $x\in U'$ with $\hat x=p$, and for the function $f_y$ that is returned for $u_x$ we evaluate $H(x,y)$; an application without functions or without points is skipped.
A batched query with the roles of the two chains exchanged determines all points of $V'$ that have a neighbor in $U'$.
A batched query in which $U'$ and $V'$ have $b$ points together takes $O(b\log(b+1))$ expected time.

\begin{lemma}[cover by sampling]\label{lem:cover_sampling}
There is a randomized algorithm that computes a cover $\cC$ of the failure graph $\Gamma$ of a task with $b$ active points in $O(b\log^2b)$ expected time, such that
\[
\EE\,|\cC|\le7\nu
\]
whenever $\Gamma$ has a maximal matching with $\nu$ edges.
\end{lemma}

The algorithm samples the active points at geometrically increasing rates.
All active points are \emph{alive} at the beginning.
Let $k'=\K(b)$.
In round $j=0,1,\dots,k'$, every point that is alive is sampled independently with probability $2^{j-k'}$; then two batched queries determine all alive points that have a sampled alive neighbor, and all these points are put into $\cC$ and cease to be alive.
In the last round every alive point is sampled, so that afterwards no edge of $\Gamma$ joins two alive points; hence $\cC$ is a cover.
A point with many neighbors is likely to enter the cover in an early round, when only few points have been sampled, and this is why the cover is not much larger than a maximal matching.
\Cref{app:decision} proves the bound on $\EE\,|\cC|$.

\begin{figure}[t]
\centering
\begin{tikzpicture}[x=0.42cm,y=0.42cm]
  \fill[black!14] (2,0) rectangle (3,8);
  \fill[black!14] (5,0) rectangle (6,8);
  \fill[black!14] (0,3) rectangle (8,4);
  \draw[black!35,line width=0.2pt,step=1] (0,0) grid (8,8);
  \draw[line width=0.7pt] (0,0) rectangle (8,8);
  \draw[line width=0.7pt,densely dashed] (4,-0.3) -- (4,8.3);
  \draw[line width=0.7pt,densely dashed] (-0.3,4) -- (8.3,4);
  \foreach \r/\c in {1/3,2/3,4/3,6/3,7/3,2/6,8/6,5/1,5/2,5/5,5/7,5/8} {\fill (\c-0.5,8.5-\r) circle (2.1pt);}
  \node[font=\scriptsize] at (2,8.75) {$J'$};
  \node[font=\scriptsize] at (6,8.75) {$J''$};
  \node[font=\scriptsize] at (-0.75,6) {$I'$};
  \node[font=\scriptsize] at (-0.75,2) {$I''$};
  \node[font=\scriptsize] at (4,9.9) {active blue points $V$};
  \node[font=\scriptsize,rotate=90] at (-2.0,4) {active red points $U$};
  \node[font=\scriptsize] at (4,-1.0) {task $(U,V)$ for the cell $I\times J$};
  \draw[-{Stealth[length=5pt]},line width=0.7pt] (9.2,4) -- (11.6,4);
  \begin{scope}[shift={(13.2,4.6)}]
    \fill[black!14] (0,0) rectangle (2,4);
    \draw[black!35,line width=0.2pt,step=1] (0,0) grid (2,4);
    \draw[line width=0.7pt] (0,0) rectangle (2,4);
    \foreach \r/\c in {1/1,2/1,4/1,2/2} {\fill (\c-0.5,4.5-\r) circle (2.1pt);}
    \node[font=\scriptsize] at (1,4.75) {$I'\times J$};
  \end{scope}
  \begin{scope}[shift={(13.2,-0.9)}]
    \fill[black!14] (0,0) rectangle (2,4);
    \draw[black!35,line width=0.2pt,step=1] (0,0) grid (2,4);
    \draw[line width=0.7pt] (0,0) rectangle (2,4);
    \foreach \r/\c in {2/1,3/1,4/2} {\fill (\c-0.5,4.5-\r) circle (2.1pt);}
    \node[font=\scriptsize] at (1,4.75) {$I''\times J$};
  \end{scope}
  \begin{scope}[shift={(17.4,6.1)}]
    \fill[black!14] (0,0) rectangle (4,1);
    \draw[black!35,line width=0.2pt,step=1] (0,0) grid (4,1);
    \draw[line width=0.7pt] (0,0) rectangle (4,1);
    \foreach \c in {1,2} {\fill (\c-0.5,0.5) circle (2.1pt);}
    \node[font=\scriptsize] at (2,1.75) {$I\times J'$};
  \end{scope}
  \begin{scope}[shift={(17.4,0.6)}]
    \fill[black!14] (0,0) rectangle (4,1);
    \draw[black!35,line width=0.2pt,step=1] (0,0) grid (4,1);
    \draw[line width=0.7pt] (0,0) rectangle (4,1);
    \foreach \c in {1,3,4} {\fill (\c-0.5,0.5) circle (2.1pt);}
    \node[font=\scriptsize] at (2,1.75) {$I\times J''$};
  \end{scope}
\end{tikzpicture}
\caption{Processing one task. Left: a task $(U,V)$ for a cell $I\times J$, drawn as a table whose rows are the active red points and whose columns are the active blue points; a dot marks a pair that fails the endpoint test. The algorithm does not list the dots. It computes a cover, here one red point and two blue points: every dot lies in a shaded row or in a shaded column. Right: the four tasks that are created. The blue points of the cover are combined with the active red points in each of the two halves $I'$ and $I''$ of $I$, and the red points of the cover with the active blue points in each of the two halves $J'$ and $J''$ of $J$. Every pair outside the shaded rows and columns passes the test and is dropped; the pairs in the shaded rows and columns are kept, whether they pass or fail. The dots in the four small tables are the failing pairs of the old cell; in the new cells the test is repeated with new endpoints.}
\label{fig:task}
\end{figure}
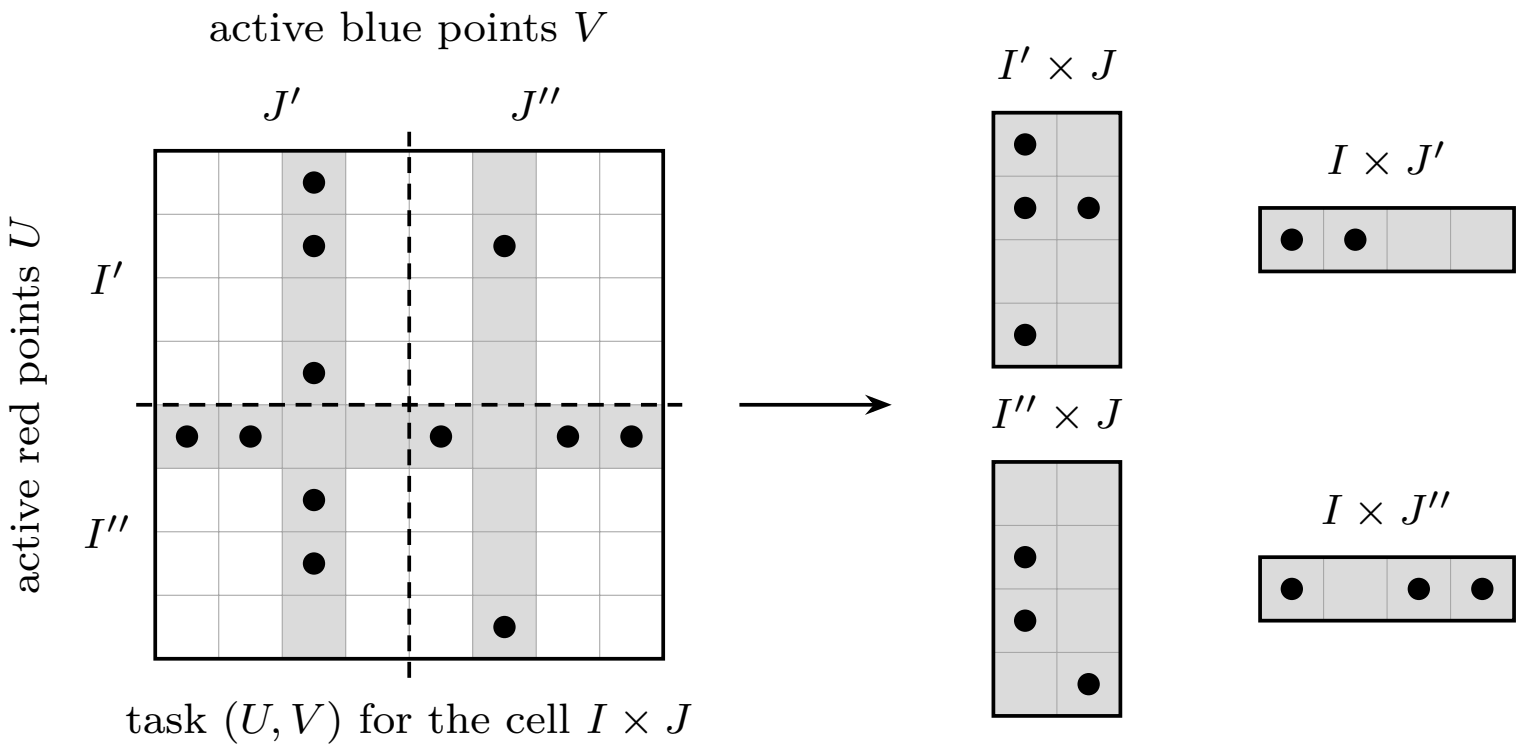

\subsection{The algorithm}

A task $(U,V)$ for a cell $I\times J$ is processed as follows (\cref{fig:task}).
\begin{enumerate}[label=(\arabic*),nosep,leftmargin=*]
\item If $|U|=1$ or $|V|=1$, the algorithm computes the squared distances $\norm{x-y}^2$ for all $x\in U$ and $y\in V$. If one of them is smaller than $T$, it answers ``yes'' and stops.
\item Otherwise it computes a cover $\cC$ of the failure graph of the task by \cref{lem:cover_sampling}.
\item For each child $I'$ of $I$, it creates the task $(U\cap I',\ \cC\cap V)$ for the cell $I'\times J$. For each child $J'$ of $J$, it creates the task $(\cC\cap U,\ V\cap J')$ for the cell $I\times J'$. A task with an empty side is not created.
\end{enumerate}
A cell can receive two tasks $(U_1,V_1)$ and $(U_2,V_2)$, one from the cell of the parent of $I$ and one from the cell of the parent of $J$.
The algorithm merges them into the single task $(U_1\cup U_2,\ V_1\cup V_2)$, and it processes the cells in the order of increasing sum of the depths of $I$ and $J$.
Thus every cell is processed at most once.
When no task is left, the algorithm answers ``no''.

In words: a pair neither of whose points lies in the cover has passed the test and is dropped.
Every other pair is kept, whether it has passed or failed: a point of the pair that lies in the cover stays with its interval, and the interval of the other point is halved.

\subsection{Correctness and running time}

\begin{proof}[Proof of \cref{lem:decision}]
\emph{Correctness.}
An answer ``yes'' is correct, because it is based on a computed distance.
Conversely, let $\norm{x-y}^2<T$, and suppose that the algorithm does not answer ``yes''.
The pair $(x,y)$ belongs to the first task.
Whenever it belongs to a task $(U,V)$ with $|U|,|V|\ge2$, it fails the test by \cref{lem:test}(i), so that it is an edge of the failure graph and $x\in\cC$ or $y\in\cC$.
If $y\in\cC$, the pair belongs to the task $(U\cap I',\cC\cap V)$ for the child $I'$ that contains $x$; if $x\in\cC$, it belongs to the task $(\cC\cap U,V\cap J')$ for the child $J'$ that contains $y$.
Merging does not remove pairs.
Since the sum of the depths increases and a node with one point has no children, $(x,y)$ finally belongs to a task with $|U|=1$ or $|V|=1$, where its distance is computed, a contradiction.

\emph{Running time.}
Suppose that no red--blue pair has squared distance less than $T$.
If $T\le196s^2$, the algorithm stops at once; so let $T>196s^2$.
Then $T$ is admissible.
Let $k=\K(m)$.

We first bound the covers.
For every cell that is processed in step~(2), fix a maximal matching of the failure graph of its task; the matching is not computed, it only serves the analysis.
Fix a depth $i$ of the red chain and a depth $j$ of the blue chain.
The nodes of depth $i$, together with the single points that are nodes of smaller depth, partition the red chain into intervals, and the same holds for the blue chain and $j$.
By \cref{lem:test}(ii), the pairs of the matchings of the cells of these two depths are nearly tight with respect to these partitions, and no two of them in the same cell share a point.
Hence they form a marking, whatever the random choices of the algorithm are, and there are at most $\bfun(m)$ of them.
By \cref{lem:cover_sampling}, the expected size of the cover of a cell is at most $7$ times the size of its matching, given everything that happened before the cell is processed.
As there are at most $k^2$ pairs of depths, the expected total size of all covers is at most $7k^2\bfun(m)$.

Next we bound the tasks.
A task $(U,V)$ with the cover $\cC$ creates tasks with at most $|U|+|V|+2|\cC|$ points in total, because every active point is passed on once and every point of the cover twice more.
Merging does not increase the number of points.
Let $A_\ell$ be the total number of active points of the tasks of all cells whose depths sum to $\ell$, and let $B_\ell$ be the total size of their covers.
Then $A_0=m$ and $A_{\ell+1}\le A_\ell+2B_\ell$, so that every $A_\ell$ is at most $m+2\sum_{\ell'}B_{\ell'}$.
There are fewer than $2k$ sums of depths, and therefore
\[
\EE\Bigl[\sum_\ell A_\ell\Bigr]\le2k\,\bigl(m+14k^2\bfun(m)\bigr).
\]
A task with $b$ active points is processed in $O(bk^2)$ expected time: step~(1) computes at most $b$ squared distances, step~(2) takes $O(b\log^2b)$ expected time by \cref{lem:cover_sampling}, and step~(3) takes $O(b)$ time.
Hence the expected running time is $O\bigl(k^2\cdot k\,(m+k^2\bfun(m))\bigr)=O\bigl(m\log^3m+\bfun(m)\log^5m\bigr)$.
\Cref{app:decision} describes how the tasks are created and merged within this bound.
\end{proof}

\section{The Five-Pair Lemma}\label{sec:lemma}

\Cref{sec:decision} reduced the running time of the decision to the size of markings.
This section bounds that size: it proves the five-pair lemma in full and outlines how the lemma yields \cref{thm:count}; the remaining steps are carried out in \cref{app:counting}.
The section uses only the definitions of \cref{sec:prelim} and no algorithm.

\stepname{Setting.}
Throughout this section we consider crossed chains with partitions of the two chains into intervals, an admissible threshold $T$, and a marking $M$.
We scale all lengths by the factor $1/\sqrt T$, so that $T=1$; this changes neither the crossed chains nor the marking.
The \emph{slack} of a pair $(x,y)\in R\times B$ is
\[
F(x,y)=\norm{x-y}^2-1 .
\]
Since the threshold is admissible, $F(x,y)\ge0$ for all $(x,y)\in R\times B$, and by \cref{def:marking} every pair $(x,y)\in M$ satisfies
\begin{equation}\label{eq:markslack}
2F(x,y)<\rad(x)^2\,\rad(y)^2 .
\end{equation}
Moreover, $1=T>196s^2$, so that the cubes have side length $s<1/14$ and any two points of the same chain are at distance less than $1/8$.

All our computations start from three identities.
Let $x,x'\in R$ and $y,y'\in B$, let $U=x'-x$ and $V=y'-y$, and let $n=(y-x)/L$ with $L=\norm{y-x}$ be the unit vector that points from $x$ to $y$.
Expanding the squared distances gives
\begin{equation}\label{eq:identities}
\begin{aligned}
F(x',y)&=F(x,y)-2L\ip{U}{n}+\norm{U}^2,\\
F(x,y')&=F(x,y)+2L\ip{V}{n}+\norm{V}^2,\\
F(x',y')&=F(x',y)+F(x,y')-F(x,y)-2\ip{U}{V}.
\end{aligned}
\end{equation}

\stepname{What surrounds a pair of a marking?}
Let $(x,y)\in M$.
Every pair $(x',y)\in M$ with $x'\ne x$ leads from $x$ to a further red point, and every pair $(x,y')\in M$ with $y'\ne y$ leads from $y$ to a further blue point.
We call the corresponding vectors arms.

\begin{definition}[arms, flanked pairs]\label{def:arms}
Let $(x,y)\in M$.
A \emph{red arm} of $(x,y)$ is a vector $x'-x$ with $x'\ne x$ and $(x',y)\in M$; a \emph{blue arm} of $(x,y)$ is a vector $y'-y$ with $y'\ne y$ and $(x,y')\in M$.
\emph{Flanks} of $(x,y)$ are four points $x^-,x^+\in R$ and $y^-,y^+\in B$ such that $x^-$ precedes $x$ and $x$ precedes $x^+$ in the red chain, $y^-$ precedes $y$ and $y$ precedes $y^+$ in the blue chain, and the four pairs $(x^-,y)$, $(x^+,y)$, $(x,y^-)$, $(x,y^+)$ belong to $M$.
For $\lambda,\mu>0$, the pair $(x,y)$ is \emph{$(\lambda,\mu)$-flanked} if it has flanks with $\norm{x^\pm-x}\le\lambda$ and $\norm{y^\pm-y}\le\mu$.
\end{definition}

Thus a pair with flanks has a red arm towards each side of $x$ and a blue arm towards each side of $y$.
Arms bound radii.
Indeed, if $x'-x$ is a red arm of $(x,y)$, then $(x,y)$ and $(x',y)$ are two pairs of $M$ that share the point $y$, so that they lie in different cells.
Hence $x$ and $x'$ lie in different intervals, and \cref{fact:radius} gives
\begin{equation}\label{eq:armradius}
\rad(x)\le\norm{x'-x}\qquad\text{and}\qquad\rad(x')\le\norm{x'-x}.
\end{equation}
The same holds for blue arms.
In particular, a pair with short arms has a small tolerance: by \eqref{eq:markslack}, a $(\lambda,\mu)$-flanked pair $(x,y)$ satisfies $2F(x,y)<\lambda^2\mu^2$.

\stepname{Where do the arms point?}
For a pair $(x,y)\in R\times B$ we write $n^\perp$ for the plane of all vectors that are orthogonal to $n=(y-x)/\norm{y-x}$, and we call it the \emph{tangent plane} of $(x,y)$; it is parallel to the plane that touches, at the point $x$, the sphere around $y$ through $x$.
The next lemma shows that the arms of a pair with short flanks almost lie in the tangent plane, the red arms along one direction $e$ of this plane and the blue arms along the perpendicular direction $f$.

\begin{lemma}[directions of arms]\label{lem:arms}
Let $(x,y)\in M$ have flanks $x^-,x^+,y^-,y^+$ with $\norm{x^\pm-x}\le\lambda$ and $\norm{y^\pm-y}\le\mu$, where $\lambda,\mu\le1/200$.
Let $n=(y-x)/\norm{y-x}$, let $e$ be the unit vector in the direction of the orthogonal projection of $x^+-x$ to $n^\perp$, and let $f$ be the unit vector that is orthogonal to $n$ and $e$ and satisfies $\ip{f}{e_2}>0$.
Then every red arm $U$ and every blue arm $V$ of $(x,y)$ satisfy
\begin{align*}
\abs{\ip{U}{n}}&\le\norm{U}^2, & \abs{\ip{U}{f}}&\le18\,(\norm{U}+\lambda)\,\mu\,\norm{U},\\
\abs{\ip{V}{n}}&\le\norm{V}^2, & \abs{\ip{V}{e}}&\le12\,(\norm{V}+\mu)\,\lambda\,\norm{V}.
\end{align*}
\end{lemma}

We call $(n,e,f)$ the \emph{frame} of $(x,y)$ with respect to the flanks.
It is well defined: the proof shows that the projection of $x^+-x$ to $n^\perp$ is not zero and that one of the two unit vectors that are orthogonal to $n$ and $e$ has a positive inner product with $e_2$.
The idea of the proof is as follows.
The third identity of \eqref{eq:identities} bounds the inner product of a red arm and a blue arm from above, because the slack of the fourth pair is nonnegative; this bound is one-sided.
A pair with flanks has arms towards both sides, and playing a forward arm against a backward arm turns the one-sided bound into a two-sided one.
This is why the lemma is about flanked pairs.

\begin{proof}
Let $U=x'-x$ be a red arm and $V=y'-y$ a blue arm of $(x,y)$, and let $u=\norm{U}$ and $v=\norm{V}$.
We write $F_{00}=F(x,y)$, $F_{10}=F(x',y)$, $F_{01}=F(x,y')$ and $F_{11}=F(x',y')$.
The pairs $(x,y)$, $(x',y)$ and $(x,y')$ belong to $M$.
By \eqref{eq:armradius}, $\rad(x)$ and $\rad(x')$ are at most $u$, and $\rad(y)$ and $\rad(y')$ are at most $v$, so that \eqref{eq:markslack} gives
\begin{equation}\label{eq:threeslacks}
0\le F_{00},\,F_{10},\,F_{01}<u^2v^2/2 .
\end{equation}

\emph{Normal components.}
We have $L=\norm{y-x}\ge1$ and $v<1/8$.
The first identity of \eqref{eq:identities} and \eqref{eq:threeslacks} give $2\abs{\ip{U}{n}}\le u^2+u^2v^2/2$, and hence $\abs{\ip{U}{n}}\le u^2$.
The second identity gives $\abs{\ip{V}{n}}\le v^2$ in the same way.

\emph{A one-sided bound.}
The pair $(x',y')$ need not belong to $M$, but its slack $F_{11}$ is nonnegative.
Therefore the third identity of \eqref{eq:identities} and \eqref{eq:threeslacks} give $2\ip{U}{V}\le F_{10}+F_{01}<u^2v^2$.
Let $U^\perp$ and $V^\perp$ be the orthogonal projections of $U$ and $V$ to $n^\perp$.
Then
\begin{equation}\label{eq:onesided}
\ip{U^\perp}{V^\perp}=\ip{U}{V}-\ip{U}{n}\ip{V}{n}\le\tfrac32\,u^2v^2 .
\end{equation}

\emph{The frame.}
The unit vector $w$ in the direction of $x^+-x$ satisfies $\norm{w-e_1}\le0.05$, because $x^+-x$ is a forward chord, and $\abs{\ip{w}{n}}\le\norm{x^+-x}\le\lambda$ by the bound on normal components.
Hence the projection of $w$ to $n^\perp$ is not zero, it is at distance at most $\lambda$ from $w$, and its length is at least $1-\lambda$; this gives $\norm{e-w}\le2\lambda$ and $\norm{e-e_1}\le0.05+2\lambda\le0.06$.
Since $\norm{n-e_3}\le0.11$ by \cref{def:chains}, we have $\abs{\ip{e_2}{e}}\le0.06$ and $\abs{\ip{e_2}{n}}\le0.11$, and therefore $\ip{e_2}{f}^2\ge1-0.06^2-0.11^2>0.98^2$ for each of the two unit vectors $f$ that are orthogonal to $n$ and $e$.
Thus $f$ is well defined, and $\ip{f}{e_2}>0.98$.

\emph{Coordinates in the tangent plane.}
Let $\sigma=1$ if $x'$ comes after $x$ in the red chain and $\sigma=-1$ otherwise.
The unit vector $U/u$ is at distance at most $0.05$ from $\sigma e_1$, so that $\sigma\ip{U}{e}\ge(\ip{e_1}{e}-0.05)\,u\ge u/2$.
Similarly, let $\eta=1$ if $y'$ comes after $y$ in the blue chain and $\eta=-1$ otherwise; then $\eta\ip{V}{f}\ge(\ip{e_2}{f}-0.05)\,v\ge v/2$.
We can therefore write
\[
U^\perp=\sigma\,\alpha_U\,(e+\zeta_Uf),\qquad V^\perp=\eta\,\beta_V\,(f+\xi_Ve),
\]
with $\alpha_U=\sigma\ip{U}{e}\in[u/2,u]$, $\beta_V=\eta\ip{V}{f}\in[v/2,v]$, $\zeta_U=\ip{U}{f}/\ip{U}{e}$ and $\xi_V=\ip{V}{e}/\ip{V}{f}$.
Then $\ip{U^\perp}{V^\perp}=\sigma\eta\,\alpha_U\beta_V\,(\zeta_U+\xi_V)$, and \eqref{eq:onesided} becomes
\begin{equation}\label{eq:zetaxi}
\sigma\eta\,(\zeta_U+\xi_V)\le6uv .
\end{equation}

\emph{Playing the flanks against each other.}
We write $\zeta_+,\zeta_-$ for the numbers $\zeta_U$ of the two red arms $x^+-x$ and $x^--x$, and $\xi_+,\xi_-$ for the numbers $\xi_V$ of the two blue arms $y^+-y$ and $y^--y$.
By the definition of $e$ we have $\zeta_+=0$.
We apply \eqref{eq:zetaxi} four times.
The arm $x^+-x$ together with $y^+-y$ and with $y^--y$ gives $\xi_+\le6\lambda\mu$ and $-\xi_-\le6\lambda\mu$.
The arm $x^--x$ together with $y^+-y$ and with $y^--y$ then gives $-\zeta_-\le6\lambda\mu+\xi_+\le12\lambda\mu$ and $\zeta_-\le6\lambda\mu-\xi_-\le12\lambda\mu$.
An arbitrary blue arm $V$ together with $x^+-x$ and with $x^--x$ gives $\eta\xi_V\le6\lambda v$ and $-\eta\xi_V\le6\lambda v+\eta\zeta_-\le6\lambda v+12\lambda\mu$, so that
\[
\abs{\xi_V}\le6\lambda v+12\lambda\mu\le12\lambda(v+\mu),\qquad\text{and, for the two flanks, where $v\le\mu$,}\qquad\abs{\xi_+},\abs{\xi_-}\le18\lambda\mu .
\]
Finally, an arbitrary red arm $U$ together with $y^+-y$ and with $y^--y$ gives $\sigma\zeta_U\le6u\mu-\sigma\xi_+$ and $-\sigma\zeta_U\le6u\mu+\sigma\xi_-$, so that $\abs{\zeta_U}\le18(u+\lambda)\mu$.
Since $\abs{\ip{U}{f}}=\alpha_U\abs{\zeta_U}\le u\,\abs{\zeta_U}$ and $\abs{\ip{V}{e}}=\beta_V\abs{\xi_V}\le v\,\abs{\xi_V}$, the lemma follows.
\end{proof}

\stepname{How are four pairs related?}
Two red points $x,x'$ and two blue points $y,y'$ form four pairs, which we picture as a table with two rows and two columns.
The next lemma shows that the slacks of three entries and one inner product in the tangent plane determine the slack of the fourth entry.

\begin{lemma}[mixed-difference formula]\label{lem:mixed}
Let $x,x'\in R$ and $y,y'\in B$, let $U=x'-x$ and $V=y'-y$, and let $U^\perp$ and $V^\perp$ be the orthogonal projections of $U$ and $V$ to the tangent plane of $(x,y)$.
Then
\begin{equation}\label{eq:mixed}
\begin{aligned}
2F(x',y')={}&2F(x',y)+2F(x,y')-2F(x,y)-4\ip{U^\perp}{V^\perp}\\
&+\frac{\bigl(\norm{U}^2+F(x,y)-F(x',y)\bigr)\bigl(\norm{V}^2+F(x,y)-F(x,y')\bigr)}{1+F(x,y)} .
\end{aligned}
\end{equation}
Moreover,
\begin{equation}\label{eq:mixedineq}
2F(x',y')\ \ge\ \norm{U}^2\norm{V}^2+F(x',y)+F(x,y')-2F(x,y)-4\ip{U^\perp}{V^\perp}.
\end{equation}
\end{lemma}

\begin{proof}
We have $\ip{U}{V}=\ip{U^\perp}{V^\perp}+\ip{U}{n}\ip{V}{n}$ and $L^2=1+F(x,y)$.
The first two identities of \eqref{eq:identities} express $2L\ip{U}{n}$ and $2L\ip{V}{n}$ by slacks, and substituting them into the third identity gives \eqref{eq:mixed}.

For \eqref{eq:mixedineq}, abbreviate $X=\norm{U}$, $Y=\norm{V}$, $\phi=F(x,y)$, $\phi_1=F(x',y)$ and $\phi_2=F(x,y')$; these three slacks are nonnegative, and $X,Y<1$.
The fraction in \eqref{eq:mixed} equals
\[
\frac{(X^2+\phi)(Y^2+\phi)}{1+\phi}-\frac{Y^2+\phi}{1+\phi}\,\phi_1-\frac{X^2+\phi}{1+\phi}\,\phi_2+\frac{\phi_1\phi_2}{1+\phi}.
\]
The first term is at least $X^2Y^2$, because $(X^2+\phi)(Y^2+\phi)-X^2Y^2(1+\phi)=\phi\,(X^2+Y^2+\phi-X^2Y^2)\ge0$.
The coefficients of $\phi_1$ and $\phi_2$ are at least $-1$, and the last term is nonnegative.
\end{proof}

\stepname{The lemma.}
We can now state the main geometric fact of the paper.
It concerns three red points $x_0,x_1,x_2$ and three blue points $y_0,y_1,y_2$, and we picture their nine pairs as a table with three rows and three columns (\cref{fig:lemma}c).

\begin{lemma}[five-pair lemma]\label{lem:five}
There is an absolute constant $\eps_0\in(0,10^{-3}]$ such that the following holds for every $\eps\in(0,\eps_0]$.
In the setting of this section, let $x_0,x_1,x_2\in R$ and $y_0,y_1,y_2\in B$ be such that
\begin{enumerate}[label=(\alph*),nosep,leftmargin=*]
\item $x_1$ and $x_2$ both precede $x_0$ or both come after $x_0$ in the red chain, and $y_1$ and $y_2$ both precede $y_0$ or both come after $y_0$ in the blue chain;
\item the lengths $\lambda=\norm{x_1-x_0}$ and $\mu=\norm{y_1-y_0}$ are at most $\eps$, and the ratios $p=\norm{x_2-x_0}/\lambda$ and $q=\norm{y_2-y_0}/\mu$ lie in $[0.95,1.05]$;
\item $M$ contains the five pairs $(x_0,y_0)$, $(x_1,y_0)$, $(x_0,y_1)$, $(x_2,y_1)$ and $(x_1,y_2)$.
\end{enumerate}
Then at least one of the three pairs $(x_0,y_0)$, $(x_1,y_0)$ and $(x_0,y_1)$ is not $(\eps\lambda,\eps\mu)$-flanked.
\end{lemma}

In the table of \cref{fig:lemma}c, the five pairs of condition~(c) are the black entries; they form a zigzag from $(x_2,y_1)$ to $(x_1,y_2)$.
Condition (b) says that the two red steps of the zigzag, from $x_0$ to $x_1$ and from $x_0$ to $x_2$, have almost the same length, and so do the two blue steps.
The proof shows that if the three pairs in the upper left corner of the table are $(\eps\lambda,\eps\mu)$-flanked, then the pair $(x_2,y_2)$ in the lower right corner has negative slack, that is, it is closer than the threshold.
This is impossible for an admissible threshold.
The six points need not be distinct: $x_2$ may coincide with $x_1$, and $y_2$ with $y_1$.
(Before the scaling, the bound in (b) reads $\lambda,\mu\le\eps\sqrt T$.)

\begin{figure}[t]
\centering
\begin{tikzpicture}[x={(1cm,0cm)},y={(0.62cm,0.36cm)},z={(0cm,1cm)},scale=0.86,
  bigred/.style={circle,fill=red!75!black,draw=black,line width=0.4pt,inner sep=0pt,minimum size=5pt},
  bigblue/.style={rectangle,fill=blue!75!black,draw=black,line width=0.4pt,inner sep=0pt,minimum size=5pt}]
  \fill[black!6] (-1.3,-1.6,0) -- (2.5,-1.6,0) -- (2.5,2.3,0) -- (-1.3,2.3,0) -- cycle;
  \draw[black!40] (-1.3,-1.6,0) -- (2.5,-1.6,0) -- (2.5,2.3,0) -- (-1.3,2.3,0) -- cycle;
  \node[font=\footnotesize,black!70] at (1.75,1.7,0) {$n^{\perp}$};
  \coordinate (x0) at (0,0,0);
  \coordinate (y0) at (0,0,3.1);
  \draw[line width=0.6pt] (x0) -- (y0);
  \fill[white] (-0.25,0,1.75) rectangle (0.25,0,2.05);
  \draw[black!55,line width=0.4pt,decorate,decoration={snake,amplitude=0.7pt,segment length=5pt}] (-0.25,0,1.75) -- (0.25,0,1.75);
  \draw[black!55,line width=0.4pt,decorate,decoration={snake,amplitude=0.7pt,segment length=5pt}] (-0.25,0,2.05) -- (0.25,0,2.05);
  \draw[-{Stealth[length=5pt]},line width=0.9pt] (x0) -- (0,0,1.15) node[right,font=\small,inner sep=2.5pt] {$n$};
  \draw[-{Stealth[length=5pt]},line width=0.9pt] (x0) -- (1.6,0,0) node[below,font=\small,inner sep=2.5pt] {$e$};
  \draw[-{Stealth[length=5pt]},line width=0.9pt] (x0) -- (0,1.6,0) node[above left,font=\small,inner sep=1.5pt] {$f$};
  \node[bigred,label={[font=\small,inner sep=2.5pt]below left:$x_0$}] at (x0) {};
  \node[bigblue,label={[font=\small,inner sep=2.5pt]left:$y_0$}] at (y0) {};
  \node[font=\small] at (0.6,-1.6,-0.75) {(a)};
\end{tikzpicture}%
\hspace{1.3cm}%
\begin{tikzpicture}[scale=1.0,baseline={(0,-1.02)}]
  \draw[black!35,line width=0.4pt,-{Stealth[length=4pt]}] (-0.5,0) -- (3.5,0) node[right,font=\small,black!70,inner sep=2pt] {$e$};
  \draw[black!35,line width=0.4pt,-{Stealth[length=4pt]}] (0,-0.5) -- (0,3.5) node[above,font=\small,black!70,inner sep=2pt] {$f$};
  \coordinate (O) at (0,0);
  \coordinate (u1) at (2.3,0.0);
  \coordinate (v1) at (0.0,2.3);
  \coordinate (u2) at (2.45,0.62);
  \coordinate (v2) at (0.62,2.45);
  \draw[black!55,line width=0.4pt,densely dotted] (2.45,0) -- (u2);
  \draw[black!55,line width=0.4pt,densely dotted] (0,2.45) -- (v2);
  \draw[-{Stealth[length=5pt]},red!70!black,line width=0.9pt] (O) -- (u1) node[below,font=\small,inner sep=3pt] {$u_1$};
  \draw[-{Stealth[length=5pt]},red!70!black,line width=0.9pt] (O) -- (u2) node[right,font=\small,inner sep=2.5pt] {$u_2=c_1u_1+c_2v_1$};
  \draw[-{Stealth[length=5pt]},blue!70!black,line width=0.9pt] (O) -- (v1) node[left,font=\small,inner sep=3pt] {$v_1$};
  \draw[-{Stealth[length=5pt]},blue!70!black,line width=0.9pt] (O) -- (v2) node[above right,font=\small,inner sep=1.5pt] {$v_2=d_1v_1+d_2u_1$};
  \fill (O) circle (1.3pt);
  \node[font=\small] at (1.6,-1.02) {(b)};
\end{tikzpicture}
\caption{(a) The frame $(n,e,f)$ of the pair $(x_0,y_0)$: $n$ points from $x_0$ to $y_0$, and $e$ and $f$ span the tangent plane $n^\perp$, where the red arms almost have the direction $\pm e$ and the blue arms the direction $\pm f$.
(b) Step~4 of the proof, in the tangent plane. The vectors $u_i$ and $v_j$ are the projections of the scaled displacements $(x_i-x_0)/\lambda$ and $(y_j-y_0)/\mu$. Since the plane is two-dimensional, $u_1$ and $v_1$ span it, so that $u_2$ and $v_2$ are combinations of them, and the inner product $\ip{u_2}{v_2}$ can be expressed by the other three inner products $\ip{u_i}{v_j}$ and the coefficients of the two combinations. The drawing exaggerates the deviation of $u_2$ from $u_1$ and of $v_2$ from $v_1$.}
\label{fig:frame}
\end{figure}
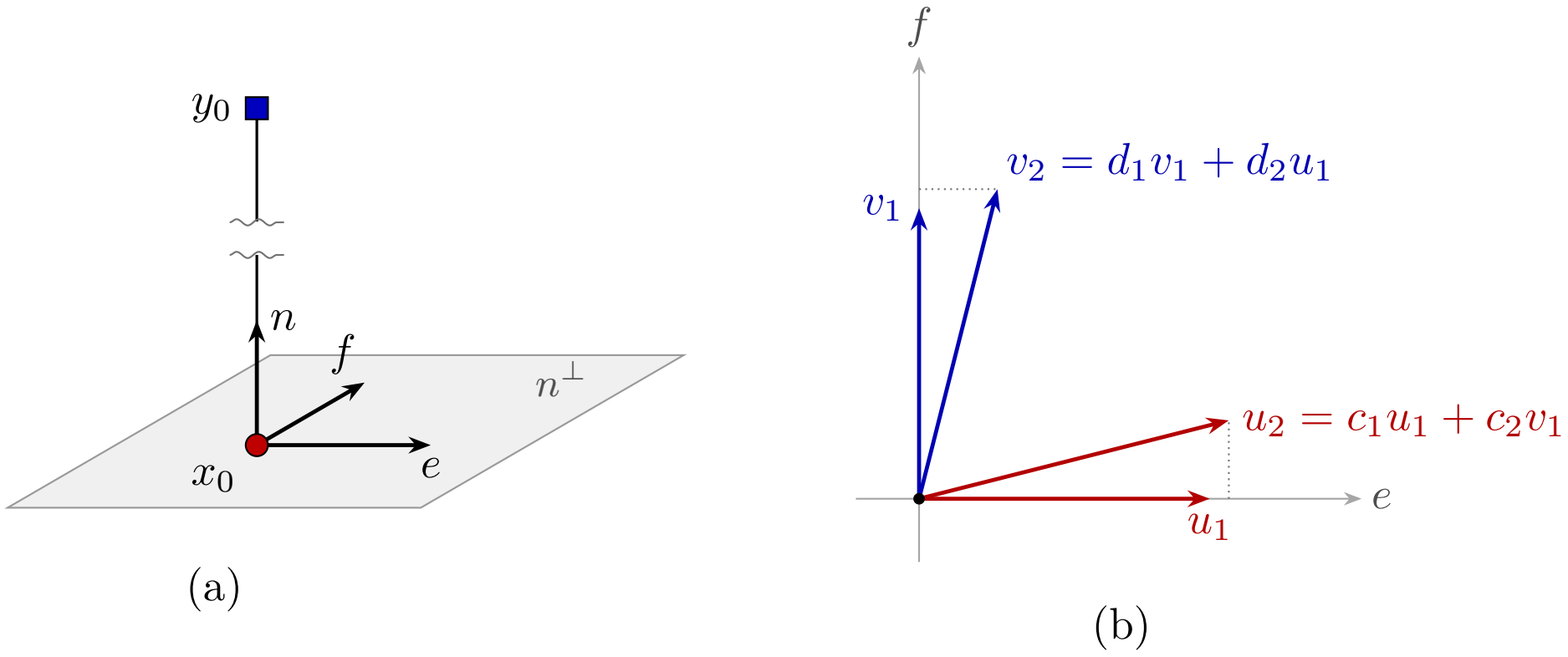

\stepname{Idea of the proof.}
A direct comparison of distances cannot work.
The five pairs of $M$ determine their distances only up to the tolerances, and the slack of $(x_2,y_2)$ that we have to control is of the order $\lambda^2\mu^2$, whereas the steps themselves have the lengths $\lambda$ and $\mu$; estimates such as the triangle inequality do not see quantities of this order.
We therefore use the exact formula of \cref{lem:mixed}, in which all terms are of the order $\lambda^2\mu^2$, and we measure every slack in units of $\lambda^2\mu^2/2$.
The proof has two halves.
In the first half we apply \cref{lem:mixed} to three subtables with two rows and two columns in which three entries belong to $M$; the inner product is negligible by \cref{lem:arms}, and we obtain the slacks of three further entries of the table.
In the second half we return to the pair $(x_0,y_0)$ and read \cref{lem:mixed} backwards: now the slacks are known, and the formula yields three inner products between red and blue \emph{displacements}, that is, differences of two of the red points and of two of the blue points, projected to the tangent plane of $(x_0,y_0)$.
The decisive step is that the tangent plane is two-dimensional.
The projected displacements to $x_1$ and to $y_1$ span it, so that the displacements to $x_2$ and to $y_2$ are combinations of them, and the fourth inner product is determined by the first three and by the coefficients of these combinations, which the conditions (a) and (b) control (\cref{fig:frame}).
Substituting it into \cref{lem:mixed} gives the slack of $(x_2,y_2)$, and it is negative.

\begin{proof}[Proof of \cref{lem:five}]
Suppose that the three pairs $(x_0,y_0)$, $(x_1,y_0)$ and $(x_0,y_1)$ are $(\eps\lambda,\eps\mu)$-flanked.
We show that $F(x_2,y_2)<0$ if $\eps$ is small enough, which contradicts the admissibility of the threshold.
In this proof, the constants hidden in the $O$-notation are absolute; they do not depend on $\eps\le10^{-3}$.
For $i,j\in\{0,1,2\}$ let
\[
\varphi_{ij}=\frac{2F(x_i,y_j)}{\lambda^2\mu^2}
\]
be the normalized slack of the pair $(x_i,y_j)$.
All displacements between two of the points $x_0,x_1,x_2$ that we use start or end at $x_0$; their lengths are $\lambda$ or $p\lambda\le1.05\lambda$.
Similarly, the blue displacements have the lengths $\mu$ or $q\mu\le1.05\mu$.

\emph{Step 1: the five pairs of $M$ have normalized slack $O(\eps^2)$.}
The three flanked pairs satisfy $2F<\eps^4\lambda^2\mu^2$, as noted after \cref{def:arms}, so that $\varphi_{00},\varphi_{10},\varphi_{01}<\eps^4$.
For the pair $(x_2,y_1)$ we use \eqref{eq:armradius} twice.
The pair $(x_0,y_1)$ has a blue arm of length at most $\eps\mu$, which gives $\rad(y_1)\le\eps\mu$; and $x_2-x_0$ is a red arm of $(x_0,y_1)$, which gives $\rad(x_2)\le p\lambda$.
Hence $\varphi_{21}<p^2\eps^2\le1.2\,\eps^2$ by \eqref{eq:markslack}.
In the same way, $\rad(x_1)\le\eps\lambda$ and $\rad(y_2)\le q\mu$ give $\varphi_{12}<1.2\,\eps^2$.

\emph{Step 2: three further entries of the table.}
We claim that
\begin{equation}\label{eq:newentries}
\varphi_{11}=1+O(\eps),\qquad\varphi_{20}=p^2+O(\eps),\qquad\varphi_{02}=q^2+O(\eps).
\end{equation}
We apply \cref{lem:mixed} three times, and we call the pair $(x,y)$ of an application its \emph{base pair}.
Consider first the base pair $(x_0,y_0)$ with $U=x_1-x_0$ and $V=y_1-y_0$.
These are a red arm and a blue arm of $(x_0,y_0)$, of lengths $\lambda$ and $\mu$, and $(x_0,y_0)$ is $(\eps\lambda,\eps\mu)$-flanked.
In a frame $(n,e,f)$ of $(x_0,y_0)$, \cref{lem:arms} gives
\[
\abs{\ip{U}{f}}\le18\,(\lambda+\eps\lambda)\,\eps\mu\,\lambda=O(\eps\lambda^2\mu),\qquad
\abs{\ip{V}{e}}\le12\,(\mu+\eps\mu)\,\eps\lambda\,\mu=O(\eps\lambda\mu^2),
\]
and therefore
\begin{equation}\label{eq:tangential}
\abs{\ip{U^\perp}{V^\perp}}\le\abs{\ip{U}{e}}\abs{\ip{V}{e}}+\abs{\ip{U}{f}}\abs{\ip{V}{f}}=O(\eps\lambda^2\mu^2).
\end{equation}
We divide \eqref{eq:mixed} by $\lambda^2\mu^2$.
By Step~1, the three slacks on the right-hand side are $O(\eps^2\lambda^2\mu^2)$, and $\lambda,\mu\le\eps$.
Hence the fraction in \eqref{eq:mixed} equals $\lambda^2\mu^2\,(1+O(\eps^2))$, and we obtain $\varphi_{11}=1+O(\eps)$.

The other two entries follow in the same way from the other two flanked pairs.
For the base pair $(x_0,y_1)$, the vectors $U=x_2-x_0$ and $V=y_0-y_1$ are a red arm of length $p\lambda$ and a blue arm of length $\mu$, the three pairs $(x_0,y_1)$, $(x_2,y_1)$, $(x_0,y_0)$ belong to $M$, and the fourth pair is $(x_2,y_0)$.
The bound \eqref{eq:tangential} holds again, the fraction equals $p^2\lambda^2\mu^2\,(1+O(\eps^2))$, and we obtain $\varphi_{20}=p^2+O(\eps)$.
For the base pair $(x_1,y_0)$, the vectors $U=x_0-x_1$ and $V=y_2-y_0$ are a red arm of length $\lambda$ and a blue arm of length $q\mu$, and the fourth pair is $(x_0,y_2)$; we obtain $\varphi_{02}=q^2+O(\eps)$.

\emph{Step 3: three inner products in the tangent plane of $(x_0,y_0)$.}
From now on, $n^\perp$ is the tangent plane of $(x_0,y_0)$.
For $i,j\in\{1,2\}$ let $u_i$ be the orthogonal projection of $(x_i-x_0)/\lambda$ to $n^\perp$, let $v_j$ be the orthogonal projection of $(y_j-y_0)/\mu$ to $n^\perp$, and let
\[
\psi_{ij}=\frac{4\ip{u_i}{v_j}}{\lambda\mu}.
\]
We apply \eqref{eq:mixed} to the base pair $(x_0,y_0)$ with $U=x_i-x_0$ and $V=y_j-y_0$ and divide by $\lambda^2\mu^2$.
By Steps 1 and~2, all slacks $F(x_i,y_0)$ and $F(x_0,y_j)$ are $O(\lambda^2\mu^2)$.
Since $\lambda,\mu\le\eps$, the fraction in \eqref{eq:mixed} equals $\norm{U}^2\norm{V}^2+O(\eps^2\lambda^2\mu^2)$, and we obtain
\begin{equation}\label{eq:psi}
\varphi_{ij}=\varphi_{i0}+\varphi_{0j}-\varphi_{00}-\psi_{ij}+\frac{\norm{x_i-x_0}^2\,\norm{y_j-y_0}^2}{\lambda^2\mu^2}+O(\eps^2).
\end{equation}
For $(i,j)=(1,1)$, $(2,1)$ and $(1,2)$ the left-hand side is known: $\varphi_{11}=1+O(\eps)$ by \eqref{eq:newentries}, and $\varphi_{21},\varphi_{12}=O(\eps^2)$ by Step~1.
Solving \eqref{eq:psi} for $\psi_{ij}$ gives
\begin{equation}\label{eq:threepsi}
\psi_{11}=O(\eps),\qquad\psi_{21}=2p^2+O(\eps),\qquad\psi_{12}=2q^2+O(\eps).
\end{equation}

\emph{Step 4: the fourth inner product.}
By the first two identities of \eqref{eq:identities} and the bounds on the slacks, the vectors $x_i-x_0$ and $y_j-y_0$ have components $O(\lambda^2)$ and $O(\mu^2)$ in the direction $n$.
Hence $\norm{u_1}^2=1-O(\eps^2)$ and $\norm{v_1}^2=1-O(\eps^2)$, and $\ip{u_1}{v_1}=\lambda\mu\,\psi_{11}/4=O(\eps^3)$.
Thus $u_1$ and $v_1$ are linearly independent if $\eps$ is small enough, and since the plane $n^\perp$ is two-dimensional, they span it.
We can therefore write
\[
u_2=c_1u_1+c_2v_1,\qquad v_2=d_1v_1+d_2u_1 .
\]
The coefficients are bounded by an absolute constant, because $\norm{u_2},\norm{v_2}\le1.05$.
By (a), the vectors $x_1-x_0$ and $x_2-x_0$ are both forward chords or both reversed forward chords, so that \eqref{eq:chords} gives $\ip{x_2-x_0}{x_1-x_0}\ge0.995\,p\lambda^2$.
Removing the components in the direction $n$ changes this by $O(\lambda^4)$, so that $\ip{u_2}{u_1}\ge0.995\,p-O(\eps^2)$, and therefore $c_1\ge0.98\,p$ if $\eps$ is small enough.
In the same way, $d_1\ge0.98\,q$.

Since the inner product is bilinear, the definition of $\psi_{ij}$ gives $\psi_{12}=d_1\psi_{11}+4d_2\norm{u_1}^2/(\lambda\mu)$ and $\psi_{21}=c_1\psi_{11}+4c_2\norm{v_1}^2/(\lambda\mu)$, and
\[
\psi_{22}=(c_1d_1+c_2d_2)\,\psi_{11}+\frac{4c_1d_2\norm{u_1}^2}{\lambda\mu}+\frac{4c_2d_1\norm{v_1}^2}{\lambda\mu}
=c_1\psi_{12}+d_1\psi_{21}+(c_2d_2-c_1d_1)\,\psi_{11}.
\]
With \eqref{eq:threepsi} and the bounds on the coefficients we obtain
\[
\psi_{22}\ \ge\ 0.98\,p\cdot2q^2+0.98\,q\cdot2p^2-O(\eps)\ =\ 1.96\,pq\,(p+q)-O(\eps).
\]

\emph{Conclusion.}
For $(i,j)=(2,2)$, \eqref{eq:psi} and \eqref{eq:newentries} give
\[
\varphi_{22}=p^2+q^2+p^2q^2-\psi_{22}+O(\eps)\ \le\ p^2+q^2+p^2q^2-1.96\,pq\,(p+q)+O(\eps).
\]
Dividing the main term by $p^2q^2$ gives $1+g(1/p)+g(1/q)$ with $g(t)=t^2-1.96\,t$.
The function $g$ is convex, and $g(1/1.05)<-0.94$ and $g(1/0.95)<-0.94$, so that $g<-0.94$ on the whole interval $[1/1.05,1/0.95]$.
Hence the main term is at most $-0.88\,p^2q^2<-0.7$, and $\varphi_{22}<0$ if $\eps$ is small enough.
This means $F(x_2,y_2)<0$, a contradiction.
\end{proof}

If $p=q=1$ and the constant $1.96$ is replaced by its ideal value $2$, the bound on $\varphi_{22}$ reads $1+1+1-4=-1$: in units of $\lambda^2\mu^2/2$, the pair $(x_2,y_2)$ is closer than the threshold by the amount by which the pair $(x_1,y_1)$ is farther.
The proof uses the dimension twice: in \cref{lem:arms}, where the two directions $e$ and $f$ span the tangent plane, and in Step~4, where the two vectors $u_1$ and $v_1$ span it.

\subsection{From the lemma to Theorem~\ref{thm:count}}\label{sec:lemmatothm}

The five-pair lemma forbids one local configuration, and it only applies to pairs with short arms.
A marking can avoid the configuration in many ways, so that \cref{thm:count} does not follow from the lemma by a direct count.
This subsection states the four intermediate results of the proof and shows how they combine; their proofs are given in \cref{app:counting}.

\stepname{The local setting.}
Let $M$ be a marking on crossed chains of size $m$, for an admissible threshold that is scaled to $1$, and let $k=\K(m)$.
We may assume that $k$ exceeds a suitable absolute constant, because $|M|\le m^2<2^km$.
We fix a sufficiently small absolute constant $\eps\le\eps_0$ and cut each chain into $O(1)$ \emph{bins} of consecutive points such that any two points of a bin are at distance less than $\eps$.
It suffices to show that the pairs of $M$ between one bin of red points and one bin of blue points, with $v$ points in total, number $O(vk^{18})$ (\cref{claim:local}).
From now on, $R$ and $B$ denote two such bins and $M$ the set of these pairs.
Let $\Delta=|M|/v$ be the \emph{density} of $M$.
If $\Delta<k^{18}$, there is nothing to show; we assume that $\Delta\ge k^{18}$, and we have to show that $\Delta=O(k^{18})$.
For a point $z$, its \emph{neighbor list} $N(z)$ consists of the points that form a pair of $M$ with $z$, in the order of their chain.
Along a chain we measure distances by projections: $d(z,z')$ is the absolute difference of the inner products of $z$ and $z'$ with $e_1$ for two red points, and with $e_2$ for two blue points; it lies between $0.99\,\norm{z-z'}$ and $\norm{z-z'}$.

\stepname{Step 1: layered markings.}
The first result bounds sets of pairs in which the points of one chain lie on scales that are far apart.
Let $E\subseteq M$ be a set of pairs in which $v_E$ points occur.
Suppose that the projections of the red points of $E$ to $e_1$ lie on one side of a number $o$, and that these points are partitioned into \emph{layers} $\Lambda_1,\dots,\Lambda_N$ such that every point of a layer is at least $G=2^{20k}$ times as far from $o$, in projection, as every point of the preceding layers, and such that every blue point forms at most one pair of $E$ with the points of each layer.
Then $|E|=O(v_Ek^5)$, and the same holds with the two colors exchanged (\cref{lem:layers}).
The proof uses two further consequences of \cref{lem:arms,lem:mixed}: a marking contains no cycle that runs through scales that are far apart on both chains (\cref{lem:cycle}), and the red neighbors of a blue point $y$ lie close to a circle around $y$, which lets us compare two pairs through the circular arcs that they define (\cref{lem:arcs}).

\stepname{Step 2: most pairs are flanked.}
Let $w=2\lceil C_1k^7\rceil+1$ for a suitable absolute constant $C_1$, and let $\alpha\le\eps/100$ be a further absolute constant.
We define certain \emph{flank tests} and show that all but at most $|M|/16$ pairs of $M$ pass them.
A pair $(x,y)$ that passes them has the following property, and the same property with the two colors exchanged: for every $\varrho>0$, if at least $w$ points of $N(y)$ are within projection distance $\varrho$ of $x$, then $N(y)$ contains points on both sides of $x$ within projection distance $\alpha\varrho$ of $x$ (\cref{lem:flanked}).
Thus such a pair has flanks whose arms are short in comparison with every distance within which it has many neighbors; this is what the five-pair lemma needs.
The pairs that fail a test are few by Step~1: for a fixed $y$, the points $x$ that have no nearby neighbor on one of their two sides lie at distances from a common origin that grow geometrically, so that these pairs can be arranged in layers.
The bound of Step~1 is linear in the number of points, and this is why the pairs that fail are few only in comparison with a marking of large density.

\stepname{Step 3: two-step paths.}
We call a pair of $M$ \emph{good} if it passes the flank tests and some further tests, which are defined in \cref{app:scale}; more than three quarters of the pairs of $M$ are good (\cref{lem:scale}).
Every good pair gives a \emph{label} to each of its two points, from a set of at most $2k$ labels.
A \emph{red two-step path} is a triple $(x,y,z)$ of red points $x,z$ and a blue point $y$ such that $(x,y)$ and $(z,y)$ are good pairs that give the same label to $y$ and such that at least $w-1$ points of $N(y)$ lie between $x$ and $z$.
Its \emph{exponent} is $\lfloor\log d(x,z)\rfloor$.
The five-pair lemma concerns two steps of almost the same length, and it implies that only few paths that start at the same point can have the same exponent, unless the paths reuse pairs.
To make this precise, let
\[
\ell_1=\Bigl\lfloor\frac{\Delta}{2^{14}k}\Bigr\rfloor,\qquad\ell_2=\Bigl\lfloor\frac{\ell_1}{2^{14}k}\Bigr\rfloor,\qquad\ell_3=\Bigl\lfloor\frac{\ell_2}{k^4}\Bigr\rfloor .
\]
We distribute the good pairs that contain a point $x$ among \emph{copies} of $x$, each of which receives at most $\ell_2$ pairs; a path $(x,y,z)$ \emph{starts} at the copy of $x$ that receives its first pair $(x,y)$.
A family of red two-step paths is \emph{admissible} if no pair of $M$ occurs in two of its paths and if at most $\ell_3$ of its paths with the same exponent start at the same copy.
Every admissible family has fewer than $|M|/32$ paths, and so has every admissible family of blue two-step paths, which are defined in the same way (\cref{lem:paths}).
In the proof, two paths that end at the same point $z$ form, together with one further pair at one of the two starts, the five pairs of the lemma, provided that the blue point of this further pair lies at the right distance.
We fix one such pair at every start; the lemma then forces the fixed pairs of the two starts apart, and the arcs of Step~1 show that the two fixed pairs determine the step length up to a constant factor.
A count of the possibilities gives the bound.

\stepname{Step 4: the encoding lemma and the count.}
From the good pairs we remove all pairs that occur in a maximal admissible family of red two-step paths or in a maximal admissible family of blue two-step paths; by Step~3, more than half of the pairs of $M$ remain.
They are the edges of a bipartite graph $H$ whose vertices are the copies, split once more according to the labels; it has $n_H=O(k\,|M|/\ell_2)$ vertices.
Two edges of $H$ with a common vertex form a two-step path if enough neighbors lie between their other two points.
Since the two families are maximal, such a path can only have an exponent for which $\ell_3$ paths of the family already start at the same copy, and a copy has at most $S_0=\lfloor\ell_2/\ell_3\rfloor=O(k^4)$ such exponents.
The last result bounds graphs of this kind: a graph with $n_H$ vertices whose edges are distinct pairs of $M$ that pass the flank tests, and in which the two-step paths that start at any one vertex have at most $S_0$ different exponents, has $O\bigl(n_H\,w\,(1+S_0)^2\bigr)$ edges (\cref{lem:encoding}).
Its proof is an encoding argument.
We pick an edge $\hat x_0\hat y_0$ at random and write down, in dyadic units, at which distances from $x_0$ the neighbors of $\hat y_0$ in a random dyadic interval next to $x_0$ lie, and we do the same among the neighbors of $\hat x_0$.
Each of the two descriptions is short, because there are few exponents.
If a neighbor $\hat x_1$ of $\hat y_0$ and a neighbor $\hat y_1$ of $\hat x_0$ could each reproduce the description that was made on the other side, we would find points $x_2$ and $y_2$ that complete the five pairs of \cref{lem:five}.
Hence one of the two sides admits no such neighbor, and an entropy count shows that this is only possible if a description is about as long as the logarithm of the degree.

The count is now as follows.
The graph $H$ has more than $|M|/2$ edges, and the encoding lemma bounds their number by $O\bigl(k\,|M|/\ell_2\cdot k^7\cdot k^8\bigr)$.
Hence $\ell_2=O(k^{16})$ and $\Delta=O(k^{18})$, that is, $|M|=O(vk^{18})$.
The exponent $18$ is thus the sum of $7$ from the number $w$ of Step~2 (the exponent $5$ of Step~1 and two factors $k$ that arise when the pairs are arranged in layers), $1$ from the labels, $8$ from the square of $S_0$, and $2$ from the passage from $\ell_2$ to the density.
We made no attempt to optimize these exponents.

\section{From Decisions to Minimum Spanning Trees}\label{sec:reductions}

Three reductions lead from the threshold decision on crossed chains to the minimum spanning tree of arbitrary points.
We present them in this order, from the decision upward, which is the reverse of the order in which the algorithm applies them.
Each of them is stated as a lemma here and proved in the appendix; at the end of the section we combine them into the proof of \cref{thm:alg} and state two corollaries, one on closest pairs and clustering and one on the number of closest red--blue pairs.

\stepname{From decision to optimization.}
The algorithm of \cref{lem:decision} is fast only if the answer is ``no''.
A binary search for the smallest red--blue distance would also call it with thresholds for which the answer is ``yes'', and for these calls we have no time bound.
The following lemma shows how to avoid this.

\begin{lemma}[from decision to optimization]\label{lem:opt}
Let $c\ge1$ be a constant, and let $\mathcal A$ be a Las Vegas algorithm that, given crossed chains and a threshold $T>0$, decides whether some red--blue pair has squared distance less than $T$.
Suppose that the expected running time of $\mathcal A$ on crossed chains of size $u$ is $O\bigl(u\,\K(u)^c\bigr)$ whenever there is no such pair.
Then there is a Las Vegas algorithm that finds a closest red--blue pair of crossed chains of size $v$ in $O\bigl(v\,\K(v)^c\bigr)=O(v\log^cv)$ expected time.
The algorithm uses the exponent $c$, but not the constant that is hidden in the assumption.
\end{lemma}

The algorithm cuts each of the two chains into $32$ intervals.
This gives $1024$ \emph{pieces}, each of which consists of an interval of the red chain and an interval of the blue chain, and the algorithm treats the pieces in a random order.
It solves the first piece recursively and remembers the best pair found so far.
For every further piece it first asks $\mathcal A$ whether the piece contains a pair that is closer than the best pair so far, and it solves the piece recursively only if $\mathcal A$ does not answer ``no''.
In a random order, the expected number of pieces that improve the best pair is less than nine; for all other pieces the answer is ``no'', and for these $\mathcal A$ is fast.
To be safe against the calls whose answer is ``yes'', a call of $\mathcal A$ for a piece of size $u$ is stopped after
\[
W_g(u)=1024\,g\,u\,\K(u)^c
\]
steps, where $g$ is a number that we discuss in a moment, and a call that is stopped is treated like the answer ``yes''.
This is why a one-sided time bound suffices.
Suppose that $g$ is at least the constant that is hidden in the assumption of the lemma.
Then the budget $W_g(u)$ is at least $1024$ times the expected running time of a call with the answer ``no''.
By Markov's inequality, such a call is therefore stopped with probability at most $1/1024$, and the expected number of recursive calls is less than ten.

The algorithm does not know the hidden constant, and it therefore guesses it.
It makes attempts $j=0,1,2,\dots$: in attempt $j$ it carries out the procedure above with the guess $g=2^j$, and it stops the attempt after $4^j\,v\,\K(v)^c$ steps, where $v$ is the size of the input.
The first attempt that is not stopped returns its pair, which is a closest red--blue pair whatever the guess is.
An attempt whose guess is large enough is stopped only with a small probability, and for this reason all attempts together take only $O\bigl(v\,\K(v)^c\bigr)$ expected time.
\Cref{lem:opt} is a variant of the randomized optimization technique of \citet{chan1999}.
Its proof involves no geometry and is given in \cref{app:opt}.

\stepname{From separated pairs to crossed chains.}
The points of a separated pair need not be lined up in any way.
The next lemma shows that it suffices to solve BCP on crossed chains.

\begin{lemma}[crossed-chain cover]\label{lem:cover}
Given a separated pair $(R,B)$ of size $m$, one can compute in $O(m\log^3m)$ expected time a list of pairs in $R\times B$ and a list of crossed chains $(R_i,B_i)$ with $R_i\subseteq R$ and $B_i\subseteq B$, each with the two cubes of $(R,B)$, such that
\begin{enumerate}[label=(\roman*),nosep,leftmargin=*]
\item every closest red--blue pair of $(R,B)$ is in the list of pairs or belongs to $R_i\times B_i$ for some $i$, and
\item the number of listed pairs plus $\sum_i(|R_i|+|B_i|)$ is $O(m\log^2m)$.
\end{enumerate}
\end{lemma}

The proof has four steps.
First, it restricts the pairs of points that can be closest pairs.
In the plane that lies halfway between the two cubes, every point that can belong to a closest pair receives a convex polygon.
The polygon of a point is contained in the region of the plane for which this point is the nearest one of its color, so that polygons of the same color are disjoint; and the polygons of the two points of a closest pair intersect, namely in the point in which the segment between the two points crosses the plane.
Second, the pairs of intersecting polygons of different colors are covered by $O(m)$ single pairs and by products of a set of points of one color and a set of points of the other color, where the polygons of the first set have edges that cross a common strip of the plane, one above the other.
The strips are the nodes of a balanced tree, and this accounts for one factor $\log m$ in (ii).
Third, the points of the first set, in the order of these edges, are cut into a constant number of \emph{runs}, each of which advances in almost one direction.
Suppose that the points of a run are blue, and call its direction $e_2$.
Fourth, the red points of the product are not restricted so far.
However, if the difference $x'-x$ of two red points has a substantial component along $e_2$, then $\norm{x'-y}^2-\norm{x-y}^2$ is monotone in $y$ along the run.
Comparing $x$ and $x'$ at one blue point $y^*$ therefore rules out one of them for all blue points before $y^*$ or for all blue points after $y^*$, and a divide-and-conquer algorithm over the run exploits this; it accounts for the second factor $\log m$.
The red points that it cannot separate from each other have differences that are almost perpendicular to $e_2$.
These differences are also almost perpendicular to the direction $e_3$ from the red to the blue cube, because the distances from the plane of two points of one color that have polygons differ much less than their projections to the plane.
In $\RR^3$ this leaves a single direction $e_1$, so that these red points, ordered along $e_1$, form crossed chains together with the blue points of the run.
If the points of the run are red, the same holds with the two colors exchanged.
In this sense crossed chains are the hard core of the problem.
The proof is elementary but long, and it is given in \cref{app:cover}.

\stepname{From point sets to separated pairs.}
The third reduction is a variant of known ones \citep{aesw1991,callahankosaraju1993,krznaric1997}.

\begin{lemma}[reduction to separated pairs]\label{lem:wspd}
Given a set $P$ of $n\ge2$ distinct points, one can compute in $O(n\log n)$ time a family of pairs $(R_i,B_i)$ of disjoint nonempty subsets of $P$ such that
\begin{enumerate}[label=(\roman*),nosep,leftmargin=*]
\item each $(R_i,B_i)$ is a separated pair, which is computed together with its two cubes, or satisfies $|R_i|=|B_i|=1$;
\item $\sum_i(|R_i|+|B_i|)=O(n)$; and
\item whenever $e_i$ is a closest red--blue pair of $(R_i,B_i)$ for every $i$, the graph on $P$ with the edges $e_i$ contains a Euclidean minimum spanning tree of $P$.
\end{enumerate}
\end{lemma}

That an EMST can be assembled from closest pairs between subsets of the points is due to \citet{aesw1991}, and subsets that are far apart are obtained from the split tree of \citet{callahankosaraju1995}, a hierarchical decomposition of the point set by axis-parallel cuts.
We need pairs that are far apart and, at the same time, have linear total size.
We obtain them by removing a point from certain pairs in which it cannot be an endpoint of an edge of any EMST (\cref{app:separated}); that the reduction of the EMST problem to BCP need not lose a logarithmic factor was shown before by \citet{krznaric1997}.

\stepname{Putting the steps together.}
We can now prove the first of the two theorems.

\begin{proof}[Proof of \cref{thm:alg}]
Let $a\ge0$ be such that $\bfun(m)=O(m\log^am)$.
Points that coincide are found by sorting; the algorithm keeps one of them and joins the others to it by edges of length zero.
So we may assume that the $n$ points are distinct, and if $n=1$, nothing remains to be done.

The algorithm computes the pairs $(R_i,B_i)$ of \cref{lem:wspd}.
If $|R_i|=|B_i|=1$, the two points form the closest red--blue pair $e_i$.
Otherwise $(R_i,B_i)$ is a separated pair; the algorithm computes the two lists of \cref{lem:cover} and finds a closest red--blue pair of each of the crossed chains by \cref{lem:opt}, where $\mathcal A$ is the algorithm of \cref{lem:decision} and $c=a+5$.
The shortest of these pairs and of the listed pairs is a closest red--blue pair $e_i$ of $(R_i,B_i)$ by \cref{lem:cover}(i).
Finally the algorithm computes a minimum spanning tree of the graph with the $O(n)$ edges $e_i$ by Kruskal's algorithm.
By \cref{lem:wspd}(iii), this tree is an EMST.

For the running time, note first that the assumption of \cref{lem:opt} holds: by \cref{lem:decision} and the hypothesis on $\bfun$, the decision on crossed chains of size $u$ without a red--blue pair of squared distance less than $T$ takes $O(u\log^3u+u\log^{a+5}u)=O\bigl(u\,\K(u)^{a+5}\bigr)$ expected time.
Hence crossed chains of size $u\le n$ are handled in $O\bigl(u\,\K(n)^{a+5}\bigr)$ expected time.
By \cref{lem:wspd}(ii) and \cref{lem:cover}(ii), the sizes of all crossed chains sum to $O(n\log^2n)$.
Hence the total expected time for the crossed chains is $O\bigl(n\log^{a+7}n\bigr)$, which dominates the $O(n\log^3n)$ expected time of the other steps.
\end{proof}

The exponent of \cref{thm:main} is therefore the sum of $18$ for the size of markings (\cref{thm:count}), $5$ for the decision (\cref{lem:decision}) and $2$ for the crossed-chain cover (\cref{lem:cover}).
The constants that are hidden in our bounds are very large, and we made no attempt to reduce them.

\begin{remark}[worst case]\label{rem:worst}
If the algorithm is stopped after $n^2$ steps and replaced by Prim's algorithm, its running time is $O(n^2)$ for every outcome of the random bits, and the expected running time changes only by a constant factor (\cref{app:assembly}).
\end{remark}

\stepname{Consequences.}
\Cref{thm:main} gives exact algorithms with near-linear expected running time for several related problems in three dimensions.

\begin{corollary}[closest pairs and clustering]\label{cor:clustering}
For $n$ points in $\RR^3$, each of the following can be computed by a Las Vegas algorithm in $O\bigl(n\log^{25}n\bigr)$ expected time:
\begin{enumerate}[label=(\alph*),nosep,leftmargin=*]
\item a closest red--blue pair, when every point is colored red or blue and both colors occur;
\item for red and blue points as in \textup{(a)} and a given $\varepsilon>0$, whether some red point lies within distance $\varepsilon$ of some blue point, and also whether some red point lies at distance less than $\varepsilon$ from some blue point;
\item the single-linkage dendrogram;
\item the DBSCAN clustering for a given $\varepsilon>0$ and a constant value of $\minpts$.
\end{enumerate}
\end{corollary}

Each part follows from \cref{thm:main} by a standard argument; the proofs are given in \cref{app:assembly}.
For (a), an EMST of all points contains a closest red--blue pair \citep{aesw1991}.
Part (b) is the decision version of BCP, which \citet{gantao2015} call unit-spherical emptiness checking (USEC); both of its forms follow from (a).
For (c), the dendrogram records the order in which clusters are merged when the two closest clusters are merged repeatedly, and it is obtained by sorting the edges of an EMST \citep{gowerross1969}.
For (d), a point is a \emph{core point} of DBSCAN \citep{ester1996} if at least $\minpts$ points, including the point itself, lie within distance $\varepsilon$ of it, and two core points belong to the same cluster if and only if no edge on the path between them in an EMST of the core points is longer than $\varepsilon$.
Every other point is assigned to the clusters of the core points within distance $\varepsilon$ of it, or it is noise if there is none.
That $\minpts$ is a constant is used only to find the core points and these assignments, from the $\minpts-1$ nearest neighbors of every point.
\Citet{gantao2015} showed that DBSCAN in $\RR^3$ is at least as hard as USEC, and they wrote that a USEC algorithm with running time $o(n^{4/3})$ ``is widely believed to be impossible''.
By parts (b) and (d), both problems can be solved in near-linear expected time, the second one when $\minpts$ is a constant.

\stepname{The number of closest red--blue pairs.}
\Cref{thm:count} and \cref{lem:cover} together have a consequence that does not involve algorithms.

\begin{corollary}[number of closest red--blue pairs]\label{cor:count}
Let $P$ be a set of $n\ge2$ distinct points in $\RR^3$, each colored red or blue, such that both colors occur, and let $r$ be the smallest distance between a red and a blue point.
Then only $O(n\log^{20}n)$ pairs of a red and a blue point are at distance $r$.
\end{corollary}

The best previous bound was $O(n^{4/3})$; it follows from the bound $O(p^{2/3}q^{2/3}+p+q)$ of \citet{edelsbrunnersharir1990} for $p$ red and $q$ blue points.
\Citet{edelsbrunnerpach2026} stated the determination of the largest number of such pairs as an open problem and noted that no superlinear lower bound is known.
A linear number of such pairs is easy to obtain, for example with $n-1$ blue points on a sphere around a single red point, and \cref{cor:count} therefore determines the largest number up to a polylogarithmic factor.

The dimension matters here as well.
In the plane the number is at most $2n-4$ for $n\ge3$, because the segments between such pairs are the edges of a plane bipartite graph: no two of them cross, and none of them contains a further point of $P$.
In $\RR^4$ the number can be $n^2/4$ for even $n$: take $n/2$ red points on a circle of radius $1/\sqrt2$ around the origin and $n/2$ blue points on the circle of the same radius around the origin in the orthogonal plane.

The proof of \cref{cor:count} in \cref{app:assembly} uses the smallest red--blue distance as the threshold: if both chains of crossed chains are cut into intervals of three consecutive points, the closest red--blue pairs that consist of the middle points of two intervals form a marking, and \cref{thm:count} bounds its size.
\Cref{lem:cover} and a grid extend the bound to arbitrary point sets.

\section{Conclusion}\label{sec:conclusion}

Can an EMST of $n$ points in $\RR^3$ be computed in $O(n\log n)$ time?
The exponent $25$ of \cref{thm:main} has two sources (\cref{sec:reductions}): $18$ is the exponent in our bound on the size of markings, and $7$ is the cost of the algorithm itself, namely $5$ for the threshold decision and $2$ for the crossed-chain cover.
We have not tried to optimize either of them.
In particular, we do not know whether $\bfun(m)=O(m)$, that is, whether every marking on $m$ points for an admissible threshold has $O(m)$ pairs.
If this is true, then \cref{thm:alg} gives an algorithm with expected running time $O\bigl(n\log^7n\bigr)$, which differs from the algorithm of \cref{thm:main} only in the exponent that is used in \cref{lem:opt}; a further reduction of the exponent would require new ideas in the algorithm or in its analysis.

The second question is whether an EMST in $\RR^4$ can be computed in near-linear time; the best known bound for $\RR^4$ is $O(n^{4/3})$ expected time as well \citep{chanzheng2022}.
The dimension enters our proof in three places.
In the proof of the five-pair lemma, the directions perpendicular to the line through a red and a blue point form a plane, so that the directions of the two chains leave no room for a third one (\cref{sec:lemma}).
The endpoint test leads to lower envelopes of planes in $\RR^3$, which have linear size, whereas the lower envelope of $h$ hyperplanes in $\RR^4$ can have $\Theta(h^2)$ faces.
Finally, the crossed-chain cover is computed from diagrams in a plane (\cref{app:cover}).
An extension to $\RR^4$ would have to replace all three.
Moreover, the bound of \cref{thm:count} itself fails in $\RR^4$: on two short arcs of the two circles in the example that follows \cref{cor:count}, all red--blue pairs are at the same distance, and with the definitions of \cref{sec:prelim}, read in $\RR^4$, such points carry markings that contain a constant fraction of all red--blue pairs.

\section*{AI Methodology}

ChatGPT (OpenAI) provided ideas for parts of the proofs in this paper and was also used in preparing the manuscript.
The authors take full responsibility for the correctness and originality of all content, including references.

\bibliographystyle{abbrvnat}
\bibliography{refs}

\clearpage
\appendix
\section{Details of the Threshold Decision}\label{app:decision}

This appendix completes the proof of \cref{lem:decision}: it proves \cref{lem:cover_sampling}, describes how the tasks of \cref{sec:decision} are created and merged, and shows by an example that nearly tight pairs can be numerous.
We use the notation of \cref{sec:decision}.

\subsection{Proof of Lemma~\ref{lem:cover_sampling}}

Consider a task $(U,V)$ for a cell $I\times J$ with $|U|,|V|\ge2$, let $b=|U|+|V|$ and $k'=\K(b)$, and let $\Gamma$ be its failure graph.
We recall the algorithm.
At the beginning all points of $U\cup V$ are alive and $\cC$ is empty.
In round $j=0,1,\dots,k'$, with $p_j=2^{j-k'}$, the algorithm does the following.
\begin{enumerate}[label=(\alph*),nosep,leftmargin=*]
\item Every alive point is \emph{sampled} independently with probability $p_j$: the algorithm draws $k'-j$ random bits for the point, and the point is sampled if all of them are zero.
\item A batched query determines the alive points of $U$ that have a sampled alive neighbor in $V$, and a batched query with the roles of the chains exchanged determines the alive points of $V$ that have a sampled alive neighbor in $U$. Both queries refer to the sets of alive points at the beginning of the round.
\item All points that were found in (b) are put into $\cC$, and they are no longer alive.
\end{enumerate}

\stepname{The set $\cC$ is a cover.}
In round $k'$ every alive point is sampled.
Hence, if both vertices of an edge of $\Gamma$ are alive at the beginning of round $k'$, both are put into $\cC$; otherwise one of them has been put into $\cC$ earlier.

\stepname{Running time.}
A round consists of $O(b\log b)$ further steps, which include the drawing of the random bits, and of two batched queries, each of which takes $O(b\log b)$ expected time by \cref{prop:envelope}, as explained in \cref{sec:decision}.
There are $k'+1=O(\log b)$ rounds.

\stepname{The size of the cover.}
Fix a maximal matching of $\Gamma$ with $\nu$ edges, and let $B_0$ be the set of the $2\nu$ points that it matches.
Every edge of $\Gamma$ has a vertex in $B_0$, because the matching is maximal.
Hence all neighbors of a point outside $B_0$ lie in $B_0$.

We charge the points of $\cC\setminus B_0$ to the points of $B_0$.
When a point $z\notin B_0$ is put into $\cC$ in some round, it has at least one sampled alive neighbor, and we give one unit of charge to each of its sampled alive neighbors; all of them lie in $B_0$.
Then $|\cC\setminus B_0|$ is at most the total charge.

Fix a point $z_0\in B_0$.
For a round $j$, let $d_j$ be the number of alive neighbors of $z_0$ at the beginning of the round if $z_0$ is alive then, and $d_j=0$ otherwise.
The point $z_0$ receives charge in round $j$ only if it is alive and sampled, and then it receives at most $d_j$ units.
Given the history before the round, the expected charge that $z_0$ receives in round $j$ is therefore at most $p_jd_j$.
We bound the expectation of $\sum_jp_jd_j$.
First, $p_0d_0\le2^{-k'}b\le1/2$, because $2^{k'}\ge2b$.
Now let $j<k'$, and let $z_0$ be alive at the beginning of round $j$.
If one of its $d_j$ alive neighbors is sampled in round $j$, then $z_0$ is put into $\cC$ and $d_{j+1}=0$; this happens with probability $1-(1-p_j)^{d_j}$.
Otherwise $d_{j+1}\le d_j$.
Since $p_{j+1}=2p_j$, we get, given the history before round $j$,
\[
\EE\bigl[p_{j+1}d_{j+1}\bigr]\le2p_jd_j\,(1-p_j)^{d_j}\le2\,\bigl(1-(1-p_j)^{d_j}\bigr),
\]
where the last step uses $1-(1-p)^d=p\sum_{i<d}(1-p)^i\ge pd\,(1-p)^d$.
The right-hand side is twice the conditional probability that $z_0$ ceases to be alive in round $j$.
This happens in at most one round, so that the expectations of $p_{j+1}d_{j+1}$ sum to at most $2$ over all $j<k'$.
Hence the expected charge of $z_0$ is at most $1/2+2$, and
\[
\EE\,|\cC|\le|B_0|+\bigl(\tfrac12+2\bigr)\,|B_0|=7\nu .
\]
This proves \cref{lem:cover_sampling}.
The bound holds for the conditional expectation given the task, that is, given all random choices that were made before the task is processed.

\subsection{Creating and merging the tasks}

\stepname{Preparation.}
Each chain is stored in an array in the order of the chain, so that a node is a range of positions.
The nodes of a chain form a binary tree with $O(m)$ nodes, which is computed in $O(m)$ time.
The sets $U$ and $V$ of a task are stored as lists that are sorted by position.
For a task for a cell $I\times J$, the nearest endpoints $\hat x$ and $\hat y$ of its active points and the functions and points of \cref{lem:test}(iii) are computed in constant time per point.

\stepname{Rounds.}
The algorithm works in rounds, and the round with number $\ell=0,1,2,\dots$ processes the cells whose depths sum to $\ell$.
The first round processes the task $(R,B)$ for the cell $R\times B$.
All tasks that are created in one round are tasks for cells of the next round.
They are written as records that consist of a cell, a color and a point, and the records are sorted by cell, color and position of the point in its chain.
After duplicates have been removed, the records of a cell form the merged task of the cell, and its two lists are sorted.
A merged task contains all pairs of the tasks from which it arises.
It can contain further pairs of $R\times B$; this does no harm, because the correctness proof in \cref{sec:decision} uses only that no pair is lost.
Only cells that receive a task are ever touched.
A round creates at most $2m$ records for each of the $O(m^2)$ cells, so that sorting takes $O(\log m)$ time per record.
The depths of a cell sum to less than $2\K(m)$, so that there are fewer than $2\K(m)$ rounds.

\stepname{Accounting.}
In the notation of the proof of \cref{lem:decision}, the round for the depth sum $\ell$ processes its tasks in $O(A_\ell\log^2m)$ expected time, and it creates at most $A_\ell+2B_\ell$ records, which it sorts in $O((A_\ell+B_\ell)\log m)$ time.
The expected value of $\sum_\ell(A_\ell+B_\ell)$ is $O\bigl(k\,(m+k^2\bfun(m))\bigr)$ with $k=\K(m)$, as shown there.
Hence the bookkeeping does not change the bound of \cref{lem:decision}.

\subsection{Nearly tight pairs can be numerous}

\begin{remark}\label{rem:manytight}
The condition on shared points in \cref{def:marking} cannot be dropped: the number of nearly tight pairs is not bounded by a near-linear function, even for an admissible threshold.
For an integer $j\ge1$ and a number $L\ge100j$, let the red chain consist of the points $x_a=(a,0,a^2/(2L))$ and the blue chain of the points $y_b=(0,b,L-b^2/(2L))$, where $a,b\in\{-j,\dots,j\}$, ordered by $a$ and by $b$.
These are crossed chains with cubes of side length $2j$, and
\[
\norm{x_a-y_b}^2=L^2+\frac{(a^2+b^2)^2}{4L^2}.
\]
The threshold $T=L^2$ is admissible.
Let each chain be a single interval, so that $R\times B$ is the only cell.
Then $\rad(x_a)\ge j-|a|$ and $\rad(y_b)\ge j-|b|$.
For $|a|,|b|\le j/3$, the pair $(x_a,y_b)$ is nearly tight: its squared distance exceeds $T$ by at most $j^4/(81L^2)$, and its tolerance is at least $(2j/3)^4/(2L^2)=8j^4/(81L^2)$.
Thus a constant fraction of the $(2j+1)^2$ pairs is nearly tight, whereas a marking contains at most $2j+1$ of them.
This is why the algorithm of \cref{sec:decision} never lists the pairs that fail the endpoint test.
\end{remark}

\section{Proof of Theorem~\ref{thm:count}}\label{app:counting}

This appendix proves \cref{thm:count}: a marking for an admissible threshold on crossed chains of size $m$ has $O(m\log^{18}m)$ pairs.
We use the setting and the notation of \cref{sec:lemma}, and we follow the four steps that are outlined in \cref{sec:lemmatothm}.
\Cref{app:setting} fixes the notation and reduces the theorem to short pieces of the two chains.
\Cref{app:frames,app:cycle,app:arcs,app:records} provide the tools: a comparison of the frames of two pairs that share a point, two geometric lemmas that are derived from it and from \cref{lem:arms,lem:mixed}, and a combinatorial lemma on distances.
\Cref{app:layers} bounds markings in which the points of one chain lie on scales that are far apart.
\Cref{app:flanked,app:scale,app:paths} select the pairs and the two-step paths on which the five-pair lemma can be used, \cref{app:encoding} contains the encoding argument, and \cref{app:proofcount} puts the parts together.

\subsection{Setting, notation, and the reduction to short pieces}\label{app:setting}

Let $(R,B)$ be crossed chains of size $m$ with partitions of the two chains into intervals, let $T$ be an admissible threshold, and let $M$ be a marking.
As in \cref{sec:lemma}, we scale all lengths such that $T=1$, we write $F(x,y)=\norm{x-y}^2-1$ for the slack, and $e_1,e_2,e_3$ are the vectors of \cref{def:chains}.
Let $k=\K(m)$.
We have to show that $|M|\le Cmk^{18}$ for an absolute constant $C$.

\stepname{Large $k$.}
Since $2^k\ge2m$, we have $|M|\le m^2\le2^{k-1}m$.
Hence the bound is trivial if $k$ is bounded by an absolute constant, and we assume throughout that $k\ge k_0$, where $k_0$ is an absolute constant that is large enough for the finitely many estimates below in which we say ``if $k$ is large enough''.

\stepname{Constants.}
We write $A\lesssim A'$ if $A\le CA'$ for an absolute constant $C$, and $A\asymp A'$ if $A\lesssim A'$ and $A'\lesssim A$.
We fix an absolute constant $\eps\in(0,\eps_0]$, where $\eps_0\le10^{-3}$ is the constant of \cref{lem:five}.
The constants that are hidden in $\lesssim$ and $\asymp$ never depend on $\eps$, and we choose $\eps$ so small that the finitely many estimates below in which we say ``if $\eps$ is small enough'' hold.
We also fix $\alpha=1/\lceil100/\eps\rceil$, so that $\alpha\le\eps/100$ and $1/\alpha$ is an integer.
In bounds on numbers of pairs, the constants hidden in the $O$-notation may depend on $\eps$ and $\alpha$, which are absolute constants.
Finally,
\[
G=2^{20k}\qquad\text{and}\qquad P_0=20k+2 .
\]

\stepname{Projections.}
For a red point $x$ let $\pi(x)=\ip{x}{e_1}$, and for a blue point $y$ let $\pi(y)=\ip{y}{e_2}$.
For two points $z,z'$ of the same chain we call $d(z,z')=\abs{\pi(z)-\pi(z')}$ their \emph{projection distance}.
By \cref{def:chains}, the unit vector in the direction of a forward chord of the red chain has inner product at least $c_0=1-0.05^2/2$ with $e_1$, and likewise for the blue chain and $e_2$.
Hence $\pi$ is strictly increasing along each chain, and
\begin{equation}\label{eq:proj}
c_0\norm{z-z'}\le d(z,z')\le\norm{z-z'}\qquad\text{for any two points $z,z'$ of the same chain.}
\end{equation}

\stepname{Symmetries.}
If we reverse the order of the red chain, we obtain crossed chains again, with $-e_1$ in place of $e_1$; intervals, radii and markings do not change.
If we exchange the two colors, we obtain crossed chains with $e_2,e_1,-e_3$ in place of $e_1,e_2,e_3$.
All statements below are proved for arbitrary crossed chains.
They may therefore be applied to the crossed chains that arise from the given ones by such a reversal or exchange, with the neighbor lists, the flanks, the frames and the arcs of those chains.
We use this freely: a statement that is formulated for red points, or for one direction along a chain, also holds for blue points and for the other direction.

\stepname{Bins.}
For an integer $i$, the red points $x$ with $\lfloor2\pi(x)/\eps\rfloor=i$ form a \emph{bin}, and so do the blue points $y$ with $\lfloor2\pi(y)/\eps\rfloor=i$.
Any two points of the same chain are at distance less than $1/8$, so that each chain meets $O(1/\eps)=O(1)$ bins.
A subset of a marking is a marking.
It therefore suffices to bound, for each pair of a bin of red points and a bin of blue points, the number of pairs of the marking between the two bins.
Every point lies in one bin, and every bin occurs in $O(1)$ pairs of bins; so if the pairs of the marking between two bins with $v$ points in total number at most $Cvk^{18}$, then $|M|=O(mk^{18})$.

\stepname{The local setting.}
From now on we fix one bin of red points and one bin of blue points.
With a slight abuse of notation, $R$ and $B$ denote the sets of points of these two bins, $v=|R|+|B|\le m$ is their number, and $M$ denotes the set of the pairs of the given marking that lie in $R\times B$.
The chains, the partitions and the radii are those of the given crossed chains.
Thus $M$ is a marking, and by \eqref{eq:proj}
\begin{equation}\label{eq:bin}
d(z,z')\le\eps/2\quad\text{and}\quad\norm{z-z'}<\eps\qquad\text{for any two points $z,z'$ of $R$, and for any two points of $B$.}
\end{equation}
Our goal is the following statement, which is proved in \cref{app:proofcount}.

\begin{claim}\label{claim:local}
In the local setting, $|M|=O(vk^{18})$.
\end{claim}

\stepname{Neighbors, arms and frames.}
For a point $z\in R\cup B$, its \emph{neighbor list} $N(z)$ consists of the points that form a pair of $M$ with $z$, ordered by their projections; the \emph{rank} of a neighbor is its position in this list.
For $z'\in N(z)$ and a number $\varrho\ge0$, the \emph{ball} of radius $\varrho$ around $z'$ in $N(z)$ is the set of all $w\in N(z)$ with $d(w,z')\le\varrho$; it contains $z'$.
Arms, flanks and frames (\cref{def:arms,lem:arms}) always refer to $M$, also when we consider a subset of $M$.
By \eqref{eq:bin} every arm is shorter than $\eps\le1/200$, so that \cref{lem:arms} applies to every pair with flanks.
We recall the facts about arms that we use.
Two distinct points $z',z''$ of the same neighbor list lie in different intervals, and therefore, as in \eqref{eq:armradius},
\begin{equation}\label{eq:nbrradius}
\rad(z')\le\norm{z'-z''}\qquad\text{and}\qquad\rad(z'')\le\norm{z'-z''}.
\end{equation}
In particular, a pair $(x,y)\in M$ with flanks whose red arms have length at most $\lambda$ and whose blue arms have length at most $\mu$ satisfies $2F(x,y)<\lambda^2\mu^2$ by \eqref{eq:markslack}.
Moreover, the proof of \cref{lem:arms} shows that every frame $(n,e,f)$, every red arm $U$ and every blue arm $V$ of the same pair satisfy
\begin{equation}\label{eq:framefacts}
\norm{e-e_1}\le0.06,\qquad\ip{f}{e_2}>0.98,\qquad\abs{\ip{U}{e}}\ge\norm{U}/2,\qquad\abs{\ip{V}{f}}\ge\norm{V}/2,
\end{equation}
where $\ip{U}{e}>0$ if and only if $U$ points to a later point of the red chain.

\stepname{Rank trees.}
A \emph{rank tree} on a finite linearly ordered set is the binary tree whose root is the whole set and in which every node with $h\ge2$ elements has two children, the set of its first $\lceil h/2\rceil$ elements and the set of the remaining ones.
Its nodes are intervals of the order, its leaves are the single elements, and for a set of at most $m$ elements its height is at most $k$.
We write $\operatorname{lca}$ for the lowest common ancestor of two elements or nodes.
For every integer $j\ge0$, the nodes of depth $j$ together with the leaves of smaller depth form a partition of the set.
If the set consists of points of one chain, ordered along the chain, then the \emph{cut} of an internal node $L$ is the number halfway between the projections of the last point of its first child and the first point of its second child, and for a point $z$ of $L$ we write $a_L(z)>0$ for the distance of $\pi(z)$ from the cut of $L$.

\subsection{Comparing the frames of two pairs that share a point}\label{app:frames}

The frame of a pair with flanks depends on the pair.
The first tool shows that it changes little when we pass from a pair to another pair with the same red point or with the same blue point.
It is used in \cref{app:cycle,app:arcs} to carry a frame along a path in $M$.

\begin{lemma}[comparing frames]\label{lem:frames}
Let $(x,y)$ and $(\tilde x,\tilde y)$ be two distinct pairs of $M$ that share a point, each with flanks, and let $(n,e,f)$ and $(\tilde n,\tilde e,\tilde f)$ be their frames.
Let $Z$ be the diameter of the set that consists of $x$, $\tilde x$ and the red flanks of the two pairs, and let $H$ be the diameter of the set that consists of $y$, $\tilde y$ and the blue flanks of the two pairs.
\begin{enumerate}[label=(\roman*),nosep,leftmargin=*]
\item If $x=\tilde x$, then $\norm{e-\tilde e}\lesssim ZH$, $\norm{n-\tilde n}\le2H$ and $\norm{f-\tilde f}\lesssim H$.
\item If $y=\tilde y$, then $\norm{f-\tilde f}\lesssim ZH$, $\norm{n-\tilde n}\le2Z$ and $\norm{e-\tilde e}\lesssim Z$.
\end{enumerate}
In both cases, $\norm{e-\tilde e}\lesssim Z$ and $\norm{f-\tilde f}\lesssim H$.
\end{lemma}

\begin{proof}
(i) Let $V=\tilde y-y$ and $g=V/\norm{V}$.
Since $(x,\tilde y)\in M$, the vector $V$ is a blue arm of $(x,y)$, and $-V$ is a blue arm of $(x,\tilde y)$.
The flanks of both pairs have red arms of length at most $Z$ and blue arms of length at most $H$, and $\norm{V}\le H$.
Hence \cref{lem:arms}, applied to each of the two pairs, gives
\[
\abs{\ip{g}{e}}\le24ZH\qquad\text{and}\qquad\abs{\ip{g}{\tilde e}}\le24ZH .
\]
The vector $\tilde e$ is orthogonal to $\tilde y-x$.
Therefore $\ip{\tilde e}{y-x}=-\ip{\tilde e}{V}$, and since $\norm{y-x}\ge1$ and $\norm{V}\le1$, we obtain $\abs{\ip{\tilde e}{n}}\le24ZH$.
We expand $g$ in the orthonormal basis $(n,e,f)$:
\[
\ip{\tilde e}{g}=\ip{\tilde e}{n}\ip{g}{n}+\ip{\tilde e}{e}\ip{g}{e}+\ip{\tilde e}{f}\ip{g}{f}.
\]
By \eqref{eq:framefacts}, $\abs{\ip{g}{f}}\ge1/2$, and the other three products are at most $24ZH$ in absolute value.
Hence $\abs{\ip{\tilde e}{f}}\le144ZH$.
Both $e$ and $\tilde e$ are at distance at most $0.06$ from $e_1$, so that $\ip{\tilde e}{e}>0$, and we obtain
\[
\norm{\tilde e-e}^2=2-2\ip{\tilde e}{e}\le2\bigl(1-\ip{\tilde e}{e}^2\bigr)=2\bigl(\ip{\tilde e}{n}^2+\ip{\tilde e}{f}^2\bigr)\lesssim Z^2H^2 .
\]
The vectors $y-x$ and $\tilde y-x$ have length at least $1$ and differ by $V$, which gives $\norm{n-\tilde n}\le2\norm{V}\le2H$.
Finally, $f$ is orthogonal to $n$ and $e$, so that $f=\pm\,n\times e$, and the sign is the same for all frames: $n\times e$ is at distance at most $0.11+0.06$ from $e_3\times e_1=\pm e_2$, and $\ip{f}{e_2}>0$.
Hence $\norm{f-\tilde f}\le\norm{n-\tilde n}+\norm{e-\tilde e}\lesssim H$.

(ii) This is symmetric.
Let $U=\tilde x-x$ and $r=U/\norm{U}$.
The vector $U$ is a red arm of $(x,y)$, and $-U$ is a red arm of $(\tilde x,y)$, so that \cref{lem:arms} gives $\abs{\ip{r}{f}}\le36ZH$ and $\abs{\ip{r}{\tilde f}}\le36ZH$.
Since $\tilde f$ is orthogonal to $y-\tilde x$, we have $\ip{\tilde f}{y-x}=\ip{\tilde f}{U}$ and hence $\abs{\ip{\tilde f}{n}}\le36ZH$.
Expanding $r$ in the basis $(n,e,f)$ and using $\abs{\ip{r}{e}}\ge1/2$ gives $\abs{\ip{\tilde f}{e}}\lesssim ZH$.
Both $f$ and $\tilde f$ have inner product greater than $0.98$ with $e_2$, so that $\ip{\tilde f}{f}>0$, and $\norm{\tilde f-f}\lesssim ZH$ follows as before.
Moreover, $\norm{n-\tilde n}\le2\norm{U}\le2Z$, and $e=\pm f\times n$ with the same sign for all frames, so that $\norm{e-\tilde e}\lesssim Z$.

The last statement holds because $Z,H\le1$.
\end{proof}

\subsection{No cycle across distant scales}\label{app:cycle}

A \emph{path} in $M$ is a sequence of points, alternately red and blue, in which any two consecutive points form a pair of $M$; it is \emph{simple} if its points are distinct.
The second tool excludes a cycle in $M$ of the following shape: most of the cycle lives on small scales $Z$ and $H$ on the two chains, and one pair $(P,Q)$ of the cycle has both of its points far away on these scales.
It is the geometric input for the count of markings whose points lie on scales that are far apart (\cref{app:layers}).

\begin{lemma}[no cycle across distant scales]\label{lem:cycle}
There do not exist a simple path $P,y_1,x_1,\dots,y_j,x_j,Q$ in $M$ with $j\ge1$, where $P$ and the points $x_i$ are red and $Q$ and the points $y_i$ are blue, flanks of the $2j-1$ pairs $(x_i,y_i)$, $1\le i\le j$, and $(x_i,y_{i+1})$, $1\le i<j$, of the path, numbers $Z,H>0$, and points $P^*\in R$ and $Q^*\in B$ with the following properties.
\begin{enumerate}[label=(\alph*),nosep,leftmargin=*]
\item $(P,Q)\in M$.
\item Any two points among $x_1,\dots,x_j$ and the red flanks have projection distance at most $Z$, and any two points among $y_1,\dots,y_j$ and the blue flanks have projection distance at most $H$.
\item $P^*$ lies between $x_1$ and $P$ in the red chain, it lies in another interval than $P$, and $d(P^*,x_1)\ge(G-1)Z$; likewise, $Q^*$ lies between $y_1$ and $Q$ in the blue chain, it lies in another interval than $Q$, and $d(Q^*,y_1)\ge(G-1)H$.
\end{enumerate}
\end{lemma}

The pairs in (b) are the pairs of the path other than the first pair $(P,y_1)$ and the last pair $(x_j,Q)$; we call them the \emph{inner pairs}.
The idea of the proof is to apply the inequality \eqref{eq:mixedineq} of \cref{lem:mixed} to the base pair $(x_1,y_1)$ and the far points $P$ and $Q$.
The frames along the inner pairs are almost the same, and therefore the displacement from $x_1$ to $P$ and the displacement from $y_1$ to $Q$ are almost orthogonal in the tangent plane.
Then \eqref{eq:mixedineq} shows that the slack of $(P,Q)$ is almost $X^2Y^2/2$, where $X$ and $Y$ are the lengths of the two displacements.
This is too large for a pair of $M$, because the points $P^*$ and $Q^*$ make the radii of $P$ and $Q$ smaller than $X$ and $Y$ by relative amounts of order $GZ/X$ and $GH/Y$, which exceed the relative error of the lower bound on the slack.

\begin{proof}
Suppose that such a configuration exists.
Let $U=P-x_1$ and $V=Q-y_1$, and let $X=\norm{U}$ and $Y=\norm{V}$.
By (c) and \eqref{eq:proj},
\begin{equation}\label{eq:cycleXY}
X\ge d(P,x_1)\ge d(P^*,x_1)\ge(G-1)Z\qquad\text{and}\qquad Y\ge(G-1)H .
\end{equation}
By (b) and \eqref{eq:proj}, the points in (b) have distance at most $2Z$ and $2H$ from each other, respectively; in particular, the flanks of the inner pairs have red arms of length at most $2Z$ and blue arms of length at most $2H$.
We number the inner pairs along the path as $\mathfrak p_0=(x_1,y_1)$, $\mathfrak p_1=(x_1,y_2)$, $\mathfrak p_2=(x_2,y_2)$, and so on up to $\mathfrak p_{2j-2}=(x_j,y_j)$, and we write $(n^{(i)},e^{(i)},f^{(i)})$ for the frame of $\mathfrak p_i$.
The path is simple, so that $2j\le m$.

\emph{Step 1: the frames along the path.}
Two consecutive inner pairs share a point.
By \cref{lem:frames}, $\norm{e^{(i+1)}-e^{(i)}}\lesssim Z$ and $\norm{f^{(i+1)}-f^{(i)}}\lesssim H$, and hence
\begin{equation}\label{eq:cycleframes}
\norm{e^{(i)}-e^{(0)}}\lesssim mZ,\qquad\norm{f^{(i)}-f^{(0)}}\lesssim mH,\qquad\abs{\ip{e^{(0)}}{n^{(i)}}}=\abs{\ip{e^{(0)}-e^{(i)}}{n^{(i)}}}\lesssim mZ .
\end{equation}
We claim that also
\begin{equation}\label{eq:cycleef}
\abs{\ip{e^{(0)}}{f^{(i)}}}\lesssim m^2ZH .
\end{equation}
Since $\ip{e^{(0)}}{f^{(0)}}=0$, it suffices to show that $\abs{\ip{e^{(0)}}{f^{(i+1)}-f^{(i)}}}\lesssim mZH$ for every $i$.
We have $\ip{e^{(0)}}{f^{(i+1)}-f^{(i)}}=\ip{e^{(0)}-e^{(i)}}{f^{(i+1)}-f^{(i)}}+\ip{e^{(i)}}{f^{(i+1)}}$, because $e^{(i)}$ is orthogonal to $f^{(i)}$.
The first term is $O(mZ\cdot H)$ by \eqref{eq:cycleframes}.
For the second term we distinguish two cases.
If $\mathfrak p_i$ and $\mathfrak p_{i+1}$ share their blue point, then $\norm{f^{(i+1)}-f^{(i)}}\lesssim ZH$ by \cref{lem:frames}(ii), and $\ip{e^{(i)}}{f^{(i+1)}}=\ip{e^{(i)}}{f^{(i+1)}-f^{(i)}}$.
If they share their red point, then $\norm{e^{(i+1)}-e^{(i)}}\lesssim ZH$ by \cref{lem:frames}(i), and $\ip{e^{(i)}}{f^{(i+1)}}=\ip{e^{(i)}-e^{(i+1)}}{f^{(i+1)}}$.
In both cases the second term is $O(ZH)$.

\emph{Step 2: the red displacement.}
Since $(P,y_1)\in M$, the vector $U$ is a red arm of $\mathfrak p_0$.
By \cref{lem:arms} and \eqref{eq:cycleXY},
\[
\abs{\ip{U}{f^{(0)}}}\le18\,(X+2Z)\cdot2H\cdot X\lesssim X^2H .
\]

\emph{Step 3: the blue displacement.}
We write $V=V_1+\dots+V_j$ with $V_i=y_{i+1}-y_i$ for $i<j$ and $V_j=Q-y_j$.
The vector $V_i$ is a blue arm of the inner pair $(x_i,y_i)$, because $(x_i,y_{i+1})\in M$ for $i<j$ and $(x_j,Q)\in M$.
Its length $v_i$ is at most $2H$ for $i<j$, and $v_j\le Y+2H\le3Y$ by \eqref{eq:cycleXY}.
Let $(n,e,f)$ be the frame of $(x_i,y_i)$.
\Cref{lem:arms} gives $\abs{\ip{V_i}{e}}\le12\,(v_i+2H)\cdot2Z\cdot v_i$ and $\abs{\ip{V_i}{n}}\le v_i^2$.
We expand $e^{(0)}$ in the basis $(n,e,f)$ and use \eqref{eq:cycleframes} and \eqref{eq:cycleef}:
\[
\abs{\ip{V_i}{e^{(0)}}}\le\abs{\ip{V_i}{e}}+v_i\,\abs{\ip{f}{e^{(0)}}}+v_i^2\,\abs{\ip{n}{e^{(0)}}}
\lesssim Z(v_i+H)v_i+m^2ZHv_i+mZv_i^2\lesssim m^2ZY^2 ,
\]
where the last step uses $v_i\le3Y$ and $H\le Y$.
Summing over the at most $m$ indices $i$ gives $\abs{\ip{V}{e^{(0)}}}\lesssim m^3ZY^2$.

\emph{Step 4: a lower bound for the slack of $(P,Q)$.}
We apply \eqref{eq:mixedineq} to the base pair $(x_1,y_1)$ with $x'=P$ and $y'=Q$.
All slacks are nonnegative, and $2F(x_1,y_1)<(2Z)^2(2H)^2$, as noted after \eqref{eq:nbrradius}.
The projections of $U$ and $V$ to the tangent plane of $(x_1,y_1)$ satisfy
\[
\abs{\ip{U^\perp}{V^\perp}}\le\abs{\ip{U}{e^{(0)}}}\abs{\ip{V}{e^{(0)}}}+\abs{\ip{U}{f^{(0)}}}\abs{\ip{V}{f^{(0)}}}\lesssim X\cdot m^3ZY^2+X^2H\cdot Y
\]
by Steps 2 and~3.
With \eqref{eq:cycleXY} we obtain, for an absolute constant $C'$,
\begin{equation}\label{eq:cyclelower}
2F(P,Q)\ \ge\ X^2Y^2\Bigl(1-C'm^3\Bigl(\frac ZX+\frac HY\Bigr)\Bigr).
\end{equation}

\emph{Step 5: an upper bound for the slack of $(P,Q)$.}
Let $w$ be the unit vector in the direction of $P-P^*$.
The vectors $P^*-x_1$ and $P-P^*$ are both forward chords or both reversed forward chords, so that $\ip{P^*-x_1}{w}\ge0.995\,\norm{P^*-x_1}$ by \eqref{eq:chords}.
Since $P^*$ and $P$ lie in different intervals, \cref{fact:radius} gives $\rad(P)\le\norm{P-P^*}$, and therefore
\[
X\ge\ip{P-x_1}{w}=\norm{P-P^*}+\ip{P^*-x_1}{w}\ge\rad(P)+0.995\,(G-1)Z .
\]
Thus $\rad(P)\le X(1-a)$ with $a=0.9\,(G-1)Z/X\in[0,1]$, and in the same way $\rad(Q)\le Y(1-b)$ with $b=0.9\,(G-1)H/Y\in[0,1]$.
Since $(1-a)^2(1-b)^2\le(1-a)(1-b)\le1-(a+b)/2$, the pair $(P,Q)\in M$ satisfies
\[
2F(P,Q)<\rad(P)^2\rad(Q)^2\le X^2Y^2\Bigl(1-0.45\,(G-1)\Bigl(\frac ZX+\frac HY\Bigr)\Bigr).
\]
Together with \eqref{eq:cyclelower} this gives $0.45\,(G-1)<C'm^3$.
But $G=2^{20k}\ge(2m)^{20}$, which is a contradiction if $k$ is large enough.
\end{proof}

\subsection{Comparison of arcs}\label{app:arcs}

The third tool compares two paths in $M$ that end at the same red point.
A red neighbor of a blue point $y$ is at distance almost exactly $1$ from $y$, and by \cref{lem:arms} the red neighbors of $y$ near a fixed one lie almost on a line.
Hence they lie close to a circle of radius $1$ around $y$.
We attach such a circular arc to a pair of $M$ and compare the arcs of two pairs whose blue points have a common red neighbor $z$: near $z$ the two arcs almost coincide, and when we follow them back, the distances between their positions and their velocities record the two scales of the configuration.

\stepname{Arcs.}
Let $(x,y)\in M$ be a pair with flanks and with frame $(n,e,f)$.
The \emph{arc} of $(x,y)$ with respect to these flanks is the curve
\[
\gamma_{xy}(\theta)=y-\sqrt{1-\theta^2}\,n+\theta\,e,\qquad\abs{\theta}\le1/8 .
\]
It is a piece of the circle of radius $1$ around $y$ in the plane through $y$ that is spanned by $n$ and $e$.
Since $x=y-\norm{y-x}\,n$ and $\norm{y-x}\ge1$,
\begin{equation}\label{eq:arcstart}
\norm{\gamma_{xy}(0)-x}=\norm{y-x}-1\le F(x,y).
\end{equation}
We parametrize the arc by the projection to $e_1$.
By \eqref{eq:framefacts} and \cref{def:chains}, $\ip{e_1}{e}\ge0.99$ and $\abs{\ip{e_1}{n}}\le0.11$, so that the derivative of $\ip{e_1}{\gamma_{xy}(\theta)}$ with respect to $\theta$ lies between $0.9$ and $1.02$.
For a real number $q$ with $\abs{q-\pi(x)}\le0.1$ we let $P_{xy}(q)$ be the point of the arc with $\ip{e_1}{P_{xy}(q)}=q$, and we write $\dot P_{xy}$ and $\ddot P_{xy}$ for the derivatives of $P_{xy}$ with respect to $q$.
Then $\ip{e_1}{\dot P_{xy}}=1$ and
\begin{equation}\label{eq:arcspeed}
1\le\norm{\dot P_{xy}}\le2 .
\end{equation}
The motion on a circle of radius $1$ has an acceleration whose component towards the center $y$ is the square of the speed and whose remaining component is parallel to the velocity; together with $\ip{e_1}{\ddot P_{xy}}=0$ this gives the differential equation
\begin{equation}\label{eq:arcode}
\ddot P_{xy}=\Phi(\dot P_{xy})\,(y-P_{xy}),\qquad\text{where}\quad\Phi(W)\,b=\norm{W}^2\bigl(b-\ip{e_1}{b}\,W\bigr).
\end{equation}
For $\norm{W}\le2$, the linear map $\Phi(W)$ has norm at most $12$, and $\Phi$ is Lipschitz with an absolute constant.

\stepname{The configuration.}
A \emph{walk} is a quintuple $(x,y,z,y',x')$ of points $x,z,x'\in R$ and $y,y'\in B$ with $y\ne y'$ such that $(x,y)$, $(z,y)$, $(z,y')$ and $(x',y')$ belong to $M$.
We measure red points from an origin: let $o$ be a real number and $\tau(x)=\pi(x)-o$.
We consider a walk and numbers $t,d,S>0$ with the following properties.
\begin{enumerate}[label=(W\arabic*),nosep,leftmargin=*]
\item $t=\tau(z)\le\eps$, $\abs{\tau(x)}\le\eps t$, $\abs{\tau(x')}\le\eps t$, and $d=d(y,y')$.
\item The four pairs of the walk have flanks whose blue arms have length at most $\eps d$. The red arms of the flanks of $(x,y)$ and $(x',y')$ have length at most $\eps t$, and the red arms of the flanks of $(z,y)$ and $(z,y')$ have length at most $2S$.
\item Either $S=\eps t$ (the \emph{short case}), or $t\le S\le\eps$ (the \emph{long case}).
\end{enumerate}
Thus $x$ and $x'$ lie close to the origin, $z$ lies at distance $t$ from it, and $d$ is the distance of the two blue points.
We write $P(q)=P_{xy}(q+o)$ and $P'(q)=P_{x'y'}(q+o)$ for the two arcs as functions of $q=\tau$, and
\[
\Delta P=P-P',\qquad\Delta\dot P=\dot P-\dot P',\qquad Q=\norm{\Delta\dot P(0)},\qquad J=\norm{\Delta P(0)} .
\]

\begin{lemma}[comparison of arcs]\label{lem:arcs}
Consider a walk $(x,y,z,y',x')$ with \textup{(W1)--(W3)}.
\begin{enumerate}[label=(\roman*),nosep,leftmargin=*]
\item $Q\lesssim(S+t)\,d$ and $\norm{\Delta P(0)+t\,\Delta\dot P(0)}\lesssim t^2d$.
Consequently, there is an absolute constant $C_*$ such that $Q>C_*td$ implies $tQ/2\le J\le2tQ$.
\item In the long case, $td^2\lesssim\ip{\dot P(0)}{y'-y}\lesssim Qd$ and $td^2\lesssim\ip{\dot P'(0)}{y-y'}\lesssim Qd$; in particular, $td\lesssim Q\lesssim Sd$.
\item In the short case, let $u,u'\in B$ be such that $(x,u)$ and $(x',u')$ are pairs of $M$ that have flanks with red arms of length at most $\eps t$ and blue arms of length at most $\eps d$, and such that $d(y,u)\le d$, $d(y',u')\le d$ and $d/100\le d(u,u')\le2d$.
If $u=y$, let the flanks of $(x,u)$ be those of $(x,y)$ in \textup{(W2)}, and likewise if $u'=y'$.
Then
\[
\norm{u-u'}\asymp d,\qquad\Norm{\dot P_{xu}(o)-\dot P_{x'u'}(o)}\asymp td,\qquad\Norm{P_{xu}(o)-P_{x'u'}(o)}\asymp t^2d .
\]
\end{enumerate}
\end{lemma}

In (iii) the pairs $(x,u)$ and $(x',u')$ serve as \emph{anchors}: the three vectors $u$, $\dot P_{xu}(o)$, $P_{xu}(o)$ depend only on the anchor $(x,u)$ and on the origin, and the distances between the vectors of the two anchors are proportional to $d$, $td$ and $t^2d$.
Two of these three distances determine $t$ up to a constant factor.
The proof has three preparatory parts, which are followed by the proofs of (i), (ii) and (iii).

\begin{proof}
We write $\gamma=\gamma_{xy}$, and $(n,e,f)$ is the frame of $(x,y)$.

\emph{Part 1: the arc of $(x,y)$ passes close to $z$, and its velocity there is determined by the frame of $(z,y)$.}
We show
\begin{equation}\label{eq:arcatz}
\norm{P(t)-z}\lesssim\eps t^2d\qquad\text{and}\qquad\Norm{\dot P(t)-\frac{e_{zy}}{\ip{e_1}{e_{zy}}}}\lesssim(t+S)\,\eps d ,
\end{equation}
where $(n_{zy},e_{zy},f_{zy})$ is the frame of $(z,y)$.
The vector $z-x$ is a red arm of $(x,y)$.
By (W1) and \eqref{eq:proj}, $d(z,x)=\tau(z)-\tau(x)$ lies between $(1-\eps)t$ and $(1+\eps)t$, so that $\norm{z-x}\asymp t$ and $z$ comes after $x$ in the red chain.
We write $z-x=\theta_ze+g_zf+w_zn$.
By \eqref{eq:framefacts} and \cref{lem:arms} with (W2),
\begin{equation}\label{eq:arcz}
\theta_z\asymp t,\qquad\abs{g_z}\le18\,(\norm{z-x}+\eps t)\cdot\eps d\cdot\norm{z-x}\lesssim\eps t^2d,\qquad\abs{w_z}\le\norm{z-x}^2 .
\end{equation}
The points $x$ and $z$ are neighbors of $y$, and $(z,y)$ has a blue arm of length at most $\eps d$; hence \eqref{eq:nbrradius} and \eqref{eq:markslack} give $\rad(z)\le\norm{z-x}$, $\rad(y)\le\eps d$ and
\begin{equation}\label{eq:arcslack}
F(z,y)\lesssim\eps^2t^2d^2,\qquad\text{and likewise}\qquad F(x,y)\le\eps^4t^2d^2 .
\end{equation}
We compare $z$ with the point $\gamma(\theta_z)$ of the arc.
With $L=\norm{y-x}$ we have $z-y=\theta_ze+g_zf-(L-w_z)\,n$ and $\gamma(\theta_z)-y=\theta_ze-\sqrt{1-\theta_z^2}\,n$.
The squared lengths of these two vectors are $1+F(z,y)$ and $1$, and subtracting them gives
\[
\bigl(L-w_z-\sqrt{1-\theta_z^2}\,\bigr)\bigl(L-w_z+\sqrt{1-\theta_z^2}\,\bigr)=F(z,y)-g_z^2 .
\]
The second factor is at least $1$.
Hence the two points differ by at most $F(z,y)+g_z^2$ in the direction $n$, by $g_z$ in the direction $f$, and not at all in the direction $e$, so that $\norm{z-\gamma(\theta_z)}\lesssim\eps t^2d$ by \eqref{eq:arcz} and \eqref{eq:arcslack}.
The projections of $z$ and $\gamma(\theta_z)$ to $e_1$ differ by at most this amount, and moving along the arc changes the projection at a rate of at least $0.9$; this gives the first bound of \eqref{eq:arcatz}.

For the second bound, let $\nu=y-P(t)$ be the unit vector that points from $P(t)$ to the center of the circle.
By the first bound and \eqref{eq:arcslack}, $\norm{\nu-n_{zy}}\le\norm{P(t)-z}+\bigl(\norm{y-z}-1\bigr)\lesssim\eps t^2d$.
The unit tangent vector of the arc at the parameter $\theta$ is $\theta n+\sqrt{1-\theta^2}\,e$, and the vector from this point to the center is $\sqrt{1-\theta^2}\,n-\theta e$.
Since $f=\pm\,n\times e$, the unit tangent vector at $P(t)$ equals $\pm f\times\nu$, and $e_{zy}=\pm f_{zy}\times n_{zy}$ with the same sign, which is the same for all frames (see the proof of \cref{lem:frames}).
The pairs $(x,y)$ and $(z,y)$ share their blue point.
All their red points and red flanks lie within distance $O(t+S)$ of each other, and their blue flanks within distance $2\eps d$, so that \cref{lem:frames}(ii) gives $\norm{f-f_{zy}}\lesssim(t+S)\,\eps d$.
Hence the unit tangent vector at $P(t)$ is at distance $O((t+S)\eps d)$ from $e_{zy}$.
The velocity $\dot P(t)$ is the tangent vector divided by its inner product with $e_1$, which is at least $0.9$; this proves \eqref{eq:arcatz}.

\emph{Part 2: the two arcs at $z$.}
The estimates \eqref{eq:arcatz} also hold for the arc $P'$ and the frame of $(z,y')$.
The pairs $(z,y)$ and $(z,y')$ share their red point; their red flanks lie within distance $4S$ of each other, and their blue points and blue flanks within distance $O(d)$.
Hence $\norm{e_{zy}-e_{zy'}}\lesssim Sd$ by \cref{lem:frames}(i).
Since $(t+S)\,\eps\lesssim S$ in both cases of (W3), we obtain
\begin{equation}\label{eq:arcsatz}
\norm{\Delta P(t)}\lesssim\eps t^2d\qquad\text{and}\qquad\norm{\Delta\dot P(t)}\lesssim Sd .
\end{equation}

\emph{Part 3: following two arcs.}
Let $P_1$ and $P_2$ be the arcs of two pairs with blue points $y_1$ and $y_2$, as functions of $q=\tau$, on a common interval $I$ of length $\ell\le2\eps$, and let $q_0\in I$.
We claim that
\begin{equation}\label{eq:gronwall}
\sup_I\norm{\ddot P_1-\ddot P_2}\lesssim\norm{y_1-y_2}+\norm{(P_1-P_2)(q_0)}+\norm{(\dot P_1-\dot P_2)(q_0)} .
\end{equation}
Indeed, let $\Lambda$ be the supremum on the left, and let $\omega_0$ and $\omega_1$ be the last two terms on the right.
Integration gives $\sup_I\norm{\dot P_1-\dot P_2}\le\omega_1+\ell\Lambda$ and $\sup_I\norm{P_1-P_2}\le\omega_0+\ell\omega_1+\ell^2\Lambda$.
By \eqref{eq:arcode}, \eqref{eq:arcspeed} and $\norm{y_i-P_i}=1$,
\[
\norm{\ddot P_1-\ddot P_2}\le\norm{\Phi(\dot P_1)-\Phi(\dot P_2)}+12\,\bigl(\norm{y_1-y_2}+\norm{P_1-P_2}\bigr)\lesssim\norm{y_1-y_2}+\omega_0+\omega_1+\ell\Lambda ,
\]
and since $\ell\le2\eps$, the term with $\Lambda$ can be moved to the left-hand side if $\eps$ is small enough.

\emph{Proof of} (i).
We apply \eqref{eq:gronwall} to $P$ and $P'$ on the interval $[-\eps t,t]$ with $q_0=t$.
By \eqref{eq:arcsatz} and $\norm{y-y'}\le2d$, the right-hand side is $O(d)$, so that $\norm{\Delta\ddot P}\lesssim d$ on this interval.
Integrating from $t$ to $0$ gives $Q\le\norm{\Delta\dot P(t)}+O(td)\lesssim(S+t)\,d$.
Taylor's formula at $0$ gives $\norm{\Delta P(t)-\Delta P(0)-t\,\Delta\dot P(0)}\lesssim t^2d$, and together with \eqref{eq:arcsatz} this is the second bound of (i).
If $C$ is the constant in this bound and $C_*=2C$, then $Q>C_*td$ implies $Ct^2d<tQ/2$, and hence $tQ/2\le J\le3tQ/2\le2tQ$.

\emph{Proof of} (ii).
We apply \eqref{eq:mixedineq} to the base pair $(x,y)$ with $U=z-x$ and $W=y'-y$; the four pairs are $(x,y)$, $(z,y)$, $(x,y')$ and $(z,y')$.
As in \eqref{eq:arcslack}, $F(z,y')\lesssim\eps^2t^2d^2$, because $x'$ and $z$ are neighbors of $y'$.
Since $\norm{U}\ge(1-\eps)t$ and $\norm{W}\ge d$, \eqref{eq:mixedineq} gives
\[
4\ip{U^\perp}{W^\perp}\ge\norm{U}^2\norm{W}^2+F(x,y')-2F(z,y')-2F(x,y)\ge\tfrac34\,t^2d^2+F(x,y')
\]
if $\eps$ is small enough.
We have $\ip{U^\perp}{W^\perp}=\theta_z\ip{W}{e}+g_z\ip{W}{f}$, and $\abs{g_z\ip{W}{f}}\lesssim\eps t^2d^2$ by \eqref{eq:arcz}.
Since $0<\theta_z\le\norm{U}\le2t$, we obtain
\begin{equation}\label{eq:arcbeta}
\ip{W}{e}\ \ge\ \frac{F(x,y')}{8t}+\frac{td^2}{16} .
\end{equation}
The second identity of \eqref{eq:identities} gives $\abs{\ip{W}{n}}\le F(x,y')+d^2$.
Now consider the velocity at $0$.
By \eqref{eq:arcstart}, \eqref{eq:arcslack} and (W1), the point $P(0)$ has a parameter $\theta_0$ with $\abs{\theta_0}\le2\eps t$, and $\dot P(0)$ is the vector $e+\vartheta n$ with $\abs{\vartheta}\le3\eps t$, divided by its inner product with $e_1$, which lies between $0.9$ and $1.02$.
By \eqref{eq:arcbeta},
\[
\ip{W}{e+\vartheta n}\ \ge\ \frac{F(x,y')}{8t}+\frac{td^2}{16}-3\eps t\,\bigl(F(x,y')+d^2\bigr)\ \ge\ \frac{td^2}{32} .
\]
Hence $\ip{\dot P(0)}{y'-y}\gtrsim td^2$.
The same argument for the base pair $(x',y')$ gives $\ip{\dot P'(0)}{y-y'}\gtrsim td^2$.
The sum of these two positive numbers is $\ip{\Delta\dot P(0)}{y'-y}\le Q\,\norm{y'-y}\le2Qd$.
This proves the first two statements of (ii) and $td\lesssim Q$; the bound $Q\lesssim Sd$ is part of (i).

\emph{Proof of} (iii).
In the short case, \eqref{eq:arcsatz} reads $\norm{\Delta P(t)}\lesssim\eps t^2d$ and $\norm{\Delta\dot P(t)}\lesssim\eps td$.
As in the proof of (i), $\norm{\Delta\ddot P}\lesssim d$ on $[-\eps t,t]$, and integration gives $\norm{\Delta\dot P}\lesssim td$ and $\norm{\Delta P}\lesssim t^2d$ on this interval.
We insert this into \eqref{eq:arcode}.
For $q\in[-\eps t,t]$,
\[
\Delta\ddot P(q)=\Phi(\dot P(q))\,(y-y')-\Phi(\dot P(q))\,\Delta P(q)+\bigl(\Phi(\dot P(q))-\Phi(\dot P'(q))\bigr)\,(y'-P'(q)) .
\]
The last two terms are $O(td)$.
In the first term we may replace $\dot P(q)$ by $\dot P(t)$ at the cost of a further error $O(td)$, because the acceleration of an arc is bounded.
Thus $\Delta\ddot P(q)=D_0+O(td)$ with $D_0=\Phi(\dot P(t))\,(y-y')$.
The unit vector in the direction of $y-y'$ is at distance at most $0.05$ from $\pm e_2$, so that $\abs{\ip{e_1}{y-y'}}\le0.05\,\norm{y-y'}$, and \eqref{eq:arcode} and \eqref{eq:arcspeed} give $0.9\,\norm{y-y'}\le\norm{D_0}\le5\,\norm{y-y'}$; hence $\norm{D_0}\asymp d$.
Integrating from $t$ to $0$, and using $t\le\eps$, we obtain
\begin{equation}\label{eq:arcshort}
\Delta\dot P(0)=-tD_0+O(\eps td),\qquad\Delta P(0)=\tfrac12\,t^2D_0+O(\eps t^2d).
\end{equation}

It remains to replace the pairs $(x,y)$ and $(x',y')$ by the anchors.
If $u=y$, there is nothing to do; let $u\ne y$.
We compare the arcs of $(x,y)$ and $(x,u)$ at $q_x=\tau(x)$.
By \eqref{eq:arcstart} and \eqref{eq:arcslack}, which also holds for $(x,u)$, both arcs pass within distance $O(\eps^4t^2d^2)$ of $x$ at $q_x$, and their velocities there are within this distance of $e_{xy}/\ip{e_1}{e_{xy}}$ and $e_{xu}/\ip{e_1}{e_{xu}}$.
The pairs $(x,y)$ and $(x,u)$ share their red point; their red flanks lie within distance $2\eps t$ of each other, and their blue points and blue flanks within distance $O(d)$.
Hence $\norm{e_{xy}-e_{xu}}\lesssim\eps td$ by \cref{lem:frames}(i).
We apply \eqref{eq:gronwall} on the interval between $q_x$ and $0$, whose length is at most $\eps t$: the accelerations of the two arcs differ by $O(d)$, and integration shows that
\[
\Norm{\dot P_{xy}(o)-\dot P_{xu}(o)}\lesssim\eps td\qquad\text{and}\qquad\Norm{P_{xy}(o)-P_{xu}(o)}\lesssim\eps^2t^2d .
\]
The same holds for $(x',y')$ and $(x',u')$.
With \eqref{eq:arcshort} and $\norm{D_0}\asymp d$ we conclude that $\dot P_{xu}(o)-\dot P_{x'u'}(o)=-tD_0+O(\eps td)$ has norm $\asymp td$ and that $P_{xu}(o)-P_{x'u'}(o)=\frac12t^2D_0+O(\eps t^2d)$ has norm $\asymp t^2d$, if $\eps$ is small enough.
Finally, $\norm{u-u'}\asymp d$ by \eqref{eq:proj} and the assumption on $d(u,u')$.
\end{proof}

\subsection{Recording distances}\label{app:records}

The fourth tool is combinatorial.
In \cref{app:layers,app:paths} we meet graphs in which every vertex carries a vector and in which the distance between the vectors of two adjacent vertices encodes a scale of the configuration.
The following device stores every edge at one of its two vertices in such a way that a vertex sees each distance at most $O(k)$ times, up to a factor of $4$.

\begin{lemma}[recording distances]\label{lem:records}
Let $\mathcal V$ be a set of at most $m^2$ elements, called vertices, and let every vertex $a$ carry a vector $g(a)$ of a Euclidean space.
For a vertex $a$ and a number $\varrho\ge0$, let $N_a(\varrho)$ be the number of vertices $c$ with $\norm{g(c)-g(a)}\le\varrho$.
For two vertices $a,a'$ with $\omega=\norm{g(a)-g(a')}>0$, the \emph{holder} of the pair $\{a,a'\}$ is the vertex $b\in\{a,a'\}$ with the smaller number $N_b(\omega/3)$ (in case of a tie, an arbitrary one of the two), and the \emph{record} of the pair is the integer $\lfloor\log N_b(\omega/3)\rfloor\in\{0,1,\dots,2k\}$.
If two pairs $\{a,a_1\}$ and $\{a,a_2\}$ have the same holder $a$ and the same record, then their distances $\omega_1=\norm{g(a)-g(a_1)}$ and $\omega_2=\norm{g(a)-g(a_2)}$ satisfy $\omega_2<4\omega_1$.
\end{lemma}

\begin{proof}
Suppose that $\omega_2\ge4\omega_1$.
The closed balls of radius $\omega_1/3$ around $g(a)$ and $g(a_1)$ are disjoint, and both are contained in the ball of radius $4\omega_1/3\le\omega_2/3$ around $g(a)$.
Since $a$ is the holder of $\{a,a_1\}$, the second ball contains at least as many vectors of vertices as the first, counted with multiplicity.
Hence $N_a(\omega_2/3)\ge2N_a(\omega_1/3)$, and the two records differ.
The records are at most $\log(m^2)\le2k$.
\end{proof}

\subsection{Layered markings}\label{app:layers}

We can now count a first kind of sets of pairs: those in which the red points lie on scales that are far apart, as seen from a common origin, and every blue point uses every scale at most once.
The flank tests of \cref{app:flanked} produce sets of this kind.

\begin{lemma}[layered markings]\label{lem:layers}
Let $E\subseteq M$, and let $v_E$ be the number of points that occur in pairs of $E$.
Suppose that there are a real number $o$, a sign $s\in\{1,-1\}$ and a partition of the red points of $E$ into nonempty sets $\Lambda_1,\dots,\Lambda_N$, called \emph{layers}, with the following properties, where $\delta(x)=s\,(\pi(x)-o)$:
\begin{enumerate}[label=(\alph*),nosep,leftmargin=*]
\item $\delta(x)>0$ for every red point $x$ of $E$;
\item $\delta(x')\ge G\,\delta(x)$ whenever $x\in\Lambda_i$ and $x'\in\Lambda_{i'}$ with $i<i'$;
\item for every blue point $y$ and every layer $\Lambda_i$, at most one pair of $E$ joins $y$ to a point of $\Lambda_i$.
\end{enumerate}
Then $|E|=O(v_Ek^5)$.
The same holds with the two colors exchanged.
\end{lemma}

The ratios of the numbers $\delta(x)$ inside a layer are arbitrary.
The proof has two halves.
A pair of $E$ whose blue point has no close neighbors on both sides in the list of its red point can again be put into a layered set, this time with the blue points on scales that are far apart; when both colors are layered, a cycle would contradict \cref{lem:cycle}, and a count of connected components bounds the number of pairs.
The remaining pairs have flanks on both chains, and for them the arcs of \cref{app:arcs} and the records of \cref{app:records} give the bound.

\begin{proof}
By reversing the order of the red chain if necessary, we may assume that $s=1$, so that $\delta$ increases along the red chain.
Throughout the proof, $N_E(z)$ denotes the list of the neighbors of a point $z$ with respect to $E$.
For a blue point $y$, the pairs $(x,y)\in E$ are called the \emph{occurrences} of $y$; by (c) they lie in different layers, and we order them by their layers.

\stepname{Step 1: red flanks.}
For every blue point we discard its first and its last occurrence; these are at most $2v_E$ pairs.
Every remaining occurrence $(x,y)$ has a predecessor $(x^-,y)$ and a successor $(x^+,y)$ among the occurrences of $y$, and by (b) $\delta(x^-)\le\delta(x)/G$ and $\delta(x^+)\ge G\delta(x)$.
Thus $x^-$ and $x^+$ lie on the two sides of $x$ in the red chain, and we use them as the red flanks of $(x,y)$.

Let $\mathcal T_\Lambda$ be the rank tree on the sequence of layers.
The \emph{signature} of the occurrence $(x,y)$ consists of the depth of the node $\operatorname{lca}(\Lambda^-,\Lambda^+)$ of $\mathcal T_\Lambda$, where $\Lambda^-$ and $\Lambda^+$ are the layers of $x^-$ and $x^+$, and of the child of this node that contains the layer of $x$.
There are at most $2k$ signatures.
We fix one of them and let $E_1$ be the set of the occurrences with this signature.
The nodes of $\mathcal T_\Lambda$ whose depth is the depth in the signature, together with the leaves of smaller depth, partition the layers into sets of consecutive layers; the union of the layers of such a set is a \emph{red block}, and the red blocks are ordered like their layers.
By the definition of the signature, the red point and the two red flanks of a pair of $E_1$ lie in the same red block.
Moreover,
\begin{equation}\label{eq:layerP1}
\text{every blue point has at most one occurrence in $E_1$ in each red block.}
\end{equation}
Indeed, if the occurrence $(x,y)\in E_1$ lies in the red block of a node $L$, then the predecessor lies in the first child of $L$ and the successor in the second child.
If the layer of $x$ lies in the first child, then $(x,y)$ is the last occurrence of $y$ in the first child; otherwise it is the first occurrence of $y$ in the second child.
The signature tells which of the two cases holds.

We also discard from $E_1$ the occurrences in the last red block; by \eqref{eq:layerP1} these are at most $v_E$ pairs.
For every remaining pair $(x,y)$, let $S$ be the largest value of $\delta$ in the red block of $x$.
A red point $x'$ of a later red block satisfies $\delta(x')\ge GS$ by (b) and $\delta(x')\le S+\eps$ by \eqref{eq:bin}, so that
\begin{equation}\label{eq:layerS}
(G-1)\,S\le\eps .
\end{equation}

\stepname{Step 2: pairing.}
Let $\mathcal T_E$ be the rank tree on the blue points of $E$, ordered along the blue chain.
A pair $(x,y)\in E_1$ is \emph{usable} at an internal node $\nu$ of $\mathcal T_E$ with $y\in\nu$ if $N_E(x)$ contains points on both sides of $y$ at projection distance at most $\alpha\,a_\nu(y)$ from $y$.
Two pairs $(x,y),(x,y')\in E_1$ with the same red point can be \emph{matched} if both are usable at $\operatorname{lca}(y,y')$.
For every red point $x$ we choose a maximal set of disjoint matched couples among the pairs of $E_1$ at $x$.
This splits $E_1$ into the set $E_{\mathrm p}$ of the pairs in matched couples and the set $E_{\mathrm u}$ of the unmatched pairs.
We show $|E_{\mathrm u}|=O(v_Ek^4)$ in Steps 3 to~5 and $|E_{\mathrm p}|=O(v_Ek^3)$ in Steps 6 to~8.
Summing over the at most $2k$ signatures and adding the discarded pairs proves the lemma.

\stepname{Step 3: the unmatched pairs form layered sets with the colors exchanged.}
Fix a red point $x$.
We descend in $\mathcal T_E$ from the root and consider, at a node $\nu$, the unmatched pairs $(x,y)$ with $y\in\nu$.
If $\nu$ is a leaf, there is at most one such pair, and we discard it; in total we discard at most $v_E$ pairs in this way.
If $\nu$ is an internal node, then its two children cannot both contain an unmatched pair that is usable at $\nu$, because two such pairs could be matched.
We choose a child $\nu'$ that contains no unmatched pair that is usable at $\nu$, \emph{assign} all unmatched pairs $(x,y)$ with $y\in\nu'$ to $(\nu,\nu')$, and continue with the other child.
In this way every unmatched pair $(x,y)$ that is not discarded is assigned to exactly one $(\nu,\nu')$, where $y$ lies in the child $\nu'$ of $\nu$, and it is not usable at $\nu$.

Consider the pairs $(x,y)$ that are assigned to a fixed $(\nu,\nu')$, for a fixed $x$, and that have the same value of $\eta=\lfloor\log a_\nu(y)\rfloor$.
There are at most $2/\alpha$ of them.
Indeed, cut the interval $[2^\eta,2^{\eta+1})$ into $1/\alpha$ pieces of length $\alpha2^\eta$.
If three of these pairs had their numbers $a_\nu(y)$ in the same piece, then the middle one of the three blue points would have points of $N_E(x)$ on both sides at projection distance at most $\alpha2^\eta\le\alpha\,a_\nu(y)$, and the pair would be usable at $\nu$.
We number these at most $2/\alpha$ pairs.
A \emph{bundle} consists of all assigned pairs, for all red points $x$, with the same $(\nu,\nu')$, the same residue of $\eta$ modulo $P_0$ and the same number.

Within a bundle, we let the blue points with the same value of $\eta$ form a \emph{blue layer}, and we order the blue layers by $\eta$.
All blue points of a bundle lie on the same side of the cut of $\nu$, and $a_\nu$ is their distance from the cut.
If $y$ and $y'$ lie in different blue layers with values $\eta<\eta'$, then $\eta'\ge\eta+P_0$ and hence $a_\nu(y')\ge2^{P_0-1}a_\nu(y)>G\,a_\nu(y)$.
Every red point has at most one pair of the bundle in each blue layer, because the pairs with the same $x$ and $\eta$ carry different numbers.
Thus a bundle satisfies the hypotheses (a) to (c) with the two colors exchanged.

Let $v_g$ be the number of points that occur in pairs of a bundle $g$.
Then
\begin{equation}\label{eq:layergroups}
\sum_gv_g=O(v_Ek^2).
\end{equation}
Indeed, a red point $x$ meets at most $k$ nodes $\nu$ on its way down, and for each of them at most $P_0$ residues and $2/\alpha$ numbers.
A blue point $y$ lies in at most $k$ nodes $\nu$; for each of them the child $\nu'$ and the residue of $\lfloor\log a_\nu(y)\rfloor$ are determined, and there are $2/\alpha$ numbers.

\stepname{Step 4: blue flanks in a bundle.}
We fix a bundle $g$ and repeat Step~1 with the colors exchanged.
For every red point we order its pairs in $g$ by their blue layers and discard the first and the last one, at most $2v_g$ pairs.
Every remaining pair $(x,y)$ has a predecessor $(x,y^-)$ and a successor $(x,y^+)$ in $g$, and we use $y^-$ and $y^+$ as the blue flanks of $(x,y)$.
We name the two flanks by their layers; they lie on the two sides of $y$ in the blue chain, because all blue points of $g$ lie on the same side of the cut.
The signature of the pair is defined as in Step~1, with the rank tree on the blue layers of $g$.
We fix one of the at most $2k$ signatures and let $g_1$ be the set of the pairs of $g$ with this signature.
As in Step~1 we obtain \emph{blue blocks}, such that the blue point and the two blue flanks of a pair of $g_1$ lie in the same blue block, and
\begin{equation}\label{eq:layerP1b}
\text{every red point has at most one pair of $g_1$ in each blue block.}
\end{equation}
The pairs of $g_1$ keep their red flanks from Step~1, and \eqref{eq:layerP1} holds for $g_1\subseteq E_1$.

\stepname{Step 5: counting the pairs of $g_1$.}
We number the red blocks and the blue blocks in increasing order.
For a pair $(x,y)\in g_1$ with $x$ in the red block number $i$ and $y$ in the blue block number $i'$, let $A$ be the set of the red points in red blocks with numbers smaller than $i$ and of the blue points in blue blocks with numbers smaller than $i'$.
We regard $g_1$ as a bipartite graph.
Let $\operatorname{comp}(x)$ be the connected component of $x$ in the subgraph induced on $A\cup\{x\}$, and let $\operatorname{comp}(y)$ be the connected component of $y$ in the subgraph induced on $A\cup\{y\}$.

We claim that $\operatorname{comp}(x)$ and $\operatorname{comp}(y)$ are disjoint.
Otherwise there is a simple path from $x$ to $y$ in $g_1$ all of whose inner points lie in $A$.
It has at least three pairs, because the pair $(x,y)$ lies in neither of the two subgraphs.
We apply \cref{lem:cycle} with $P=x$ and $Q=y$.
The inner pairs of the path have their red points in red blocks with numbers smaller than $i$, and their red flanks lie in the same red blocks; likewise for the blue points and the blue flanks.
Let $Z$ be the largest value of $\delta$ in the red blocks with numbers smaller than $i$, and let $H$ be the largest value of $a_\nu$ over the blue points of $g$ in the blue blocks with numbers smaller than $i'$.
Then (b) of \cref{lem:cycle} holds.
For $P^*$ we take the red flank $x^-$ of $(x,y)$.
It lies in the red block of $x$, in an earlier layer than $x$, so that $GZ\le\delta(x^-)<\delta(x)$ by (b); hence it lies between the inner red points and $x$, and $d(x^-,x_1)\ge(G-1)Z$ for every inner red point $x_1$.
Moreover, $x^-$ and $x$ are neighbors of $y$ and therefore lie in different intervals.
For $Q^*$ we take the blue flank $y^-$ of $(x,y)$ in the same way.
Thus (c) of \cref{lem:cycle} holds as well, and the lemma shows that such a path does not exist.

We now store the pair $(x,y)$ at $x$ if $|\operatorname{comp}(x)|\le|\operatorname{comp}(y)|$, and at $y$ otherwise.
Consider the pairs $(x,y),(x,y'),\dots$ that are stored at a fixed red point $x$.
By \eqref{eq:layerP1b} their blue points lie in different blue blocks.
Let $y'$ lie in a later blue block than $y$.
The set $A'$ that belongs to $(x,y')$ contains $A\cup\{y\}$, so that the component $\operatorname{comp}'(x)$ of $x$ for the pair $(x,y')$ contains $\operatorname{comp}(x)$, $\operatorname{comp}(y)$ and the pair $(x,y)$.
Since $\operatorname{comp}(x)$ and $\operatorname{comp}(y)$ are disjoint and $|\operatorname{comp}(x)|\le|\operatorname{comp}(y)|$, we get $|\operatorname{comp}'(x)|\ge2|\operatorname{comp}(x)|$.
A component has at most $m<2^k$ points, and therefore at most $k$ pairs are stored at $x$.
By \eqref{eq:layerP1} the same argument applies to the pairs that are stored at a blue point.
Hence $|g_1|\le kv_g$.

Summing over the signatures of Step~4 gives $|g|\le2v_g+2k\cdot kv_g$, and \eqref{eq:layergroups} gives $|E_{\mathrm u}|\le v_E+\sum_g|g|=O(v_Ek^4)$.

\stepname{Step 6: the matched couples.}
A matched couple consists of two pairs $(z,y),(z,y')\in E_1$; we call it a \emph{link} between the blue points $y$ and $y'$ at the red point $z$.
Let $\nu=\operatorname{lca}(y,y')$.
The two blue points lie in different children of $\nu$, and both pairs are usable at $\nu$; we take the nearest points of $N_E(z)$ on the two sides as their blue flanks.
We call the blue point with the smaller value of $a_\nu$ the \emph{near end} $u$ of the link and the other one the \emph{far end} $w$; in case of a tie, the near end is the one in the first child.
Then
\begin{equation}\label{eq:linkd}
d:=d(u,w)=a_\nu(u)+a_\nu(w)\in[a_\nu(w),\,2a_\nu(w)].
\end{equation}
The \emph{class} of the link consists of $\nu$ and of the child of $\nu$ that contains the near end.
A blue point lies in at most $k$ nodes $\nu$, so that the numbers of blue points that occur in the links of the classes sum to $O(kv_E)$.

We fix a class, with node $\nu$.
By \eqref{eq:layerP1}, the links of the class at a fixed blue point $y$ have their red points in different red blocks.
The \emph{anchor} of $y$ is the pair $(x_y,y)$ of the link at $y$ whose red point lies in the earliest red block; its red flanks come from Step~1, and its blue flanks are the nearest points of $N_E(x_y)$ on the two sides of $y$.
We discard the links that contain an anchor; their number is at most the number of blue points of the class.

Consider a remaining link between $u$ and $w$ at $z$.
Let $t=\delta(z)$, and let $S$ be the largest value of $\delta$ in the red block of $z$.
We apply \cref{lem:arcs} to the walk $(x_u,u,z,w,x_w)$ with $\tau=\delta$.
The conditions (W1) to (W3) hold in the long case.
Indeed, $t\le S\le\eps$ by \eqref{eq:layerS}.
The anchor of $u$ lies in an earlier red block than $z$, together with its red flanks, so that $\delta(x_u)\le t/G\le\eps t$ and the red arms of the flanks of $(x_u,u)$ have length at most $2t/G\le\eps t$ if $k$ is large enough; the same holds for $w$.
The red flanks of $(z,u)$ and $(z,w)$ lie in the red block of $z$, so that the red arms have length at most $2S$.
All four pairs are usable at $\nu$, so that the blue arms of their flanks have length at most $2\alpha d\le\eps d$ by \eqref{eq:linkd}.

Every blue point $y$ of the class now carries the vectors
\[
\dot P_y=\dot P_{x_yy}(o),\qquad P_y=P_{x_yy}(o),\qquad\psi_y=\Ip{\dot P_y}{y_*-y},
\]
which are defined by its anchor; the arcs are defined at $o$, because $\delta(x_y)\le\eps$ by \eqref{eq:layerS}.
Here $y_*$ is a blue point of $\nu$ with the smallest value of $a_\nu$, say the one in the first child of $\nu$.
For a link between $u$ and $w$ at $z$ let
\[
Q=\norm{\dot P_u-\dot P_w},\qquad J=\norm{P_u-P_w},\qquad\Psi=\abs{\psi_u-\psi_w}.
\]
\Cref{lem:arcs}(i) and (ii) give
\begin{equation}\label{eq:linkQ}
td\lesssim Q\lesssim Sd,\qquad td^2\lesssim\Ip{\dot P_w}{u-w}\lesssim Qd,\qquad Q>C_*td\ \Longrightarrow\ J\asymp tQ .
\end{equation}
If two links of the class have a common blue point and their red points are $z$ and $z'$, with $z'$ in a later red block, then by (b)
\begin{equation}\label{eq:linkjump}
t'=\delta(z')\ge GS\ge Gt .
\end{equation}

\stepname{Step 7: three types of links.}
Let $\kappa>0$ be a small absolute constant that is fixed below.
A link is of \emph{type~1} if $a_\nu(u)\ge\kappa\,a_\nu(w)$, of \emph{type~2} if $a_\nu(u)<\kappa\,a_\nu(w)$ and $Q>C_*td$, and of \emph{type~3} if $a_\nu(u)<\kappa\,a_\nu(w)$ and $Q\le C_*td$.
For a link of type~3 we have $Q\asymp td$ by \eqref{eq:linkQ}, and we claim that
\begin{equation}\label{eq:linkpsi}
\Psi\asymp Qd .
\end{equation}
To see this, write $\psi_w-\psi_u=\ip{\dot P_w}{u-w}+\ip{\dot P_w-\dot P_u}{y_*-u}$.
By \eqref{eq:linkQ} and $Q\le C_*td$, the first term lies between $c\,Qd$ and $C\,Qd$ for absolute constants $c,C>0$.
The second term is at most $Q\,\norm{y_*-u}\le4Q\,a_\nu(u)<4\kappa\,Qd$ in absolute value, by the choice of $y_*$ and \eqref{eq:linkd}.
We choose $\kappa\le1$ such that $4\kappa\le c/2$.

\stepname{Step 8: counting the links of a class.}
We apply \cref{lem:records} to the blue points of the class, three times: with the vectors $\dot P_y$, with the vectors $P_y$, and with the numbers $\psi_y$.
For a link, the distances of the vectors of its two ends are $Q$, $J$ and $\Psi$.
They are positive in the cases in which we use them: $Q>0$ by \eqref{eq:linkQ}, $J>0$ for type~2 by \eqref{eq:linkQ}, and $\Psi>0$ for type~3 by \eqref{eq:linkpsi}.

\emph{Type~1.}
For a link of type~1, \eqref{eq:linkd} gives $a_\nu(y)\le d\le(1+1/\kappa)\,a_\nu(y)$ for each of its two ends $y$.
Hence two links of type~1 with a common blue point $y$ and with $z'$ in a later red block than $z$ satisfy $d'\asymp d$, and \eqref{eq:linkQ} and \eqref{eq:linkjump} give $Q'\gtrsim t'd'\gtrsim GSd\gtrsim GQ$.
If $k$ is large enough, then $Q'\ge4Q$.
By \cref{lem:records} for the vectors $\dot P_y$, two links of type~1 cannot have the same holder and the same record, and the number of links of type~1 is at most $2k+1$ times the number of blue points of the class.

\emph{Types~2 and~3.}
We treat each of the two types separately.
A link of type~2 has two weights, $Q$ and $J$, and a link of type~3 has the two weights $Q$ and $\Psi$; for each weight, \cref{lem:records} gives a holder and a record.
Consider two links of the same type with the same far end $w$, where $z'$ lies in a later red block than $z$.
By \eqref{eq:linkd}, $d'\ge d/2$.
For type~2, \eqref{eq:linkQ} and \eqref{eq:linkjump} give $Q'>C_*t'd'\gtrsim GSd\gtrsim GQ$ and $J'\asymp t'Q'\gtrsim G\,tQ\asymp GJ$.
For type~3, they give $Q'\asymp t'd'\gtrsim Gtd\asymp GQ$ and, with \eqref{eq:linkpsi}, $\Psi'\asymp Q'd'\gtrsim GQd\asymp G\Psi$.
Thus both weights grow by a factor of more than $4$ if $k$ is large enough.
By \cref{lem:records}, for each type, each weight and each record there is at most one link whose far end is $w$ and holds this weight with this record.
Hence at most $4\,(2k+1)$ links per blue point have a weight that is held by their far end.

For the remaining links, both weights are held by the near end $u$.
Consider two such links of the same type with the same near end $u$ and with the same two records.
By \cref{lem:records}, their weights differ by factors of less than $4$.
For type~2 we have $J/Q\asymp t$, so that $t'\asymp t$.
For type~3 we have $\Psi/Q\asymp d$ and $Q\asymp td$, so that $d'\asymp d$ and again $t'\asymp t$.
This contradicts \eqref{eq:linkjump} if $k$ is large enough.
Hence for each blue point, each type and each pair of records there is at most one link of this kind, and their number is at most $2\,(2k+1)^2$ per blue point.

Altogether a class with $v'$ blue points has $O(v'k^2)$ links.
The numbers $v'$ sum to $O(kv_E)$ over all classes, so that there are $O(v_Ek^3)$ links, and $|E_{\mathrm p}|=O(v_Ek^3)$.
\end{proof}

\subsection{Most pairs are flanked}\label{app:flanked}

We return to the local setting of \cref{app:setting} and begin the proof of \cref{claim:local}.
Let
\[
\Delta=\frac{|M|}{v}
\]
be the \emph{density} of $M$.
If $\Delta<k^{18}$, the claim holds.
In \crefrange{app:flanked}{app:proofcount} we therefore assume that $\Delta\ge k^{18}$, and we show that $\Delta=O(k^{18})$ also in this case.

The five-pair lemma needs pairs with short arms.
This subsection shows that all but a small fraction of the pairs of $M$ have flanks whose arms are short in comparison with every distance that we shall meet.
From now on, the \emph{flanks} of a pair $(x,y)\in M$ are always the nearest members of $N(y)$ on the two sides of $x$ and the nearest members of $N(x)$ on the two sides of $y$; they exist whenever we use them.

\stepname{The flank tests.}
Let $\mathcal T_R$ be the rank tree on the set $R$ and $\mathcal T_B$ the rank tree on the set $B$, both ordered along their chains.
Let $C_1$ be an absolute constant that is fixed in the proof of \cref{lem:flanked}, and let
\[
w_0=\lceil C_1k^7\rceil\qquad\text{and}\qquad w=2w_0+1 .
\]
For every internal node $L$ of $\mathcal T_R$ and every blue point $y$ with $|N(y)\cap L|\ge w_0$, we \emph{test} every $x\in N(y)\cap L$: the pair $(x,y)$ \emph{passes the test at $L$} if $N(y)$ contains points on both sides of $x$ at projection distance at most $\alpha\,a_L(x)$ from $x$, and it \emph{fails at $L$} otherwise.
We do the same with the two colors exchanged, for the internal nodes of $\mathcal T_B$ and the red points.
A pair of $M$ \emph{passes the flank tests} if it fails at no node.

\begin{lemma}[most pairs are flanked]\label{lem:flanked}
If the constant $C_1$ and $k$ are large enough, the following holds.
\begin{enumerate}[label=(\roman*),nosep,leftmargin=*]
\item At most $|M|/16$ pairs of $M$ do not pass the flank tests.
\item Let $(x,y)$ pass the flank tests, and let $\varrho>0$. If the ball of radius $\varrho$ around $x$ in $N(y)$ has at least $w$ members, then $N(y)$ contains points on both sides of $x$ at projection distance at most $\alpha\varrho$ from $x$.
\item Let $(x,y)$ and $(z,y)$ pass the flank tests, let the ranks of $x$ and $z$ in $N(y)$ differ by at least $w$, and let $L=\operatorname{lca}(x,z)$ in $\mathcal T_R$. Then $N(y)$ contains points on both sides of $x$ at projection distance at most $\alpha\,a_L(x)$ from $x$, and points on both sides of $z$ at projection distance at most $\alpha\,a_L(z)$ from $z$.
\end{enumerate}
The statements \textup{(ii)} and \textup{(iii)} also hold with the two colors exchanged.
\end{lemma}

\begin{proof}
(i) We count the pairs that fail at a node of $\mathcal T_R$; the other half is symmetric.
Fix an internal node $L$, one of its two children $L'$, a blue point $y$, and an integer $\eta$.
As in Step~3 of the proof of \cref{lem:layers}, at most $2/\alpha$ pairs $(x,y)$ with $x\in L'$ and $\lfloor\log a_L(x)\rfloor=\eta$ fail at $L$: if three of them had their numbers $a_L(x)$ in the same one of the $1/\alpha$ pieces of length $\alpha2^\eta$ of $[2^\eta,2^{\eta+1})$, the middle one would pass.
We number these pairs.
A \emph{bundle} consists of the pairs that fail at $L$, for all blue points $y$, with the same $L$ and $L'$, the same residue of $\eta$ modulo $P_0$, and the same number.

A bundle satisfies the hypotheses of \cref{lem:layers}.
Indeed, let $o$ be the cut of $L$, choose the sign $s$ such that $\delta=a_L$ on $L'$, and let the red points of the bundle with the same value of $\eta$ form a layer.
Then (a) holds, (b) holds because $2^{P_0-1}>G$, and (c) holds because the pairs with the same $y$ and $\eta$ carry different numbers.
Hence a bundle $g$ in which $v_g$ points occur has $O(v_gk^5)$ pairs.

It remains to bound the sum of the numbers $v_g$.
A red point $x$ lies in at most $k$ internal nodes $L$; for each of them the child $L'$ and the residue are determined by $x$, and there are $2/\alpha$ numbers.
Thus the red points contribute $O(kv)$.
A blue point $y$ occurs only in bundles of nodes $L$ with $|N(y)\cap L|\ge w_0$.
The nodes of a fixed depth are disjoint, so that at most $|N(y)|/w_0$ of them have this property; summing over the depths and over $y$ gives at most $k|M|/w_0$ such combinations of $L$ and $y$, and each of them puts $y$ into at most $2\cdot P_0\cdot2/\alpha$ bundles.
Thus the blue points contribute $O(k^2|M|/w_0)$, and the number of pairs that fail at a node of $\mathcal T_R$ is
\[
O\Bigl(k^5\Bigl(kv+\frac{k^2|M|}{w_0}\Bigr)\Bigr)=O\Bigl(\frac{|M|}{k^{12}}+\frac{|M|}{C_1}\Bigr),
\]
where we used $v\le|M|/k^{18}$ and $w_0\ge C_1k^7$.
The constant in this bound does not depend on $C_1$.
If $C_1$ and $k$ are large enough, the bound is at most $|M|/32$.

(ii) The ball contains at least $2w_0$ members other than $x$, and hence at least $w_0$ members on one side of $x$.
Let $z$ be the member of the ball on this side that is farthest from $x$; the ranks of $x$ and $z$ in $N(y)$ differ by at least $w_0$.
Let $L=\operatorname{lca}(x,z)$ in $\mathcal T_R$.
The node $L$ is an interval of the red chain that contains $x$ and $z$, and hence all members of $N(y)$ between them, so that $|N(y)\cap L|\ge w_0$ and $(x,y)$ was tested at $L$.
It passed, and $a_L(x)\le d(x,z)\le\varrho$, because the cut of $L$ lies between $\pi(x)$ and $\pi(z)$.

(iii) As in (ii), $|N(y)\cap L|\ge w_0$, so that both pairs were tested at $L$ and passed.
\end{proof}

We use the lemma as follows.
If a pair $(x,y)$ passes the flank tests and the hypothesis of (ii) holds, then the red arms of the flanks of $(x,y)$ have length at most $\alpha\varrho/c_0\le2\alpha\varrho$ by \eqref{eq:proj}; in (iii), the red arms of the flanks of $(x,y)$ and $(z,y)$ have length at most $2\alpha\,a_L(x)$ and $2\alpha\,a_L(z)$, respectively.

\subsection{A common scale at the two ends of a pair}\label{app:scale}

In \cref{app:paths} we walk from a red point $x$ to a blue neighbor $y$ and on to a second red neighbor $z$ of $y$, and we need one distance on the blue chain that is meaningful for both $x$ and $z$.
For this purpose every pair receives, at each of its two ends, two radii and a label, and we keep the pairs for which the label controls the radii.

\stepname{Three lengths of lists.}
Let
\[
\ell_1=\Bigl\lfloor\frac{\Delta}{2^{14}k}\Bigr\rfloor,\qquad\ell_2=\Bigl\lfloor\frac{\ell_1}{2^{14}k}\Bigr\rfloor,\qquad\ell_3=\Bigl\lfloor\frac{\ell_2}{k^4}\Bigr\rfloor .
\]
Since $\Delta\ge k^{18}$, we have $\ell_1/8\ge\ell_2\ge w$ and $\ell_3\ge1$ if $k$ is large enough.

\stepname{Radii and labels.}
Let $x$ be a point with $|N(x)|\ge\ell_1$, and let $y\in N(x)$.
We describe the data of the pair at the end $x$; here $x$ may be red or blue, and $y$ has the other color.
\begin{itemize}[nosep,leftmargin=*]
\item The \emph{outer radius} $\Theta_x(y)$ is the smallest radius of a ball around $y$ in $N(x)$ that has at least $\ell_1$ members.
\item This ball contains at least $\ell_1-1$ members other than $y$. The \emph{direction} $\sigma_x(y)\in\{1,-1\}$ is a sign $\sigma$ such that at least $\lfloor\ell_1/2\rfloor$ of them lie on the side $\sigma$ of $y$, that is, have a projection $\pi$ with $\sigma\,(\pi-\pi(y))>0$; if both signs qualify, we take $\sigma=1$.
\item The \emph{inner radius} $\theta_x(y)$ is the projection distance from $y$ to the $\ell_2$-th member of $N(x)$ on the side $\sigma_x(y)$ of $y$, counted from $y$ without $y$ itself. Thus $\theta_x(y)\le\Theta_x(y)$.
\item For a sign $\sigma$ and a number $b\ge0$, let $g^\sigma_y(b)$ be the number of points $u$ of the bin of $y$ with $0\le\sigma\,(\pi(u)-\pi(y))\le b$; this counts all points of the bin, whether or not they are neighbors of $x$, and it counts $y$. The \emph{label} of $y$ at $x$ is
\[
c_x(y)=(\sigma,j)\qquad\text{with}\quad\sigma=\sigma_x(y)\quad\text{and}\quad j=\bigl\lfloor\log g^\sigma_y(\theta_x(y))\bigr\rfloor .
\]
There are at most $2k$ labels.
\item The pair \emph{passes the scale test at $x$} if $g^\sigma_y(\Theta_x(y))\ge2^{j+1}$, where $(\sigma,j)=c_x(y)$.
\end{itemize}
A pair $(x,y)\in M$ is \emph{good} if it passes the flank tests of \cref{app:flanked}, both $N(x)$ and $N(y)$ have at least $\ell_1$ members, and the pair passes the scale test at $x$ and at $y$.

\begin{lemma}[a common scale]\label{lem:scale}
If $k$ is large enough, more than $\frac34|M|$ pairs of $M$ are good.
Moreover, if $(x,y)$ and $(z,y)$ are good pairs with $c_x(y)=c_z(y)$, then
\begin{equation}\label{eq:scale}
\theta_x(y)\le\Theta_z(y).
\end{equation}
\end{lemma}

\begin{proof}
At most $|M|/16$ pairs do not pass the flank tests (\cref{lem:flanked}).
Fewer than $\ell_1v\le|M|/(2^{14}k)$ pairs have a point with fewer than $\ell_1$ neighbors.

We count the pairs that fail the scale test at an end $x$.
We cut the list $N(x)$, which has $a\ge\ell_1$ members, into segments of $\lfloor\ell_1/4\rfloor$ consecutive positions; the last segment may be shorter.
We claim that in one segment at most $\ell_2+1$ members $y$ with the same label $(\sigma,j)$ fail the test.
Otherwise two of them have ranks that differ by more than $\ell_2$; let $y_1$ be the first and $y_2$ the second of the two in the direction $\sigma$.
Let $I_i$ be the set of the points of the bin of $y_1$ that lie between $y_i$ and the $\ell_2$-th member of $N(x)$ after $y_i$ in the direction $\sigma$, both included.
The sets $I_1$ and $I_2$ are disjoint, and each has $g^\sigma_{y_i}(\theta_x(y_i))\ge2^j$ points.
The last point of $I_2$ is a member of $N(x)$ whose rank differs from that of $y_1$ by less than $\lfloor\ell_1/4\rfloor+\ell_2\le\lfloor\ell_1/2\rfloor$, and the ball of radius $\Theta_x(y_1)$ around $y_1$ contains the first $\lfloor\ell_1/2\rfloor$ members of $N(x)$ after $y_1$ in the direction $\sigma$.
Hence $I_1$ and $I_2$ lie within projection distance $\Theta_x(y_1)$ of $y_1$, on the side $\sigma$, and $g^\sigma_{y_1}(\Theta_x(y_1))\ge2^{j+1}$.
This contradicts the failure of $y_1$.

The list $N(x)$ has at most $10a/\ell_1$ segments, there are at most $2k$ labels, and the lengths of all lists sum to $2|M|$.
Hence at most $(20|M|/\ell_1)\cdot2k\cdot(\ell_2+1)\le80k\ell_2|M|/\ell_1\le80\,|M|/2^{14}$ pairs fail a scale test.
Altogether fewer than $|M|/4$ pairs are not good.

For \eqref{eq:scale}, let $(\sigma,j)$ be the common label.
By the definition of the label and by the scale test at $z$,
\[
g^\sigma_y(\theta_x(y))<2^{j+1}\le g^\sigma_y(\Theta_z(y)),
\]
and $g^\sigma_y$ is nondecreasing.
\end{proof}

The inequality \eqref{eq:scale} is the reason for the labels.
The inner radius $\theta_x(y)$ is defined by the neighbors of $x$ and the outer radius $\Theta_z(y)$ by the neighbors of $z$, and the two lists are unrelated; but both radii are measured against the same count of the points of the bin around $y$.

\subsection{Few two-step paths with the same step length}\label{app:paths}

The five-pair lemma speaks about two steps of almost the same length on each chain.
We now show that such coincidences are rare: when we walk two steps in $M$, from a red point over a blue point to another red point, then from a fixed start only few paths can have step lengths in the same dyadic range, unless the paths reuse pairs.

\stepname{Copies.}
Let $x$ be a point with at least one good pair.
We cut the list $N(x)$ into \emph{blocks} of $\ell_2$ consecutive positions; the last block may be shorter.
A \emph{copy} of $x$ consists of $x$, a block of $N(x)$ and a sign $\sigma$, and a good pair $(x,y)$ \emph{belongs} to the copy if $y$ lies in the block and $\sigma_x(y)=\sigma$.
We only consider copies to which at least one good pair belongs.
At most $\ell_2$ pairs belong to a copy, the points of each color have at most $2\,(|M|/\ell_2+v)\le4|M|/\ell_2$ copies in total, and their number is also at most $|M|\le m^2$.

\stepname{Two-step paths.}
A \emph{red two-step path} is a triple $(x,y,z)$ of two red points $x,z$ and a blue point $y$ such that
$(x,y)$ and $(z,y)$ are good pairs, the ranks of $x$ and $z$ in $N(y)$ differ by at least $w$, and $c_x(y)=c_z(y)$.
The path \emph{starts} at the copy of $x$ to which $(x,y)$ belongs, it \emph{ends} at $z$, and its \emph{exponent} is $\lfloor\log d(x,z)\rfloor$.
A family of red two-step paths is \emph{admissible} if no pair of $M$ occurs in two paths of the family and if, for every copy and every integer, at most $\ell_3$ paths of the family with this exponent start at this copy.
Blue two-step paths and their admissible families are defined in the same way with the two colors exchanged.

\begin{lemma}[few two-step paths]\label{lem:paths}
If $k$ is large enough, every admissible family of red two-step paths has fewer than $|M|/32$ paths, and so has every admissible family of blue two-step paths.
\end{lemma}

The proof combines all tools.
If the family were large, many pairs of paths would end at the same red point $z$ and form walks $(x,y,z,y',x')$ as in \cref{app:arcs}.
Each start carries one fixed pair, its anchor.
The five-pair lemma shows that the anchors of the two starts of a walk lie apart, \cref{lem:arcs} then shows that the anchors determine the scale $t$ of the walk, and \cref{lem:records} converts this into a count.

\begin{proof}
By symmetry it suffices to consider red two-step paths.
Suppose that $\mathcal F$ is an admissible family with at least $|M|/32$ paths.

\stepname{Step 1: a common origin.}
The \emph{class} of a path $(x,y,z)$ consists of the depth of the node $L=\operatorname{lca}(x,z)$ of $\mathcal T_R$, of the child of $L$ that contains $x$ (the earlier or the later one in the red chain), and of the sign $\sigma_x(y)$.
There are at most $4k$ classes, so that some class contains a family $\mathcal F_1\subseteq\mathcal F$ of at least $|M|/(128k)$ paths.
Let $\sigma$ be the sign of this class.
The two possible positions of $x$ are mirror images of each other.
If we reverse the direction of the red chain, we keep the tree $\mathcal T_R$, whose nodes are intervals in either direction, the directions, the labels and the good pairs as they are; we do not compute them again.
The numbers $a_L$ and the flank tests do not depend on the direction of the chain, and \cref{lem:flanked,lem:scale} are statements about these fixed objects that do not refer to it.
So we may assume that in all paths of $\mathcal F_1$ the point $x$ precedes the cut of $L$ and $z$ comes after it.
The nodes of a fixed depth are disjoint.
Hence the node $L$ of a path of $\mathcal F_1$ is determined by $x$ alone, and also by $z$ alone.
We take the cut $o$ of $L$ as the origin, we let $\tau=\pi-o$ as in \cref{app:arcs}, and we write
\[
a_x=-\tau(x)=a_L(x)>0\qquad\text{and}\qquad t=\tau(z)=a_L(z)>0,\qquad\text{so that}\quad d(x,z)=a_x+t .
\]
We discard two kinds of paths from $\mathcal F_1$.
First, the paths with $a_x>\eps t$.
Such a path has $a_x<d(x,z)<(1+1/\eps)\,a_x$, so that the paths of this kind that start at one copy have $O(1)$ different exponents, and at most $\ell_3$ of them have the same exponent.
In total these are $O(\ell_3|M|/\ell_2)=O(|M|/k^4)$ paths.
Second, we discard the paths that end at a point at which fewer than $4\ell_1$ of the remaining paths end; these are fewer than $4\ell_1v\le|M|/(2^{12}k)$ paths.
If $k$ is large enough, the remaining family $\mathcal F_2$ has at least $|M|/(256k)$ paths.

\stepname{Step 2: walks.}
Let $z$ be a point at which $p\ge4\ell_1$ paths of $\mathcal F_2$ end.
Their second pairs are distinct pairs of $M$, so that their blue points are distinct, and we number these paths as $(x_i,y_i,z)$ with $y_1,\dots,y_p$ in the order of the blue chain.
For $1\le i\le\lfloor p/2\rfloor$ we combine the paths number $i$ and $i+\lceil p/2\rceil$ into the walk $(x_i,y_i,z,y_{i'},x_{i'})$ with $i'=i+\lceil p/2\rceil$.
Every path lies in at most one walk, and we obtain at least $|\mathcal F_2|/3\ge|M|/(768k)$ walks.

Consider a walk $(x,y,z,y',x')$ and let $d=d(y,y')$.
The list $N(z)$ has at least $\lceil p/2\rceil+1\ge\ell_1$ members between $y$ and $y'$, including the two.
They lie in the ball of radius $d$ around $y$ and in the ball of radius $d$ around $y'$, so that
\begin{equation}\label{eq:pathouter}
\Theta_z(y)\le d\qquad\text{and}\qquad\Theta_z(y')\le d .
\end{equation}

\stepname{Step 3: anchors and flanks.}
Consider a copy at which at least one path of a walk starts.
The \emph{anchor} of the copy is the pair $(x,u)$, where $u$ is the last one, in the direction $\sigma$ along the blue chain, among the blue points of the paths of walks that start at this copy.
Let $(x,y,z)$ be a path of a walk that starts at this copy.
The points $y$ and $u$ lie in the same block of $\ell_2$ consecutive positions of $N(x)$, and $u$ equals $y$ or comes after $y$ in the direction $\sigma=\sigma_x(y)$.
Hence $d(y,u)\le\theta_x(y)$, and with $c_x(y)=c_z(y)$, \eqref{eq:scale} and \eqref{eq:pathouter} we obtain
\begin{equation}\label{eq:pathanchor}
d(y,u)\le\theta_x(y)\le\Theta_z(y)\le d .
\end{equation}
We bound the arms of the flanks of the three pairs $(x,y)$, $(x,u)$ and $(z,y)$; recall that the flanks are the nearest neighbors.
For the blue arms we use \cref{lem:flanked}(ii) with the two colors exchanged.
By \eqref{eq:pathanchor}, the ball of radius $d$ around $y$ in $N(x)$ has more than $\ell_2\ge w$ members, and it is contained in the ball of radius $2d$ around $u$; by \eqref{eq:pathouter}, the ball of radius $d$ around $y$ in $N(z)$ has at least $\ell_1\ge w$ members.
Hence all blue arms of the flanks of the three pairs have length at most $4\alpha d$.
For the red arms we use \cref{lem:flanked}(iii): the red arms of the flanks of $(x,y)$ have length at most $2\alpha a_x$, and those of $(z,y)$ have length at most $2\alpha t$.
The anchor $(x,u)$ is the first pair of a path of $\mathcal F_2$ with the same start point $x$ and hence with the same node $L$, so that the red arms of its flanks have length at most $2\alpha a_x$ as well.
Since $a_x\le\eps t$ and $\alpha\le\eps/100$, we have shown: for every walk $(x,y,z,y',x')$ with anchors $(x,u)$ and $(x',u')$,
\begin{equation}\label{eq:patharms}
\begin{minipage}{0.86\textwidth}
the pairs $(x,y)$, $(x,u)$, $(x',y')$, $(x',u')$ have flanks with red arms of length at most $2\eps\alpha t$, the pairs $(z,y)$, $(z,y')$ have flanks with red arms of length at most $2\alpha t$, and all these flanks have blue arms of length at most $4\alpha d$.
\end{minipage}
\end{equation}

\stepname{Step 4: the two anchors of a walk lie apart.}
Consider a walk $(x,y,z,y',x')$ with anchors $(x,u)$ and $(x',u')$.
We name its two halves such that $y$ comes before $y'$ in the direction $\sigma$.
By the choice of the anchor, $u$ does not come before $y$, and $d(y,u)\le d(y,y')$ by \eqref{eq:pathanchor}; likewise $u'$ does not come before $y'$, and $d(y',u')\le d$.
Thus the four points come in the order $y,u,y',u'$ in the direction $\sigma$, where consecutive points may coincide, and $d(u,u')=d(u,y')+d(y',u')\le2d$.
We claim that
\begin{equation}\label{eq:pathsep}
\frac{d}{100}\le d(u,u')\le2d .
\end{equation}
Suppose that $d(u,u')<d/100$.
Then $d(u,y')<d/100$ and hence $0.99\,d<d(y,u)\le d$.
We apply \cref{lem:five} to
\[
(x_0,x_1,x_2)=(z,x,x')\qquad\text{and}\qquad(y_0,y_1,y_2)=(y,y',u).
\]
The five pairs $(z,y)$, $(x,y)$, $(z,y')$, $(x',y')$ and $(x,u)$ belong to $M$; the points $x$ and $x'$ may coincide, and so may $y'$ and $u$, which \cref{lem:five} allows.
The points $x$ and $x'$ precede $z$, and the points $y'$ and $u$ come after $y$ in the direction $\sigma$.
The lengths $\lambda=\norm{x-z}$ and $\mu=\norm{y'-y}$ are at most $\eps$ by \eqref{eq:bin}.
The projection distances $d(x,z)$ and $d(x',z)$ lie between $t$ and $(1+\eps)\,t$, so that by \eqref{eq:proj} the ratio $\norm{x'-z}/\lambda$ lies between $c_0/(1+\eps)$ and $(1+\eps)/c_0$; the ratio $\norm{u-y}/\mu$ lies between $0.99\,c_0$ and $1/c_0$.
Both ratios lie in $[0.95,1.05]$.
Finally, $\lambda\ge t$ and $\mu\ge d$, so that by \eqref{eq:patharms} the three pairs $(z,y)$, $(x,y)$ and $(z,y')$ are $(\eps\lambda,\eps\mu)$-flanked.
This contradicts \cref{lem:five} and proves \eqref{eq:pathsep}.

\stepname{Step 5: the anchors determine the scale.}
We apply \cref{lem:arcs}(iii) to a walk $(x,y,z,y',x')$ with the origin $o$ and with $S=\eps t$.
The condition (W1) holds because $t\le\eps$ by \eqref{eq:bin} and $a_x,a_{x'}\le\eps t$; (W2) holds by \eqref{eq:patharms}, and (W3) holds in the short case.
The anchors satisfy the hypotheses of (iii) by \eqref{eq:patharms}, \eqref{eq:pathanchor} and \eqref{eq:pathsep}.
Hence
\begin{equation}\label{eq:paththree}
\norm{u-u'}\asymp d,\qquad\Norm{\dot P_{xu}(o)-\dot P_{x'u'}(o)}\asymp td,\qquad\Norm{P_{xu}(o)-P_{x'u'}(o)}\asymp t^2d .
\end{equation}
The three vectors $u$, $\dot P_{xu}(o)$ and $P_{xu}(o)$ depend only on the copy at which the path $(x,y,z)$ starts: the anchor is a fixed pair with fixed flanks, and for the fixed class the origin is determined by $x$.
The two copies at which the two paths of a walk start are different, because $u\ne u'$ by \eqref{eq:pathsep}.

We apply \cref{lem:records} three times to the set of the copies at which a path of a walk starts, of which there are at most $|M|\le m^2$, with the vectors $u$, with the vectors $\dot P_{xu}(o)$, and with the vectors $P_{xu}(o)$.
For every walk and each of the three kinds of vectors we obtain a holder, which is one of the two copies of the walk, and a record.
For every walk, two of the three kinds have the same holder.
Now fix a copy, two of the three kinds, and two records, and consider the walks for which the copy is the holder for both kinds with these records.
By \cref{lem:records}, the two distances vary by factors of less than $4$ among these walks, and hence their quotient, which by \eqref{eq:paththree} is $\asymp t$ or $\asymp t^2$, varies by a factor of less than $16$.
Thus these walks have the same $t$ up to a constant factor.
Since $t\le d(x,z)\le(1+\eps)\,t$, the paths of these walks that start at the fixed copy have $O(1)$ different exponents, and by admissibility there are $O(\ell_3)$ of them.
There are $O(|M|/\ell_2)$ copies, three choices of two kinds, and $(2k+1)^2$ pairs of records.
Hence the number of walks is
\[
O\Bigl(\frac{|M|}{\ell_2}\cdot k^2\cdot\ell_3\Bigr)=O\Bigl(\frac{|M|}{k^2}\Bigr),
\]
which contradicts the lower bound $|M|/(768k)$ of Step~2 if $k$ is large enough.
\end{proof}

\subsection{The encoding lemma}\label{app:encoding}

The last tool is a bound for graphs in which, from every vertex, the two-step paths have only few different step lengths.
It is the place where the five-pair lemma is used for the second time.

\begin{lemma}[encoding lemma]\label{lem:encoding}
In the local setting, with $w$ as in \cref{app:flanked}, let $S_0\ge1$ be an integer, and let $H$ be a bipartite graph with the following properties.
\begin{enumerate}[label=(H\arabic*),nosep,leftmargin=*]
\item Every vertex $\hat z$ of $H$ belongs to a point $z\in R\cup B$. Every edge joins a vertex $\hat x$ of a red point $x$ and a vertex $\hat y$ of a blue point $y$ such that $(x,y)$ is a pair of $M$ that passes the flank tests of \cref{app:flanked}, and different edges have different pairs.
\item Every vertex $\hat x$ has a set $D(\hat x)$ of at most $S_0$ integers, its \emph{dictionary}, such that $\lfloor\log d(x,z)\rfloor\in D(\hat x)$ for every path $\hat x,\hat y,\hat z$ in $H$ in which the ranks of $x$ and $z$ in $N(y)$ differ by at least $w$.
\end{enumerate}
Then $H$ has $O\bigl(n_H\,w\,(1+S_0)^2\bigr)$ edges, where $n_H$ is the number of its vertices.
\end{lemma}

By (H1), the neighbors of a vertex belong to distinct points.
The idea of the proof is as follows.
Suppose that all vertices have a large degree, and pick an edge $\hat x_0\hat y_0$ at random.
Among the neighbors of $\hat y_0$ we look at $\hat x_0$ and at a random dyadic interval next to it, and we write down, in dyadic units, at which distances from $x_0$ the members of this interval lie; we do the same among the neighbors of $\hat x_0$.
By (H2), each of the two descriptions is short.
If a neighbor $\hat x_1$ of $\hat y_0$ in the interval and a neighbor $\hat y_1$ of $\hat x_0$ in the other interval could each reproduce the description that was made on the other side, we would find the five pairs of \cref{lem:five}.
Hence one of the two sides admits no such neighbor, and an entropy count shows that this is only possible if a description is about as long as the logarithm of the degree.

\begin{proof}
It suffices to show that for every nonempty set $E'$ of edges of $H$, some vertex has a positive number of edges of $E'$ that is at most $C\,w\,(1+S_0)^2$, where $C$ is an absolute constant.
Then we can delete the vertices of $H$ one by one in such a way that every deletion removes at most $C\,w\,(1+S_0)^2$ edges.

Fix $E'$, and let $d_*$ be the smallest positive degree in the graph with the edge set $E'$; all neighbors and degrees below refer to this graph.
If $d_*<2w$, we are done; let $d_*\ge2w$.

\stepname{Step 1: residue classes.}
At every vertex $\hat b$ we order the neighbors by the projections of their points, and we let the neighbors whose ranks in this order have the same residue modulo $w$ form a \emph{residue class}.
Every residue class has at least $d_*/(2w)$ and at least two members.
The ranks of two members of a residue class differ by at least $w$, also in the list $N(b)$.
Hence, by (H2),
\begin{equation}\label{eq:encdict}
\lfloor\log d(a,c)\rfloor\in D(\hat a)\qquad\text{for any two members $\hat a\ne\hat c$ of a residue class.}
\end{equation}
For an edge $\hat a\hat b$, the \emph{residue class of $\hat a$ at $\hat b$} is the residue class of neighbors of $\hat b$ that contains $\hat a$.

\stepname{Step 2: sampling an interval and observing it.}
Consider a residue class $\mathcal G$ with $r$ members, and a number $\vartheta\in[0,1)$, its \emph{shift}, which is fixed in Step~3.
The \emph{position} of a member $\hat a$ is $\pi(a)-\min_{\hat c\in\mathcal G}\pi(c)+\vartheta$; by \eqref{eq:bin} it lies in $[0,2)$.
For an integer $j\le1$, the \emph{intervals of level $j$} are the intervals $[i2^j,(i+1)2^j)$ with integers $i$.
For a member $\hat a$ and $j\le1$, let $I_j(\hat a)$ be the interval of level $j$ that contains the position of $\hat a$, and let $n_j(\hat a)$ be the number of members with positions in $I_j(\hat a)$.
For $j\le0$, let the \emph{sibling} $I'_j(\hat a)$ be the other interval of level $j$ in $I_{j+1}(\hat a)$, and let
\[
u_j(\hat a)=\log\frac{n_{j+1}(\hat a)}{n_j(\hat a)}\ \ge0 .
\]
Since $n_1(\hat a)=r$ and $n_j(\hat a)=1$ for all small $j$, these numbers sum to $\log r$ over $j\le0$.
\emph{Sampling from the start $\hat a$} means to choose a level $j\le0$ with probability $u_j(\hat a)/\log r$.
The sibling $I'_j(\hat a)$ of the chosen level contains at least one member, because $u_j(\hat a)>0$.

For a member $\hat c$ with position in the sibling we record three data: on which side of $a$ the point $c$ lies; the integer $\eta=\lfloor\log d(a,c)\rfloor$; and the index $i\in\{0,\dots,63\}$ with $2^\eta(1+i/64)\le d(a,c)<2^\eta(1+(i+1)/64)$.
The set $\xi$ of these triples, over all members in the sibling, is the \emph{observation}.
All members in the sibling lie on the same side of $a$.
The \emph{span} of the observation is $\eta_{\max}-\eta_{\min}+1$, where $\eta_{\max}$ and $\eta_{\min}$ are the largest and the smallest integer $\eta$ in its triples.
An observation $\xi$ is \emph{possible} from the start $\hat a$ if sampling from $\hat a$ yields it with positive probability.

\stepname{Step 3: shifts with a small average span.}
We claim that there is an absolute constant $C_2$ such that every residue class has a shift for which the following holds: if $\hat a$ is a uniformly random member of the residue class and we sample from the start $\hat a$, the expected span of the observation is at most $C_2$.

To see this, let the shift $\vartheta$ be uniformly random in $[0,1)$, and fix a member $\hat a$.
For an integer $l$, let $A_l$ be the logarithm of the number of members $\hat c$ with $d(a,c)\le2^l$, including $\hat a$; this number does not depend on $\vartheta$, it is nondecreasing in $l$, and its increments sum to $\log r$.
For $j\le0$, let $\zeta_j$ be the smallest positive integer $\zeta$ such that the position of $\hat a$ has distance more than $2^{j-\zeta}$ from both endpoints of $I_j(\hat a)$; it exists with probability $1$.
The position of $\hat a$ modulo $2^j$ is uniformly distributed, because the length $1$ of the range of $\vartheta$ is a multiple of $2^j$.
Hence $\Pr[\zeta_j\ge\zeta]\le2^{2-\zeta}$, and $\Pr[\zeta_j=\zeta]\le\min(1,2^{2-\zeta})$.
If $\zeta_j=\zeta$, then all members $\hat c$ with $d(a,c)\le2^{j-\zeta}$ have their positions in $I_j(\hat a)$, and the members in the sibling $I'_j(\hat a)$ satisfy $2^{j-\zeta}<d(a,c)<2^{j+1}$.
Therefore, if $\zeta_j=\zeta$,
\[
u_j(\hat a)\le A_{j+1}-A_{j-\zeta}\qquad\text{and the span at level $j$ is at most $\zeta+1$.}
\]
For a fixed $\zeta$, the sum of $A_{j+1}-A_{j-\zeta}$ over all $j$ counts every increment of $A$ at most $\zeta+1$ times.
Let $b_j$ be the span of the observation at level $j$, and $b_j=0$ if the sibling $I'_j(\hat a)$ contains no member.
Then
\[
\EE_\vartheta\Bigl[\sum_{j\le0}u_j(\hat a)\,b_j\Bigr]\le\sum_{\zeta\ge1}\min(1,2^{2-\zeta})\,(\zeta+1)\sum_{j\le0}\bigl(A_{j+1}-A_{j-\zeta}\bigr)\le\log r\sum_{\zeta\ge1}\min(1,2^{2-\zeta})\,(\zeta+1)^2 .
\]
The last sum is an absolute constant $C_2$.
Dividing by $\log r$, we see that the expected span, over the random shift and the sampling from $\hat a$, is at most $C_2$.
This holds for every member $\hat a$, hence also for a uniformly random member, and some shift is at least as good as the average.
We fix such a shift for every residue class.

\stepname{Step 4: a code for observations.}
Let $\hat a$ be a vertex.
We encode an observation $\xi$ all of whose integers $\eta$ belong to $D(\hat a)$ by a binary word: first the position of $\eta_{\max}$ in the sorted dictionary $D(\hat a)$, with $\lceil\log(1+S_0)\rceil$ bits; then one bit for the side; then the span $b$ in unary, with $b-1$ ones and a zero; then, for $\eta=\eta_{\max},\eta_{\max}-1,\dots,\eta_{\max}-b+1$, a table of $64$ bits that tells which indices $i$ occur together with $\eta$.
The word determines $\xi$, and no word is a prefix of another one.
Its length $L_{\hat a}(\xi)$ satisfies
\begin{equation}\label{eq:enclength}
L_{\hat a}(\xi)\le\log(1+S_0)+2+65\,b,\qquad\text{and}\qquad\sum_\xi2^{-L_{\hat a}(\xi)}\le1
\end{equation}
by Kraft's inequality, where the sum is over all observations that can be encoded at $\hat a$.
By \eqref{eq:encdict}, every observation that is possible from the start $\hat a$, in any residue class that contains $\hat a$, can be encoded at $\hat a$.

\stepname{Step 5: the experiment.}
We choose an edge $\hat x_0\hat y_0$ of $E'$ uniformly at random, with $\hat x_0$ red and $\hat y_0$ blue.
In the residue class of $\hat x_0$ at $\hat y_0$, whose size we call $r_R$, we sample from the start $\hat x_0$ and obtain a sibling $I_R$ and an observation $\xi_R$.
Independently, in the residue class of $\hat y_0$ at $\hat x_0$, whose size we call $r_B$, we sample from the start $\hat y_0$ and obtain a sibling $I_B$ and an observation $\xi_B$.
Thus $\xi_R$ describes neighbors of $\hat y_0$ as seen from $\hat x_0$, and $\xi_B$ describes neighbors of $\hat x_0$ as seen from $\hat y_0$.

The \emph{red extension succeeds} if $I_R$ contains a member $\hat x_1$ such that $\xi_B$ is possible from the start $\hat y_0$ in the residue class of $\hat y_0$ at $\hat x_1$.
The \emph{blue extension succeeds} if $I_B$ contains a member $\hat y_1$ such that $\xi_R$ is possible from the start $\hat x_0$ in the residue class of $\hat x_0$ at $\hat y_1$.

\stepname{Step 6: the two extensions cannot both succeed.}
Suppose they do, with $\hat x_1$ and $\hat y_1$ as above.
The observation $\xi_R$ contains the triple of $\hat x_1$.
Since $\xi_R$ is possible in the residue class of $\hat x_0$ at $\hat y_1$, this residue class has a member $\hat x_2$ with the same triple.
In the same way, $\xi_B$ contains the triple of $\hat y_1$, and the residue class of $\hat y_0$ at $\hat x_1$ has a member $\hat y_2$ with the same triple.
We check the hypotheses of \cref{lem:five} for the points $x_0,x_1,x_2$ and $y_0,y_1,y_2$.

The five pairs $(x_0,y_0)$, $(x_1,y_0)$, $(x_0,y_1)$, $(x_2,y_1)$ and $(x_1,y_2)$ belong to edges of $H$ and hence to $M$.
The points $x_1$ and $x_2$ lie on the same side of $x_0$, and $d(x_0,x_1)$ and $d(x_0,x_2)$ lie in the same interval $[2^\eta(1+i/64),2^\eta(1+(i+1)/64))$, so that their ratio lies between $64/65$ and $65/64$; the same holds for $y_1$, $y_2$ and $y_0$.
Let $\lambda=\norm{x_1-x_0}$ and $\mu=\norm{y_1-y_0}$; both are at most $\eps$ by \eqref{eq:bin}.
By \eqref{eq:proj}, the ratios $\norm{x_2-x_0}/\lambda$ and $\norm{y_2-y_0}/\mu$ lie between $64c_0/65$ and $65/(64c_0)$, and hence in $[0.95,1.05]$.

It remains to find the flanks.
In each of the four paths
\[
\hat x_0,\hat y_0,\hat x_1;\qquad\hat y_0,\hat x_0,\hat y_1;\qquad\hat x_0,\hat y_1,\hat x_2;\qquad\hat y_0,\hat x_1,\hat y_2
\]
the two ends are members of one residue class at the middle vertex, so that their ranks in the list of the middle point differ by at least $w$.
Consider the first path.
The ball of radius $d(x_0,x_1)$ around $x_0$ in $N(y_0)$ contains all members of $N(y_0)$ between $x_0$ and $x_1$, and so does the ball of the same radius around $x_1$; these are more than $w$ members.
By (H1) and \cref{lem:flanked}(ii), the flanks of $(x_0,y_0)$ and of $(x_1,y_0)$ have red arms of length at most $\alpha\,d(x_0,x_1)/c_0\le\eps\lambda$.
In the same way, the second path shows that the flanks of $(x_0,y_0)$ and of $(x_0,y_1)$ have blue arms of length at most $\eps\mu$, the third path shows that the flanks of $(x_0,y_1)$ have red arms of length at most $\alpha\,d(x_0,x_2)/c_0\le\eps\lambda$, and the fourth path shows that the flanks of $(x_1,y_0)$ have blue arms of length at most $\eps\mu$.
Thus the three pairs $(x_0,y_0)$, $(x_1,y_0)$ and $(x_0,y_1)$ are $(\eps\lambda,\eps\mu)$-flanked, which contradicts \cref{lem:five}.

\stepname{Step 7: the price of a failure.}
We show that
\begin{equation}\label{eq:encprice}
\EE\bigl[\mathbf 1[\text{the red extension fails}]\cdot\log r_R\bigr]\le\EE\bigl[L_{\hat y_0}(\xi_B)\bigr]\le\log(1+S_0)+2+65\,C_2 .
\end{equation}
For the second inequality, condition on $\hat x_0$ and on the residue class of $\hat y_0$ at $\hat x_0$.
Then $\hat y_0$ is a uniformly random member of this residue class, so that the expected span of $\xi_B$ is at most $C_2$ by Step~3, and the bound follows from \eqref{eq:enclength}.

For the first inequality, condition on $\hat y_0$ and on the residue class $\mathcal G$ of $\hat x_0$ at $\hat y_0$, and let $r=r_R$ be its size.
Then $\hat x_0$ is a uniformly random member of $\mathcal G$.
For a member $\hat a$ of $\mathcal G$ and an observation $\xi$, let $p(\xi\mid\hat a)$ be the probability that $\xi_B=\xi$ if $\hat x_0=\hat a$; we say that $\hat a$ \emph{supports} $\xi$ if this probability is positive, that is, if $\xi$ is possible from the start $\hat y_0$ in the residue class of $\hat y_0$ at $\hat a$.
The red extension fails if and only if no member in the sibling $I_R$ supports $\xi_B$.

Fix an observation $\xi$ that has a supporting member.
We define a probability distribution $q_\xi$ on the supporting members by a random descent through the intervals of $\mathcal G$, from the interval $[0,2)$ of level $1$ to an interval that contains one member.
At an interval both of whose halves contain supporting members, we go to a half with a probability proportional to the number of all members in it.
At an interval only one of whose halves contains a supporting member, we go to that half; we call this a \emph{forced} step.
Let $\hat a$ be a supporting member.
If no step were forced, the descent would reach $\hat a$ with probability $\prod_{j\le0}n_j(\hat a)/n_{j+1}(\hat a)=1/r$.
On the way to $\hat a$, the step from $I_{j+1}(\hat a)$ to $I_j(\hat a)$ is forced exactly if the sibling $I'_j(\hat a)$ contains no supporting member.
Hence
\[
Z(\hat a,\xi):=\log\bigl(r\,q_\xi(\hat a)\bigr)=\sum_{j\,:\,\text{the step to }I_j(\hat a)\text{ is forced}}u_j(\hat a) .
\]
On the other hand, if $\hat x_0=\hat a$ and $\xi_B=\xi$, then $\hat a$ supports $\xi$, the red sampling chooses the level $j$ with probability $u_j(\hat a)/\log r$, independently of $\xi_B$, and the red extension fails exactly if the step to $I_j(\hat a)$ is forced.
So the conditional probability that the red extension fails is $Z(\hat a,\xi)/\log r$, and
\[
\EE\bigl[\mathbf 1[\text{the red extension fails}]\cdot\log r\bigr]=\EE\bigl[Z(\hat x_0,\xi_B)\bigr],
\]
where both expectations are conditional on $\hat y_0$ and $\mathcal G$.
Now we use the code of Step~4 at the vertex $\hat y_0$.
Since $\hat x_0$ is uniform in $\mathcal G$,
\[
\EE\bigl[2^{Z(\hat x_0,\xi_B)-L_{\hat y_0}(\xi_B)}\bigr]=\sum_{\hat a\in\mathcal G}\frac1r\sum_\xi p(\xi\mid\hat a)\;r\,q_\xi(\hat a)\;2^{-L_{\hat y_0}(\xi)}\le\sum_\xi2^{-L_{\hat y_0}(\xi)}\sum_{\hat a}q_\xi(\hat a)\le1
\]
by \eqref{eq:enclength}.
Since $2^u\ge1+u\ln2$ for all real $u$, this gives $\EE[Z(\hat x_0,\xi_B)]\le\EE[L_{\hat y_0}(\xi_B)]$.
Taking the expectation over $\hat y_0$ and $\mathcal G$ proves \eqref{eq:encprice}.

\stepname{Step 8: conclusion.}
The inequality \eqref{eq:encprice} also holds with the two colors exchanged.
By Step~6, at least one of the two extensions fails, and $r_R,r_B\ge d_*/(2w)$ by Step~1.
Hence
\begin{align*}
\log\frac{d_*}{2w}&\le\EE\bigl[\mathbf 1[\text{the red extension fails}]\cdot\log r_R+\mathbf 1[\text{the blue extension fails}]\cdot\log r_B\bigr]\\
&\le2\log(1+S_0)+4+130\,C_2 ,
\end{align*}
that is, $d_*\le C\,w\,(1+S_0)^2$ with $C=2^{5+130C_2}$.
\end{proof}

\subsection{Proof of Claim~\ref{claim:local} and of Theorem~\ref{thm:count}}\label{app:proofcount}

We put the parts together.
Recall the standing assumption $\Delta\ge k^{18}$ of \cref{app:flanked}, the numbers $w$, $\ell_1$, $\ell_2$, $\ell_3$, and the good pairs of \cref{app:scale}.

\stepname{Removing two maximal families.}
Let $\mathcal F_R$ be an admissible family of red two-step paths that is maximal with respect to inclusion, and let $\mathcal F_B$ be a maximal admissible family of blue two-step paths.
By \cref{lem:paths}, each of them has fewer than $|M|/32$ paths, and a path contains two pairs.
Let $M'$ be the set of the good pairs that occur neither in a path of $\mathcal F_R$ nor in a path of $\mathcal F_B$.
By \cref{lem:scale},
\[
|M'|>\tfrac34|M|-\tfrac18|M|>\tfrac12|M| .
\]

\stepname{The graph.}
We define a bipartite graph $H$ with one edge for every pair of $M'$.
Its vertices are the copies of \cref{app:paths}, split once more by a label: the edge of a pair $(x,y)\in M'$ joins
\begin{align*}
\hat x&=\bigl(\text{the copy of $x$ to which $(x,y)$ belongs},\ c_y(x)\bigr)\qquad\text{and}\\
\hat y&=\bigl(\text{the copy of $y$ to which $(x,y)$ belongs},\ c_x(y)\bigr).
\end{align*}
Thus the label at each end is the one that is given by the other end.
Every color has at most $4|M|/\ell_2$ copies, and there are at most $2k$ labels, so that $H$ has at most $16k|M|/\ell_2$ vertices.
The property (H1) of \cref{lem:encoding} holds, because good pairs pass the flank tests.

\stepname{The dictionaries.}
Let $S_0=\lfloor\ell_2/\ell_3\rfloor$; then $1\le S_0\le2k^4$ if $k$ is large enough.
We say that a copy is \emph{full} at an integer if $\ell_3$ paths of $\mathcal F_R$ with this exponent start at it (for a copy of a red point; we use $\mathcal F_B$ for a copy of a blue point).
The paths of an admissible family that start at one copy have distinct first pairs, which belong to the copy, so that there are at most $\ell_2$ of them.
Hence a copy is full at no more than $S_0$ integers.
The dictionary $D(\hat x)$ of a vertex $\hat x$ is the set of the integers at which its copy is full.

We verify (H2).
Let $\hat x,\hat y,\hat z$ be a path in $H$ such that the ranks of $x$ and $z$ in $N(y)$ differ by at least $w$; by symmetry we may assume that $x$ and $z$ are red.
The pairs $(x,y)$ and $(z,y)$ are good.
Both edges end at the vertex $\hat y$, whose label is $c_x(y)$ as well as $c_z(y)$; hence $c_x(y)=c_z(y)$.
Thus $(x,y,z)$ is a red two-step path, and it starts at the copy of $\hat x$.
Its two pairs belong to $M'$ and therefore occur in no path of $\mathcal F_R$.
Since $\mathcal F_R$ is maximal, adding the path $(x,y,z)$ to $\mathcal F_R$ must violate the second condition of admissibility, which means that the copy of $\hat x$ is full at the exponent $\lfloor\log d(x,z)\rfloor$ of the path.
This is (H2).

\stepname{The count.}
By \cref{lem:encoding},
\[
\frac{|M|}2<|M'|=O\Bigl(\frac{k|M|}{\ell_2}\cdot w\cdot(1+S_0)^2\Bigr)=O\Bigl(\frac{|M|\,k^{16}}{\ell_2}\Bigr),
\]
because $w=O(k^7)$ and $S_0=O(k^4)$.
Hence $\ell_2=O(k^{16})$.
By the definition of $\ell_2$ and $\ell_1$ this gives $\ell_1=O(k^{17})$ and $\Delta=O(k^{18})$, that is, $|M|=O(vk^{18})$.
This proves \cref{claim:local}.

\begin{proof}[Proof of \cref{thm:count}]
Let $M$ be a marking for an admissible threshold on crossed chains of size $m$, and let $k=\K(m)$; it suffices to consider crossed chains of size exactly $m$, because the bound that we prove is nondecreasing in $m$.
If $k<k_0$, then $|M|\le m^2\le2^{k_0}m$.
Otherwise \cref{claim:local} bounds the number of pairs of $M$ between any two bins with $v$ points by $O(vk^{18})$, and the sum over the $O(1)$ pairs of bins is $O(mk^{18})$, as explained in \cref{app:setting}.
Hence $\bfun(m)=O(m\,\K(m)^{18})=O(m\log^{18}m)$.
\end{proof}

\stepname{Where the exponent comes from.}
The exponent $18$ is the sum of four contributions: $7$ from the threshold $w$ of the flank tests (the bound $O(vk^5)$ of \cref{lem:layers}, the $k$ depths of a rank tree, and the $P_0=O(k)$ residues); $1$ from the labels that split the vertices of $H$; $8$ from the square of the size $S_0=O(k^4)$ of the dictionaries; and $2$ from the passage from $\ell_2$ to $\Delta$.
We made no attempt to optimize these exponents.

\section{Proof of the Lemma on Decision and Optimization}\label{app:opt}

This appendix proves \cref{lem:opt}.
Let $c\ge1$ be the constant of the lemma, let $\mathcal A$ be the decision algorithm, and let $C_{\mathcal A}\ge1$ be a constant such that $\mathcal A$ takes at most $C_{\mathcal A}\,u\,\K(u)^c$ expected steps on crossed chains of size $u$ on which no red--blue pair has squared distance less than the threshold.
We write $V(v)=v\,\K(v)^c$; the function $V(v)/v$ is nondecreasing.

The algorithm of the lemma does not know the constant $C_{\mathcal A}$.
It consists of two parts.
The first part is a recursive algorithm that works with a number $g$ in place of $C_{\mathcal A}$; we call $g$ the \emph{guess}.
The second part makes repeated \emph{attempts}: it runs the recursive algorithm with the guesses $1,2,4,\dots$, each time for a limited number of steps, until one of these runs ends.
We describe and analyze the recursive algorithm first.

\stepname{The recursive algorithm.}
The input consists of crossed chains $(R,B)$, of size $v$ say, and of a guess $g$, which is a power of two.
For crossed chains of size $u$ the algorithm uses the \emph{budget}
\[
W_g(u)=1024\,g\,u\,\K(u)^c=1024\,g\,V(u) .
\]
If $v<128$, or if one of the two chains has at most $32$ points, the algorithm computes all red--blue distances; this takes $O(v)$ time.
Otherwise it cuts each chain into $32$ intervals whose sizes differ by at most one.
A \emph{piece} is a pair of an interval of the red chain and an interval of the blue chain; the $1024$ pieces are subchains of $(R,B)$, and each has size at most $v/32+2\le3v/64$.
The algorithm puts the pieces into a uniformly random order and processes them one after the other.
It maintains a red--blue pair, the \emph{current pair}, and its squared distance $\delta$; note that $\delta>0$, because the two cubes are disjoint.
\begin{enumerate}[label=(\arabic*),nosep,leftmargin=*]
\item For the first piece, it computes a closest red--blue pair of the piece recursively, with the same guess, and makes it the current pair.
\item For every further piece, of size $u$ say, it runs $\mathcal A$ on the piece with the threshold $\delta$, for at most $W_g(u)$ steps. We call this a \emph{trial}.
If the trial ends within $W_g(u)$ steps with the answer ``no'', the piece is skipped.
Otherwise the algorithm computes a closest red--blue pair of the piece recursively, with the same guess, and this pair becomes the current pair if its squared distance is smaller than $\delta$.
\end{enumerate}
At the end the algorithm returns the current pair.
The random order is produced from fair random bits by rejection sampling: to choose one of $\ell$ remaining pieces, the algorithm draws $\lceil\log\ell\rceil$ bits and repeats this until the resulting number is smaller than $\ell$.
If $c$ is an integer, as in the proof of \cref{thm:main}, the number $V(u)$ is computed with arithmetic operations.
Otherwise the algorithm replaces $\K(u)^c$ by $(2^c)^{\lceil\log\K(u)\rceil}$, where the number $2^c$ is a constant of the algorithm; this increases $V(u)$ by a factor between $1$ and $2^c$, and the analysis below applies with larger constants.

\stepname{Correctness.}
Whatever the guess is, the recursive algorithm returns a closest red--blue pair of $(R,B)$ whenever it ends.
Indeed, a piece is skipped only if $\mathcal A$ has answered that none of its pairs has squared distance less than $\delta$, and the answers of $\mathcal A$ are correct.
By induction over the pieces, the current pair is therefore always a closest red--blue pair among the pairs of the pieces that have been processed, and every red--blue pair belongs to a piece.

\stepname{The number of recursive calls.}
From now on let $g\ge C_{\mathcal A}$, and consider an input for which the recursive algorithm cuts the chains.
We call a piece \emph{improving} if it is the first piece or if it contains a pair whose squared distance is smaller than the value of $\delta$ at the time when the piece is processed.

The expected number of improving pieces is less than $9$.
Indeed, the $i$-th piece of the random order can only be improving if its smallest squared distance is smaller than those of all earlier pieces; given the set of the first $i$ pieces, each of them is equally likely to be the $i$-th one, so that this happens with probability at most $1/i$, and $\sum_{i=1}^{1024}1/i<1+\ln1024<9$.

For a piece that is not improving, the correct answer of the trial is ``no''.
The algorithm calls itself for such a piece only if the trial does not end within its budget.
The random bits of the trial are independent of everything that happened before.
By Markov's inequality and the assumption on $\mathcal A$, a trial for a piece of size $u$ exceeds its budget with probability at most
\[
\frac{C_{\mathcal A}\,u\,\K(u)^c}{W_g(u)}=\frac{C_{\mathcal A}}{1024\,g}\le\frac1{1024},
\]
whatever happened before.
There are $1023$ trials, so that the expected number of recursive calls for pieces that are not improving is less than $1$.
Altogether the expected number of recursive calls is less than $10$.

\stepname{The running time for a large guess.}
We show by induction on $v$ that the recursive algorithm with a guess $g\ge C_{\mathcal A}$ takes at most $C\,g\,V(v)$ expected steps on crossed chains of size $v$, for a constant $C$ that depends only on $c$.
If the algorithm computes all red--blue distances, it takes at most $C''v\le C''\,g\,V(v)$ steps for an absolute constant $C''$.
Otherwise it performs $1023$ trials outside of the recursive calls.
A trial is made for a piece of some size $u\le3v/64$, and in it $\mathcal A$ runs for at most
\[
W_g(u)=1024\,g\,V(u)\le1024\,g\cdot\tfrac{3}{64}\,V(v)=48\,g\,V(v)
\]
steps, because $V(u)/u\le V(v)/v$.
Counting the steps of $\mathcal A$ increases the running time of a trial by a constant factor.
The algorithm takes $O(v)$ expected further steps for cutting the chains, for the random order and for preparing the inputs of the trials; a trial that is stopped leaves no trace except its answer.
Altogether this is at most $C'\,g\,V(v)$ expected steps for a constant $C'$ that depends only on $c$.
Every recursive call is made for a piece of some size $u\le3v/64$, and its expected number of steps, given everything that happened before the call, is at most $C\,g\,V(u)\le C\,g\cdot\frac{3}{64}\,V(v)$ by the induction hypothesis.
The expected number of recursive calls is less than $10$, and hence the expected number of steps is at most
\[
C'\,g\,V(v)+10\cdot C\,g\cdot\tfrac3{64}\,V(v)\le C\,g\,V(v)\qquad\text{if }C\ge\tfrac{64}{34}\,C' .
\]
We choose $C=\max\{C'',\frac{64}{34}C'\}$.

\stepname{Doubling the guess.}
The algorithm of \cref{lem:opt} makes attempts $j=0,1,2,\dots$\,.
Let $(R,B)$ be its input, crossed chains of size $v$.
In attempt $j$ the algorithm runs the recursive algorithm on $(R,B)$ with the guess $2^j$ and with fresh random bits, for at most $4^j\,V(v)$ steps.
If the recursive algorithm ends within this number of steps, the pair that it returns is a closest red--blue pair of $(R,B)$, and the algorithm returns this pair.
Otherwise the attempt is stopped, and the next attempt begins.

Let $j_0$ be the smallest number $j\ge0$ with $2^j\ge\max\{C_{\mathcal A},4C\}$, and consider an attempt $j=j_0+d$ with $d\ge0$.
Its guess is at least $C_{\mathcal A}$, so that the recursive algorithm with this guess takes at most $C\,2^j\,V(v)$ expected steps on $(R,B)$, as we have shown.
The attempt uses fresh random bits.
By Markov's inequality, it is therefore stopped with probability at most
\[
\frac{C\,2^j\,V(v)}{4^j\,V(v)}=\frac{C}{2^{j_0+d}}\le\frac1{4\cdot2^d} ,
\]
whatever happened in the earlier attempts; this bound is $1/4$ for $d=0$ and at most $1/8$ for $d\ge1$.
Attempt $j_0+d$ with $d\ge1$ takes place only if the attempts $j_0,\dots,j_0+d-1$ are stopped, which happens with probability at most $\frac14\cdot8^{-(d-1)}$.
Hence the expected number of steps of the recursive algorithm in all attempts together is at most
\[
\sum_{j=0}^{j_0}4^j\,V(v)+\sum_{d\ge1}\frac{4^{j_0+d}}{4\cdot8^{d-1}}\,V(v)
<\Bigl(\frac43+2\Bigr)\,4^{j_0}\,V(v)<4^{j_0+1}\,V(v).
\]
Counting the steps of an attempt increases its running time by a constant factor.
The number $4^{j_0}$ is a constant, because $2^{j_0}\le2\max\{C_{\mathcal A},4C\}$ by the choice of $j_0$.
Hence the expected running time of the algorithm is $O(V(v))=O(v\log^cv)$, where we used that $\K(v)\le3\log v$ for $v\ge2$; in particular, the algorithm stops with probability $1$.
The algorithm uses the exponent $c$, but neither $C_{\mathcal A}$ nor $C$.
This proves \cref{lem:opt}.

\begin{remark}[a simpler algorithm with a weaker bound]\label{rem:budget}
The repeated attempts can be avoided at the price of a factor that grows arbitrarily slowly.
Let $h\ge1$ be a nondecreasing unbounded function that is easy to compute, for example $h(u)=\K(\K(u))^2$, and run the recursive algorithm once, with the budget $u\,\K(u)^c\,h(u)$ in place of $W_g(u)$.
A trial with the correct answer ``no'' for a piece of size $u$ then exceeds its budget with probability at most $C_{\mathcal A}/h(u)$, which is at most $1/1024$ for every piece that is large enough.
The analysis of the recursive algorithm above, with an induction that starts at an input size for which all pieces are large enough, then gives the expected running time $O\bigl(v\,\K(v)^c\,h(v)\bigr)$; for the example this is $O\bigl(v\log^cv\,(\log\log v)^2\bigr)$.
\end{remark}

\section{Proof of the Crossed-Chain Cover}\label{app:cover}

This appendix proves \cref{lem:cover}.
Throughout, $(R,B)$ is a separated pair of size $m$; its cubes have side length $s$ and centers $c_R$ and $c_B$, and $D=\norm{c_B-c_R}>10^4s$.
In this appendix, $z$ denotes a point of either color and $w$ a point of a certain plane $\Pi$.
All computations use only arithmetic operations and comparisons; lengths, unit vectors and angles occur only in the analysis.
We write $k=\K(m)$.

\stepname{Overview.}
The proof has four steps.
Step~(1) gives a convex polygon in a plane to every point that can belong to a closest red--blue pair, such that polygons of the same color are disjoint and the polygons of the two points of a closest pair intersect.
Step~(2) covers all pairs of intersecting polygons of different colors by a list of pairs and by \emph{windows}; a window is a product of a set of points of one color and a set of points of the other color, and the polygons of the first set all cross a common strip of the plane.
Step~(3) shows that the points of the first set of a window can be cut into a constant number of \emph{runs}, each of which advances in almost one direction.
Step~(4) separates the points of the other color by the monotonicity argument that was described in \cref{sec:reductions}.
The products of point sets that remain are crossed chains.

\subsection{Step (1): a polygon for every candidate point}

We choose the midpoint of $c_R$ and $c_B$ as the origin.
Let $\hat g=(c_B-c_R)/D$, and let $\Pi$ be the plane through the origin that is orthogonal to $\hat g$.
For a point $z\in R\cup B$, let $\bar z\in\Pi$ be its orthogonal projection to $\Pi$, and let $h_z>0$ be its distance from $\Pi$, its \emph{height}; thus $x=\bar x-h_x\hat g$ for red points and $y=\bar y+h_y\hat g$ for blue points.
Since $z$ has distance at most $\frac{\sqrt3}{2}s$ from the center of its cube,
\begin{equation}\label{eq:heights}
\norm{\bar z}\le\tfrac{\sqrt3}{2}s\qquad\text{and}\qquad\Abs{h_z-\tfrac D2}\le\tfrac{\sqrt3}{2}s .
\end{equation}
Let $E_1,E_2\in\Pi$ be two orthogonal vectors whose lengths lie in $[1,\sqrt3]$.
Such vectors are obtained as follows: $E_1$ is the cross product of $c_B-c_R$ with a coordinate axis that is not parallel to it, $E_2$ is the cross product of $c_B-c_R$ with $E_1$, and each of the two vectors is divided by the largest absolute value of its coordinates.
We use the coordinates $(w_1,w_2)$ of the point $w=w_1E_1+w_2E_2$, and for a number $\varrho>0$ we write $Q_\varrho$ for the set of the points with $\abs{w_1},\abs{w_2}\le\varrho$, which is a square in these coordinates.
The square $Q=Q_s$ contains all points of $\Pi$ of norm at most $s$, so that all projections $\bar z$ lie in its interior by \eqref{eq:heights}, and every point of $Q$ has norm at most $\sqrt6s<3s$.

\stepname{Two families of affine functions.}
For $w\in\Pi$ we have $\norm{z-w}^2=F_z(w)+\norm{w}^2$ with the affine function $F_z(w)=\norm{z}^2-2\ip{\bar z}{w}$.
Thus the point of a color that is nearest to $w$ is the one with the smallest value $F_z(w)$.
We work with a second family of functions, which leads to slightly smaller regions; this makes the regions of different points of the same color disjoint also when many points are equally near.
Let
\[
a=\frac D4,\qquad c_z=\frac a{a+h_z},\qquad G_z(w)=\norm{z}^2+2ah_z-2\ip{\bar z}{w} .
\]
By \eqref{eq:heights}, $0.3<c_z<0.4$.
The algorithm needs only the points $\bar z$ and the numbers $ah_z$ and $c_z$, and these are obtained without square roots:
\[
\bar z=z-\frac{\ip{z}{c_B-c_R}}{D^2}\,(c_B-c_R),\qquad ah_z=\frac{\abs{\ip{z}{c_B-c_R}}}4,\qquad c_z=\frac{D^2}{D^2+4\,\abs{\ip{z}{c_B-c_R}}},
\]
where $D^2=\norm{c_B-c_R}^2$ and the origin is the midpoint of $c_R$ and $c_B$.
For two points $z,z'$ of the same color and for $w\in\Pi$,
\begin{equation}\label{eq:FG}
F_{z'}(w')-F_z(w')=c_z\norm{z'-z}^2+(1-c_z)\bigl(G_{z'}(w)-G_z(w)\bigr)\qquad\text{with}\quad w'=c_z\bar z+(1-c_z)\,w .
\end{equation}
Indeed, both sides are affine in $w$ with the linear part $-2(1-c_z)\ip{\bar z'-\bar z}{w}$, and for $w=\bar z$ the difference of the two sides is $c_z\bigl(\norm{z'}^2-\norm{z}^2-2\ip{\bar z'-\bar z}{\bar z}-\norm{z'-z}^2\bigr)-2a(1-c_z)(h_{z'}-h_z)=2c_zh_z(h_{z'}-h_z)-2a(1-c_z)(h_{z'}-h_z)$, which vanishes because $a(1-c_z)=c_zh_z$.

\stepname{The polygons.}
We apply \cref{prop:envelope2}(a) and (b) to the functions $G_z$ of the red points and, separately, to the functions $G_z$ of the blue points, each time with the square $Q_{4s}$.
The perturbation numbers of the two applications form one sequence, those of the red points first.
We obtain perturbed functions $\tilde G_z$ with $\abs{\tilde G_z-G_z}\le\eta$ on $Q_{4s}$, for a number $\eta>0$ that is as small as we wish, and for every point $z$ a convex polygon $C_z\subseteq Q_{4s}$, which may be empty, such that $\tilde G_z$ is smallest among the perturbed functions of its color on $C_z$, the polygons of one color have pairwise disjoint interiors, and their union is $Q_{4s}$.
The perturbation affects only these polygons: the points, their projections and all distances below are the original ones.
As explained in \cref{app:envelopes}, the polygons are represented symbolically: the algorithm never chooses the perturbation numbers, and it evaluates every comparison below that involves vertices of the polygons, of one color or of both, in constant time by the sign rule of \cref{app:envelopes} for the common sequence.
There are actual perturbation numbers, as small as we wish, for which all comparisons that the algorithm evaluates have the computed outcome, and the analysis below refers to such numbers.
We take them so small that $2\eta\le0.05\,\norm{z-z'}^2$ for any two different points $z,z'$, and so small that the proof of \cref{lem:overlap} below applies to each of the finitely many closest pairs.
The \emph{polygon} of $z$ is
\[
D_z=\bigl\{c_z\bar z+(1-c_z)\,w:\ w\in C_z\bigr\}\cap Q ,
\]
provided that this set has interior points; otherwise $z$ has no polygon.
So $D_z$ is obtained from $C_z$ by shrinking it towards $\bar z$ and clipping it with $Q$.
The polygons of all points have $O(m)$ vertices in total, because the clipping creates at most eight new vertices per polygon, and they are computed in $O(m\log m)$ expected time.
A point $w'\in Q$ is the image of the point $w=(w'-c_z\bar z)/(1-c_z)$, whose coordinates have absolute value at most $(1+c_z)\,s/(1-c_z)<4s$; hence
\begin{equation}\label{eq:Dz}
w'\in D_z\ \Longrightarrow\ G_z(w)\le G_{z'}(w)+2\eta\ \text{for all $z'$ of the color of $z$},\qquad\text{where }w=\frac{w'-c_z\bar z}{1-c_z}\in Q_{4s}.
\end{equation}

\begin{lemma}\label{lem:overlap}
If $(x,y)$ is a closest red--blue pair of $(R,B)$, then $x$ and $y$ have polygons, and the interiors of $D_x$ and $D_y$ intersect.
\end{lemma}

\begin{proof}
The segment from $x$ to $y$ meets $\Pi$ in the point $w'=(h_yx+h_xy)/(h_x+h_y)$, which is a convex combination of $\bar x$ and $\bar y$ and therefore an interior point of $Q$.
Let $x'\ne x$ be a red point.
The function $\norm{v-x'}^2-\norm{v-x}^2$ of $v\in\RR^3$ is affine; it has the value $\norm{x'-x}^2$ at $v=x$ and a nonnegative value at $v=y$, because $(x,y)$ is a closest pair.
At $v=w'$ it equals $F_{x'}(w')-F_x(w')$.
Hence
\[
F_{x'}(w')-F_x(w')\ge\frac{h_y}{h_x+h_y}\,\norm{x'-x}^2>c_x\norm{x'-x}^2,
\]
where the last step holds because $h_y>a$ and $x'\ne x$.
By \eqref{eq:FG}, $G_x(w)<G_{x'}(w)$ for the point $w=(w'-c_x\bar x)/(1-c_x)$, which is an interior point of $Q_{4s}$.
If $\eta$ is small enough, these finitely many strict inequalities also hold for the perturbed functions in a neighborhood of $w$.
No polygon $C_{x'}$ with $x'\ne x$ meets this neighborhood, so that the neighborhood belongs to $C_x$.
Hence $w'$ is an interior point of $D_x$.
In the same way $w'$ is an interior point of $D_y$.
\end{proof}

\begin{lemma}\label{lem:coplanar}
Let $z\ne z'$ be two points of the same color that have polygons.
\begin{enumerate}[label=(\roman*),nosep,leftmargin=*]
\item $F_{z'}(w')-F_z(w')\ge\frac14\norm{z'-z}^2>0$ for all $w'\in D_z$. In particular, $D_z$ and $D_{z'}$ are disjoint.
\item $\bar z\ne\bar z'$ and $\abs{h_{z'}-h_z}<10^{-3}\,\norm{\bar z'-\bar z}$.
\end{enumerate}
\end{lemma}

\begin{proof}
(i) Let $w'\in D_z$, and let $w$ be as in \eqref{eq:Dz}.
By \eqref{eq:FG} and \eqref{eq:Dz}, $F_{z'}(w')-F_z(w')\ge c_z\norm{z'-z}^2-2\eta\ge(0.3-0.05)\,\norm{z'-z}^2$; a common point of $D_z$ and $D_{z'}$ would satisfy this inequality and the same inequality with $z$ and $z'$ exchanged.

(ii) By (i), $F_{z'}-F_z$ is positive on $D_z$ and negative on $D_{z'}$.
On a segment between a point of $D_z$ and a point of $D_{z'}$ there is therefore a point $w\in Q$ with $F_z(w)=F_{z'}(w)$.
With $\norm{z}^2=\norm{\bar z}^2+h_z^2$, this equation reads
\[
(h_{z'}-h_z)(h_{z'}+h_z)=\ip{\bar z'-\bar z}{2w-\bar z'-\bar z}.
\]
We have $h_{z'}+h_z\ge D-\sqrt3s$ by \eqref{eq:heights}, and $\norm{2w-\bar z'-\bar z}<(6+\sqrt3)\,s$.
If $\bar z'=\bar z$, the equation gives $h_{z'}=h_z$ and hence $z'=z$.
Otherwise it gives $\abs{h_{z'}-h_z}<\frac{(6+\sqrt3)s}{D-\sqrt3s}\norm{\bar z'-\bar z}$, and the fraction is smaller than $10^{-3}$ because $D>10^4s$.
\end{proof}

\subsection{Step (2): strips and windows}

We say that a red point $x$ and a blue point $y$ \emph{overlap} if they have polygons whose interiors intersect.
By \cref{lem:overlap}, it suffices to cover all overlapping pairs.

\stepname{Overlaps at vertices.}
For every vertex of a polygon $D_x$ of a red point we determine the polygon $D_y$ of a blue point that contains it, if there is one, and we add the pair $(x,y)$ to the list of pairs; we do the same with the colors exchanged.
By \cref{lem:coplanar}(i) a point lies in at most one polygon of each color, and by \cref{prop:envelope2}(d) this step takes $O(m\log m)$ expected time and lists $O(m)$ pairs.
All polygons are clipped with the same square $Q$, so that a vertex of a polygon of one color can coincide with a vertex of a polygon of the other color or lie on one of its edges; \cref{prop:envelope2}(d) covers these cases, because the polygons are closed.

Let $x$ and $y$ overlap, and suppose that the pair $(x,y)$ is not listed.
Then $D_x\cap D_y$ is a convex polygon with interior points; let $w$ be one of its vertices.
The point $w$ is a vertex neither of $D_x$ nor of $D_y$, because the pair is not listed.
Hence in a neighborhood of $w$ the boundary of $D_x$ is contained in a line, and so is the boundary of $D_y$, and $D_x\cap D_y$ can have a vertex at $w$ only if both lines exist and are different.
We call such a point a \emph{crossing}: it lies in the relative interior of an edge of $D_x$ and in the relative interior of an edge of $D_y$, and the two edges are not parallel.
It remains to cover, for every crossing of an edge of a polygon $D_x$ with an edge of a polygon $D_y$, the pair $(x,y)$.

\stepname{Coordinates.}
We use the three systems $(\xi,\tau)=(w_1,w_2)$, $(w_2,w_1)$ and $(w_1+w_2,w_2)$.
An edge whose endpoints differ by $(\Delta w_1,\Delta w_2)$ is \emph{admissible} for a system if $\abs{\Delta\xi}\ge\frac12\max\{\abs{\Delta w_1},\abs{\Delta w_2}\}$.
Every edge is admissible for at least two of the three systems: it is admissible for the system whose $\xi$ is the coordinate with the larger difference, and if it is not admissible for the system of the other coordinate, then it is admissible for the third system.
Hence any two edges are admissible for a common system, and it suffices to treat the crossings between admissible edges for each system separately.
An admissible edge satisfies $\abs{\Delta\tau}\le2\abs{\Delta\xi}$, so that it is the graph of a function of $\xi$ with a slope of absolute value at most $2$.
In each system we write $w=\xi A_1+\tau A_2$ with vectors $A_1,A_2\in\Pi$; these are $(E_1,E_2)$, $(E_2,E_1)$ and $(E_1,E_2-E_1)$, respectively.
The linear map $J\colon w\mapsto(\xi,\tau)$ and its inverse have norm at most $5$, because $\norm{A_1},\norm{A_2}\le\sqrt6$ and $\abs{w_1},\abs{w_2}\le\norm{w}$.

\stepname{A tree of strips.}
Fix a system.
We sort the different abscissas $\xi$ of the endpoints of the admissible edges.
The intervals between consecutive abscissas are the leaves of a balanced binary tree whose nodes are sets of consecutive intervals: the root is the set of all intervals, and every node with at least two intervals has two children, the set of the first half of its intervals, rounded up, and the set of the remaining ones.
There are $O(m)$ intervals, so that the tree has height $O(k)$.
The \emph{strip} of a node is the set of the points of $\Pi$ whose abscissas lie between the smallest and the largest abscissa below the node; its \emph{width} $W$ is the difference of these two abscissas.
Every admissible edge is inserted at the root and handed down as follows.
At a node whose strip is contained in the range of abscissas of the edge, the edge is recorded as \emph{long}, and it is not handed down further.
At a node whose strip meets this range in an interval of positive length but is not contained in it, the edge is recorded as \emph{partial}, and it is handed down to both children.
A partial edge has an endpoint in the interior of the strip, so that each edge has at most two partial records on each level of the tree, and a long record occurs only at the root or at a child of a node with a partial record.
Hence there are $O(mk)$ records.

Consider a crossing of two admissible edges, and a leaf whose interval contains the abscissa of the crossing.
A crossing lies in the relative interiors of both edges, so that both edges extend over the whole interval of the leaf.
On the path from the root to this leaf, each of the two edges has a first node at which it is long.
At the higher one of these two nodes, one edge is long and the other one is long or partial.
It therefore suffices to cover, at every node, the crossings in its strip between the long edges of one color and the long or partial edges of the other color.

\stepname{Windows.}
Consider a node with a strip of width $W$, the list $\mathcal L$ of its long edges of one color, and the list $\mathcal S$ of its long and its partial edges of the other color.
The \emph{sample height} of a long edge is its ordinate $\tau$ at the middle of the strip, and the sample height of a partial edge is the ordinate of an endpoint in the interior of the strip.
If an edge of $\mathcal L$ and an edge of $\mathcal S$ cross in the strip, their sample heights differ by at most $2\cdot W/2+2W=3W$, because all slopes are at most $2$ in absolute value.
We sort both lists by sample height and form windows greedily: if $\tau_0$ is the smallest sample height of an edge of $\mathcal L$ that is not yet in a window, the next window consists of the edges of $\mathcal L$ with sample heights in $[\tau_0,\tau_0+W)$ and of the edges of $\mathcal S$ with sample heights in $[\tau_0-3W,\tau_0+4W]$.
The values $\tau_0$ of different windows differ by at least $W$, so that every edge of $\mathcal S$ belongs to at most eight windows of the node.
For each window we replace the edges by their points and remove duplicates; for every point of the first list we keep one of its long edges as its \emph{witness}.

Formally, a \emph{window} consists of a system of coordinates, a strip of width $W$, a number $\tau_0$, a set $S_1$ of points of one color, each with a witness, which is a long edge of its polygon with a sample height in $[\tau_0,\tau_0+W)$, and a set $S_2$ of points of the other color.
We have shown:

\begin{lemma}\label{lem:windows}
In $O(mk^2)$ expected time one can compute a list of $O(m)$ pairs and windows of total size $\sum(|S_1|+|S_2|)=O(mk)$ such that every overlapping pair is listed or belongs to $S_1\times S_2$ or to $S_2\times S_1$ for one of the windows.
\end{lemma}

\subsection{Step (3): runs}

A window with a single point in $S_1$ consists of one run, which is this point.
Fix a window with at least two points in $S_1$; by symmetry we assume that the points of $S_1$ are blue, and we call them $b_1,\dots,b_j$ in the order of the sample heights of their witnesses.
The witnesses are edges of pairwise disjoint polygons (\cref{lem:coplanar}), and each of them extends over the whole strip.
Hence they have the same order, from bottom to top, over every abscissa of the strip; we write $L_i(\xi)$ for the ordinate of the witness of $b_i$ over the abscissa $\xi$, so that $L_1<L_2<\dots<L_j$ over the strip.
All these ordinates lie in an interval of length $3W$, because the slopes are at most $2$ in absolute value.

\begin{lemma}\label{lem:turning}
The vectors $\Delta_i=\bar b_{i+1}-\bar b_i$, $1\le i<j$, are nonzero, and the unit vectors in their directions satisfy
\[
\sum_{i=1}^{j-2}\Norm{\frac{\Delta_{i+1}}{\norm{\Delta_{i+1}}}-\frac{\Delta_i}{\norm{\Delta_i}}}\le300 .
\]
\end{lemma}

\begin{proof}
In the coordinates of the window, $F_{b_{i+1}}(w)-F_{b_i}(w)=\norm{b_{i+1}}^2-\norm{b_i}^2-2\xi\ip{A_1}{\Delta_i}-2\tau\ip{A_2}{\Delta_i}$.
By \cref{lem:coplanar}(i), this function is positive on the witness of $b_i$ and negative on the witness of $b_{i+1}$, which lies above it.
Hence $v_i:=\ip{A_2}{\Delta_i}>0$, and the function vanishes on the line
\[
\tau=\ell_i(\xi)=\frac{\norm{b_{i+1}}^2-\norm{b_i}^2}{2v_i}-d_i\,\xi,\qquad d_i=\frac{\ip{A_1}{\Delta_i}}{v_i},
\]
which runs strictly between the two witnesses over the whole strip: $L_i<\ell_i<L_{i+1}$.
Consequently $\ell_i<L_{i+1}<\ell_{i+1}$ over both boundaries of the strip.
If $\gamma_i$ denotes the ordinate of $\ell_i$ over the middle of the strip, this means $\gamma_{i+1}-\gamma_i\pm(d_{i+1}-d_i)\,W/2>0$ for both signs, and therefore
\[
\sum_i\abs{d_{i+1}-d_i}\le\frac2W\sum_i(\gamma_{i+1}-\gamma_i)\le\frac2W\cdot3W=6 .
\]
The vector $\Delta_i/v_i$ has the inner products $d_i$ and $1$ with $A_1$ and $A_2$, which means that it is the image of $(d_i,1)$ under the transpose of $J$.
Hence its length is at least $1/5$, and $\norm{\Delta_{i+1}/v_{i+1}-\Delta_i/v_i}\le5\,\abs{d_{i+1}-d_i}$.
For vectors of length at least $1/5$, the map to the unit vector is Lipschitz with the constant $10$.
This gives the bound $10\cdot5\cdot6$.
\end{proof}

\stepname{Cutting the list into runs.}
We cut the list $b_1,\dots,b_j$ greedily.
A \emph{run} starts at some point $b_i$ and continues with $b_{i+1},b_{i+2},\dots$ as long as the unit vector of the next vector $\Delta_{i'}$ is at distance at most $10^{-3}$ from the unit vector of $\Delta_i$, the first vector of the run.
At the first index $i'$ that violates this, the run ends with $b_{i'}$, and the next run starts at $b_{i'+1}$.
Between the first vector of a run and the violating one, the sum of \cref{lem:turning} increases by more than $10^{-3}$, and these parts of the sum do not overlap for different runs.
Hence there are at most $3\cdot10^5+1$ runs.
The comparison of unit vectors is done with squared inner products, without square roots.

Let $\hat f$ be the unit vector of the first vector $\Delta_i$ of a run with at least two points.
Every vector $\Delta_{i'}$ of the run satisfies $\ip{\Delta_{i'}}{\hat f}\ge(1-10^{-6}/2)\norm{\Delta_{i'}}$, and this inequality is preserved under addition.
Hence, for any two points $b,b'$ of the run with $b$ before $b'$,
\begin{equation}\label{eq:run}
\Norm{\frac{\bar b'-\bar b}{\norm{\bar b'-\bar b}}-\hat f}\le10^{-3}.
\end{equation}
For every run of every window, we form the \emph{product} of the run with the whole set $S_2$ of the window.
A product in which one side has only one point is added to the list of pairs.
The products have total size $O(mk)$ and cover the same pairs as the windows.

\subsection{Step (4): separating the red points}

Fix a product of a run $b_1,\dots,b_j$ with $j\ge2$ and a set $X$ of at least two points of the other color; we continue to call the points of the run blue and those of $X$ red.
All these points have polygons.

\stepname{Coordinates.}
Let $f$ be the vector $\bar b_2-\bar b_1$, let $g=c_B-c_R$, and let $e=f\times g$; we divide each of the three vectors by the largest absolute value of its coordinates.
The three vectors are orthogonal, and their squared lengths lie in $[1,3]$.
We write a vector as $pe+qf+tg$ and call $(p,q,t)$ its coefficients.

\begin{lemma}\label{lem:coeff}
\begin{enumerate}[label=(\roman*),nosep,leftmargin=*]
\item If $b$ comes before $b'$ in the run, the coefficients $(p',q',t')$ of $b'-b$ satisfy $q'>0$ and $\abs{p'},\abs{t'}\le0.003\,q'$.
\item The coefficients $(p,q,t)$ of the difference of two points of $X$ satisfy $\abs t\le0.003\,(\abs p+\abs q)$.
\end{enumerate}
\end{lemma}

\begin{proof}
(i) Let $\lambda=\norm{\bar b'-\bar b}$.
By \eqref{eq:run}, the component of $\bar b'-\bar b$ along $f$ is positive and at least $(1-10^{-6})\lambda$, and its component along $e$ has absolute value at most $10^{-3}\lambda$.
By \cref{lem:coplanar}(ii), the component of $b'-b$ along $g$ has absolute value at most $10^{-3}\lambda$.
Since the lengths of $e$, $f$, $g$ lie in $[1,\sqrt3]$, we get $q'\norm f\ge(1-10^{-6})\lambda$ and $\abs{p'},\abs{t'}\le10^{-3}\lambda\le0.003\,q'$.

(ii) The projection of the difference to $\Pi$ has length at most $\sqrt3\,(\abs p+\abs q)$, and \cref{lem:coplanar}(ii) gives $\abs t\,\norm g\le10^{-3}\sqrt3\,(\abs p+\abs q)$.
\end{proof}

\stepname{An order on the red points.}
For two different points $x,x'\in X$ we write $x\prec x'$ if the coefficients $(p,q,t)$ of $x'-x$ satisfy $q\ge0.02\,\abs p$.
Equivalently, neither of the two numbers $q_x+0.02\,p_x$ and $q_x-0.02\,p_x$, formed with the coefficients of the point $x$ itself, decreases from $x$ to $x'$.
The two numbers cannot both stay equal, because different points with polygons have different projections (\cref{lem:coplanar}).
Hence $x\prec x'$ implies $q>0$ and $\abs p\le50\,q$.

\begin{lemma}\label{lem:monotone}
Let $x\prec x'$.
Then $\norm{x'-b_i}^2-\norm{x-b_i}^2$ is strictly decreasing in $i$.
\end{lemma}

\begin{proof}
For $i<i'$, the difference of the values at $i'$ and at $i$ is $-2\ip{x'-x}{b_{i'}-b_i}$.
With the coefficients $(p,q,t)$ of $x'-x$ and $(p',q',t')$ of $b_{i'}-b_i$, \cref{lem:coeff} gives
\[
\ip{x'-x}{b_{i'}-b_i}\ge qq'-3\,\abs{pp'}-3\,\abs{tt'}\ge qq'\bigl(1-3\cdot50\cdot0.003-3\cdot0.003^2\cdot51\bigr)>0 .\qedhere
\]
\end{proof}

\stepname{The recursion.}
A subproblem consists of an interval $b_l,\dots,b_r$ of the run and a set $X'\subseteq X$; initially these are the whole run and $X$.
If one of the two sides has only one point, all pairs of the subproblem are added to the list of pairs.
Otherwise let $b_c$ be the median point of the interval.
\begin{enumerate}[label=(\arabic*),nosep,leftmargin=*]
\item We add the pairs $(x,b_c)$, $x\in X'$, to the list of pairs.
\item A point $x\in X'$ is \emph{ruled out on the left} if there is a point $u\in X'$ with $u\prec x$ and $\norm{u-b_c}\le\norm{x-b_c}$, and it is \emph{ruled out on the right} if there is a point $u\in X'$ with $x\prec u$ and $\norm{u-b_c}\le\norm{x-b_c}$.
\item The points that are ruled out on the right and not on the left form the set of the subproblem with the interval $b_l,\dots,b_{c-1}$, and the points that are ruled out on the left and not on the right form the set of the subproblem with the interval $b_{c+1},\dots,b_r$. Points that are ruled out on both sides are dropped, and so is a subproblem with an empty interval or an empty set.
\item The points that are ruled out on neither side form a set $X^*$. The product of $X^*$ with the whole interval $b_l,\dots,b_r$ is an \emph{output product}; its points are not passed on. If $X^*$ is empty, there is no output product.
\end{enumerate}

\begin{lemma}\label{lem:separate}
\begin{enumerate}[label=(\roman*),nosep,leftmargin=*]
\item Every closest red--blue pair of $(R,B)$ that belongs to the product of the run and $X$ is added to the list of pairs or belongs to an output product.
\item No two points of the set $X^*$ of an output product are comparable with respect to $\prec$.
\item The output products of the recursion and the listed pairs have total size $O\bigl((j+|X|)\,k\bigr)$, and they are computed in $O\bigl((j+|X|)\,k^2\bigr)$ time.
\end{enumerate}
\end{lemma}

\begin{proof}
(i) Let $(x,b_i)$ be a closest pair, and consider a subproblem that contains it, with the median $b_c\ne b_i$.
If $x$ is ruled out on the left by a point $u\prec x$, then by \cref{lem:monotone} the number $\norm{x-b_{i'}}^2-\norm{u-b_{i'}}^2$ is positive for all $i'<c$, because it is nonnegative for $i'=c$.
Since $(x,b_i)$ is a closest pair, this shows $i>c$.
In the same way, if $x$ is ruled out on the right, then $i<c$.
Hence $x$ is not ruled out on the side of $b_i$, and the pair belongs to the output product of the subproblem or to the subproblem on the side of $b_i$.
If $b_c=b_i$, the pair is listed in step~(1), and in a subproblem in which one side has only one point all pairs are listed.

(ii) If $u\prec x$ for two points of $X'$, then $x$ is ruled out on the left or $u$ is ruled out on the right, depending on which of the two is closer to $b_c$.

(iii) On every level of the recursion, the intervals are disjoint and every point of $X$ belongs to at most one subproblem.
A subproblem contributes its size to the list of pairs and to the output product, and there are $O(k)$ levels.
For step~(2) we sort $X'$ lexicographically by the two numbers $q_x\pm0.02\,p_x$ and sweep in this order, maintaining for every rank of the second number the smallest distance to $b_c$ among the points seen so far in a balanced tree; a query for the smallest distance among the points with a rank at most the current one decides whether the current point is ruled out on the left.
The same sweep with both numbers negated decides whether it is ruled out on the right.
This takes $O(k)$ time per point.
\end{proof}

\subsection{The output products are crossed chains}

\begin{lemma}\label{lem:output}
Consider an output product with a set $X^*$ of at least two red points and an interval of at least two blue points of the run.
Order the points of $X^*$ by their coefficients $p_x$ and the blue points as in the run.
Together with the two cubes of $(R,B)$, they form crossed chains.
\end{lemma}

\begin{proof}
We verify \cref{def:chains} with the unit vectors $\hat e$ and $\hat f$ of $e$ and $f$ and with $\hat g$, where $\hat e$ belongs to the chain $X^*$ and $\hat f$ to the chain of the run; the three vectors are orthonormal.
Thus $(e_1,e_2,e_3)=(\hat e,\hat f,\hat g)$ if the points of the run are blue, as we assumed, and $(e_1,e_2,e_3)=(\hat f,\hat e,\hat g)$ if they are red; \cref{def:chains} does not prescribe an orientation of the three vectors, and $\hat g$ points from the red cube to the blue cube in both cases.
The cubes have side length $s$, and their centers are at distance $D>16s$.

By \cref{lem:separate}(ii), the coefficients $(p,q,t)$ of the difference of two points of $X^*$ satisfy $\abs q<0.02\,\abs p$, so that $p\ne0$; we order $X^*$ such that $p>0$ for forward chords.
By \cref{lem:coeff}(ii), $\abs t\le0.003\cdot1.02\,p$.
The part of the chord that is orthogonal to $e$ has length at most $\sqrt3\,(q^2+t^2)^{1/2}<0.04\,p$, and its part along $e$ has length at least $p$.
A vector with a positive component along a unit vector and with a ratio $\kappa$ between the orthogonal part and this component has a unit vector at distance at most $\kappa$ from it.
Hence the unit vector of the chord is at distance less than $0.04$ from $\hat e$.
For a forward chord of the run, \cref{lem:coeff}(i) gives the ratio $\sqrt6\cdot0.003<0.04$ in the same way, with $\hat f$ in place of $\hat e$.
Finally, for a red point $x$ and a blue point $y$ of $(R,B)$, the vector $y-x$ differs from $c_B-c_R$ by at most $\sqrt3s$, so that its unit vector is at distance at most $2\sqrt3s/D<0.11$ from $\hat g$.
\end{proof}

\begin{proof}[Proof of \cref{lem:cover}]
The list of pairs consists of the pairs of \cref{lem:windows} and of the pairs that are listed in Steps~(3) and~(4); the crossed chains are the output products of \cref{lem:output}, and output products with a single point on one side are added to the list of pairs.
Property (i) holds by \cref{lem:overlap}, \cref{lem:windows} and \cref{lem:separate}(i).
The windows have total size $O(mk)$, every window yields $O(1)$ runs, and by \cref{lem:separate}(iii) the output has total size $O(mk^2)$ and is computed in $O(mk^3)$ time; the polygons and the windows take $O(mk^2)$ expected time.
This is property (ii) and the time bound.
\end{proof}

\section{Proof of the Reduction to Separated Pairs}\label{app:separated}

This appendix proves \cref{lem:wspd}.
Let $P$ be a set of $n\ge2$ distinct points.
Recall that an EMST of $P$ is a minimum spanning tree of the complete graph on $P$ with the Euclidean edge lengths.
All comparisons of distances are made with squared distances.

\stepname{Overview.}
The proof has three steps.
Step~(1) builds a tree that cuts $P$ recursively into two parts.
Step~(2) reads off from this tree a linear number of pairs of subsets of $P$ that are far apart, such that any two points of $P$ are separated by exactly one of these pairs.
The total size of these pairs can be far from linear.
Step~(3) therefore removes a point from certain pairs in which it cannot be an endpoint of an edge of an EMST, and it shows that every point remains in a constant number of pairs.

\subsection{Step (1): the split tree}

The \emph{box} of a nonempty finite set of points is the smallest axis-parallel box that contains it.
The \emph{split tree} of $P$ is the following binary tree, a variant of the tree of \citet{callahankosaraju1995}.
Every node $u$ stands for a nonempty set $P_u\subseteq P$; we write $c_u$ for the center of the box of $P_u$ and $s_u$ for the length of a longest side of this box.
The root stands for $P$, and a node $u$ with $\lvert P_u\rvert=1$ is a leaf.
For every other node $u$ we have $s_u>0$.
We choose a longest side of the box of $P_u$ and cut $P_u$ by the plane that is orthogonal to this side and passes through its midpoint; points on the plane belong to the lower part.
The two parts are the sets of the two children of $u$.
Both parts are nonempty, because the lowest and the highest point of $P_u$ in the direction of the chosen side lie in different parts.
The tree has $n$ leaves and $n-1$ other nodes.

We use two simple properties.
Every point of $P_u$ has distance at most $\frac{\sqrt3}{2}s_u$ from $c_u$.
If $u$ is an ancestor of $v$, then the box of $P_v$ is contained in the box of $P_u$, so that $s_v\le s_u$.

\stepname{Construction in $O(n\log n)$ time.}
The height of the split tree can be linear in $n$, so that we cannot afford to scan the set of every node.
We proceed as follows; compare \citet{callahankosaraju1995}.
We sort $P$ once by each of the three coordinates.
A subproblem is a set $P_u$ of $n'\ge2$ points, given by three lists that contain these points in the three sorted orders.
We copy the three lists into doubly linked lists, in which every point has pointers to its three occurrences, and we cut the set as follows.
We read the list of the chosen coordinate from both ends in turns, and each of the two scans stops at the first point that belongs to the other part.
The scan that stops first has read the smaller part, and if this part has $k$ points, then $O(k)$ points have been read.
We delete the points of the smaller part from the three linked lists and give them a common batch number.
The remaining points form the set of the other child; its box is read off from the ends of the three linked lists.
As long as more than $n'/2$ points remain, we cut the remaining points in the same way, and the points that remain at the end form the last batch.
Since the batches are disjoint, all this takes $O(n')$ time.
One pass over the three sorted lists of the subproblem distributes them to the batches, which also yields the boxes of the batches, and every batch with at least two points becomes a new subproblem.
Every batch is the set of a node of the split tree and has at most $n'/2$ points, because a smaller part contains at most half of the points of the set that is cut.
Hence the total time is $O(n\log n)$.

\subsection{Step (2): basic pairs}

The following lemma is the tool for counting nodes.

\begin{lemma}[packing]\label{lem:packing}
Let $h>0$, and let $N$ be a set of nodes of the split tree, none of which is the root or an ancestor of another node of $N$, such that $s_w\ge h$ for the parent $w$ of every node of $N$.
Then every axis-parallel cube of side length less than $h/2$ contains points of $P_v$ for at most eight nodes $v\in N$.
\end{lemma}

\begin{proof}
Let $Q$ be such a cube, and let $N'$ be the set of all $v\in N$ for which $P_v$ contains a point of $Q$.
The paths from the root to the nodes of $N'$ form a tree, and the nodes of $N'$ are its leaves.
Let $w$ be a node of this tree that has two children in it.
Then both parts of $P_w$ contain a point of $Q$, so that the plane that cuts $P_w$ meets $Q$.
Moreover, $w$ is the parent of a node of $N'$ or an ancestor of this parent, so that $s_w\ge h$.

Suppose that $w$ and one of its descendants $w'$ are two such nodes whose planes are orthogonal to the same coordinate axis.
The box of $P_{w'}$ lies on one side of the plane that cuts $P_w$, and its side in the direction of this axis has length $s_{w'}\ge h$.
The plane that cuts $P_{w'}$ passes through the midpoint of this side, so that the two planes are at distance at least $h/2$.
This is impossible, because both planes meet $Q$.
Hence every path from the root contains at most three nodes with two children in the tree, one for each axis, and the tree has at most eight leaves.
\end{proof}

\stepname{The recursion.}
For two nodes $u$ and $v$ we write $D(u,v)=\norm{c_u-c_v}$ and $s(u,v)=\max\{s_u,s_v\}$.
We run the following procedure for the two children of every node that is not a leaf.

\begin{quote}
\textsc{Pairs}$(u,v)$: If $D(u,v)>10^4\,s(u,v)$, output $(u,v)$ as a \emph{basic pair}.
Otherwise let $u$ be the node with $s_u=s(u,v)$, where ties are broken by a fixed rule, let $u'$ and $u''$ be its children, and run \textsc{Pairs}$(u',v)$ and \textsc{Pairs}$(u'',v)$.
\end{quote}

The sets $P_u$ and $P_v$ of a pair that the procedure treats are disjoint.
If $s(u,v)=0$, then $u$ and $v$ are leaves with different points, and $(u,v)$ is a basic pair.
Hence a node that is replaced by its children is not a leaf.

Let $p$ and $q$ be two different points of $P$.
The two children of their lowest common ancestor form the first pair $(u,v)$ that the procedure treats with $p\in P_u$ and $q\in P_v$, or with the roles of $p$ and $q$ exchanged.
Whenever a node of such a pair is replaced by its children, exactly one of the two new pairs has this property.
Hence the pairs with this property form a single sequence, which ends with a basic pair.
We say that this basic pair \emph{separates} $p$ and $q$; it is the only basic pair $(u,v)$ such that one of $p,q$ lies in $P_u$ and the other in $P_v$.

\begin{lemma}\label{lem:basic}
\begin{enumerate}[label=(\roman*),nosep,leftmargin=*]
\item For every pair $(u,v)$ that the procedure treats, the parent $w$ of $u$ and the parent $w'$ of $v$ satisfy $s_w\ge s(u,v)$ and $s_{w'}\ge s(u,v)$.
\item The procedure treats $O(n)$ pairs.
\item For every $p\in P$ and every $t>0$, there are $O(1)$ basic pairs $(u,v)$ with $p\in P_u\cup P_v$ and $t\le D(u,v)<2t$.
\end{enumerate}
\end{lemma}

\begin{proof}
(i) For two children of the same node this holds because the box of the parent contains the boxes of both children.
Suppose that it holds for $(u,v)$ and that $u$ is replaced by its child $u'$.
The parent of $u'$ is $u$, and $s_u=s(u,v)\ge s(u',v)$.
The parent of $v$ has a longest side of length at least $s(u,v)\ge s(u',v)$.

(ii) Fix a node $u$, and let $V$ be the set of all nodes $v$ such that the procedure treats $(u,v)$ and replaces $u$.
We claim that the sets $P_v$, $v\in V$, are pairwise disjoint; in particular, no node of $V$ is then an ancestor of another.
Suppose that $q\in P_v\cap P_{v'}$ for two different nodes $v,v'\in V$, and let $p\in P_u$.
Both pairs $(u,v)$ and $(u,v')$ belong to the sequence of pairs for $p$ and $q$.
Each of them replaces $u$ by one of its children, so that neither of them can come after the other, a contradiction.

Let $v\in V$.
Then $s_v\le s_u$ and $D(u,v)\le10^4s_u$, so that all points of $P_v$ lie in the ball of radius $(10^4+1)s_u$ around $c_u$.
By (i), the parent of $v$ has a longest side of length at least $s_u$.
We cover the ball by a constant number of axis-parallel cubes of side length $s_u/4$.
By \cref{lem:packing} with $h=s_u$, each of these cubes contains points of at most eight of the sets $P_v$, and so $\lvert V\rvert=O(1)$.
Hence every node is replaced $O(1)$ times.
Since the procedure is started $n-1$ times and every replacement causes two further calls, the number of calls is $O(n)$.

(iii) The procedure treats the two nodes of a pair alike, so that it suffices to count the basic pairs with $p\in P_u$.
Let $h=t/(10^4+2)$, and let $(u,v)$ be a basic pair with $p\in P_u$ and $t\le D(u,v)<2t$.
We first show that the parent of $v$ has a longest side of length at least $h$.
If $u$ and $v$ are children of the same node $w$, then the box of $P_w$ contains $c_u$ and $c_v$, so that $\sqrt3s_w\ge D(u,v)\ge t$.
Otherwise the pair $(u,v)$ arose when a node $w$ was replaced by one of its children, in a pair in which the centers were at distance at most $10^4s_w$.
The center of the child has distance at most $\frac{\sqrt3}{2}s_w$ from $c_w$, so that $t\le D(u,v)\le(10^4+1)s_w$.
By (i), applied to the pair that contained $w$, and since $w$ is the parent of its child, the parents of $u$ and of $v$ have longest sides of length at least $s_w\ge h$.

Let $V_p$ be the set of the nodes $v$ of all these basic pairs.
The sets $P_v$, $v\in V_p$, are pairwise disjoint, and different basic pairs have different nodes $v$, because only one basic pair separates $p$ from a given point $q$.
For $q\in P_v$ we have $\norm{q-p}\le D(u,v)+\sqrt3s(u,v)<3t$.
We cover the ball of radius $3t$ around $p$ by a constant number of axis-parallel cubes of side length $h/4$.
By \cref{lem:packing}, each of them contains points of at most eight of the sets $P_v$.
Hence $\lvert V_p\rvert=O(1)$.
\end{proof}

By \cref{lem:basic}(ii), the basic pairs are computed in $O(n)$ time from the split tree.

\subsection{Step (3): removing points}

Let $(u,v)$ be a basic pair, and write $D=D(u,v)$ and $s=s(u,v)$, so that $D>10^4s$.
For $p\in P_u$ and $q\in P_v$, the vector $q-p$ differs from $c_v-c_u$ by a vector of norm at most $\sqrt3s<\sqrt3D/10^4$.
Hence
\begin{equation}\label{eq:basiclength}
\tfrac78D<\norm{q-p}<\tfrac98D
\qquad\text{and}\qquad
\Norm{\frac{q-p}{\norm{q-p}}-\frac{c_v-c_u}{D}}<\frac{2\sqrt3}{10^4}.
\end{equation}
The second inequality holds because $\norm{a/\norm{a}-b/\norm{b}}\le2\norm{a-b}/\norm{b}$ for all nonzero vectors $a$ and $b$.

\stepname{Direction classes.}
We divide each of the six faces of the cube $[-1,1]^3$ into $8\times8$ squares of side length $\frac14$, which gives $384$ squares.
For a nonzero vector $a=(a_1,a_2,a_3)$, the vector $a'=a/\max_i\lvert a_i\rvert$ is a point on the boundary of the cube, and the \emph{direction class} of $a$ is a square that contains $a'$; ties are broken by a fixed rule.
If $a$ and $b$ have the same direction class, then
\begin{equation}\label{eq:sameclass}
\Norm{\frac{a}{\norm a}-\frac{b}{\norm b}}\le\frac{\sqrt2}{4}.
\end{equation}
Indeed, $\norm{a'-b'}\le\sqrt2/4$ and $\norm{a'},\norm{b'}\ge1$, and
\[
\norm{a'-b'}^2=\bigl(\norm{a'}-\norm{b'}\bigr)^2+\norm{a'}\,\norm{b'}\,\Norm{\frac{a'}{\norm{a'}}-\frac{b'}{\norm{b'}}}^2 .
\]

\stepname{The rule.}
Every basic pair $(u,v)$ is considered in both directions; the direction class \emph{from $u$ to $v$} is the direction class of $c_v-c_u$.
Fix a point $p$ and a direction class, and consider all basic pairs $(u,v)$ with $p\in P_u$ whose direction class from $u$ to $v$ is the fixed one.
Let $D_{\min}$ be the smallest value of $D(u,v)$ among these pairs.
We \emph{remove} $p$ from those of these pairs with $D(u,v)\ge2D_{\min}$, and we \emph{keep} $p$ in the others.

\begin{lemma}\label{lem:removed}
If $p\in P_u$ is removed from a basic pair $(u,v)$, then for every $q\in P_v$ the edge $pq$ belongs to no EMST of $P$.
\end{lemma}

\begin{proof}
Let $(u',v')$ be a basic pair with $p\in P_{u'}$ and $D(u',v')=D_{\min}$ whose direction class from $u'$ to $v'$ is the direction class from $u$ to $v$, and let $z\in P_{v'}$.
Since $D(u,v)\ge2D_{\min}$, the first part of \eqref{eq:basiclength} gives
\[
\norm{z-p}<\tfrac98D_{\min}\le\tfrac9{16}D(u,v)<\tfrac78D(u,v)<\norm{q-p}.
\]
By \eqref{eq:sameclass} and the second part of \eqref{eq:basiclength}, the unit vectors in the directions of $z-p$ and $q-p$ are at distance less than $\sqrt2/4+4\sqrt3/10^4<1$, so that $\ip{z-p}{q-p}>\frac12\norm{z-p}\,\norm{q-p}$.
Therefore
\[
\norm{z-q}^2<\norm{z-p}^2+\norm{q-p}^2-\norm{z-p}\,\norm{q-p}<\norm{q-p}^2 .
\]
Thus $pq$ is longer than both $pz$ and $zq$.
If a spanning tree contains $pq$, we delete $pq$ from it; the point $z$ then lies in one of the two components, and one of the edges $pz$ and $zq$ joins the two components.
This gives a shorter spanning tree.
\end{proof}

\begin{lemma}\label{lem:kept}
Every point of $P$ is kept in $O(1)$ basic pairs.
\end{lemma}

\begin{proof}
For a point $p$ and a direction class, all basic pairs in which $p$ is kept satisfy $D_{\min}\le D(u,v)<2D_{\min}$.
By \cref{lem:basic}(iii) with $t=D_{\min}$, there are $O(1)$ of them, and there are $384$ direction classes.
\end{proof}

\stepname{Implementation.}
We attach every basic pair, in each of its two directions, to its first node.
Then we traverse the split tree from the root.
Every node receives, for each direction class, the following data about the pairs of this class that are attached to the nodes on the path from the root to this node: the smallest value $D_{\min}$ among them, and the list of those of them with $D(u,v)<2D_{\min}$.
A node computes its data from the data of its parent, which are not changed: it copies the lists, adds the pairs that are attached to the node itself, updates $D_{\min}$, and deletes the pairs that violate the condition.
A pair that is deleted at a node is not needed below this node, because $D_{\min}$ does not increase along a path from the root.
After the update, all pairs of a list contain every point of the node, and their values $D(u,v)$ differ by a factor less than two, so that the list has $O(1)$ entries by \cref{lem:basic}(iii).
Hence a node is processed in time proportional to one plus the number of the pairs that are attached to it, and the traversal takes $O(n)$ time.
At a leaf with the point $p$, the lists contain exactly the pairs in which $p$ is kept.

\subsection{Proof of Lemma~\ref{lem:wspd}}

For every basic pair $(u,v)$, let $R$ be the set of the points of $P_u$ that are kept in it, and let $B$ be the set of the points of $P_v$ that are kept in it.
The family of \cref{lem:wspd} consists of the pairs $(R,B)$ with $R\ne\emptyset$ and $B\ne\emptyset$.
By the three steps above, it is computed in $O(n\log n)$ time.

\stepname{Property (i).}
If $s(u,v)=0$, then $u$ and $v$ are leaves, and $\lvert R\rvert=\lvert B\rvert=1$.
Otherwise the cubes of side length $s(u,v)$ with the centers $c_u$ and $c_v$ contain $P_u$ and $P_v$, and their centers are at distance greater than $10^4s(u,v)$.
With these cubes, $(R,B)$ is a separated pair.

\stepname{Property (ii).}
This is \cref{lem:kept}.

\stepname{Property (iii).}
For every pair $(R_i,B_i)$ of the family let $e_i$ be a closest red--blue pair of it; we call the edges $e_i$ \emph{candidates}.
Let $\mathcal T$ be an EMST of $P$ that contains as many candidates as possible, and suppose that an edge $pq$ of $\mathcal T$ is not a candidate.
Let $(u,v)$ be the basic pair that separates $p$ and $q$, with $p\in P_u$ and $q\in P_v$.
By \cref{lem:removed}, $p$ and $q$ are kept in this pair, so that $(p,q)\in R_i\times B_i$ for the corresponding pair of the family.

Deleting $pq$ from $\mathcal T$ leaves two components, one with $p$ and one with $q$.
Every point $p'\in P_u$ lies in the component of $p$: otherwise the edge $pp'$ would join the two components, and it is shorter than $pq$, because $\norm{p-p'}\le\sqrt3s(u,v)<\norm{p-q}$ by \eqref{eq:basiclength}.
In the same way every point of $P_v$ lies in the component of $q$.
Hence the candidate $e_i$ joins the two components.
It is not longer than $pq$, because it is a closest red--blue pair of $(R_i,B_i)$, and it does not belong to $\mathcal T$, because $pq$ is the only edge of $\mathcal T$ between the two components.
Replacing $pq$ by $e_i$ gives an EMST of $P$ with more candidates, a contradiction.
Hence all edges of $\mathcal T$ are candidates.
This completes the proof of \cref{lem:wspd}.

\section{Assembly, the Worst-Case Bound, and the Corollaries}\label{app:assembly}

This appendix supplies four details: the treatment of coinciding points in the proof of \cref{thm:alg}, the proof of \cref{rem:worst}, the proof of \cref{cor:clustering}, and the proof of \cref{cor:count}.

\subsection{Coinciding points}

Let the input be a sequence of $n$ points, some of which may coincide.
The algorithm sorts the points lexicographically by their coordinates and chooses one \emph{representative} for every position.
Let $\mathcal T$ be an EMST of the representatives.
We add, for every other point, an edge of length zero to the representative of its position.
The result is a spanning tree of the $n$ input points, and it is a minimum spanning tree: if we contract the points of every position in an arbitrary spanning tree of the input, the graph stays connected, and it contains a spanning tree of the representatives whose length is at most that of the original tree and at least that of $\mathcal T$.
If all points coincide, the tree consists of edges of length zero only.

\subsection{Proof of Remark~\ref{rem:worst}}

Let $\mathcal B$ be the algorithm of \cref{thm:alg}, and let $X$ be its running time on a fixed input, which is a random variable.
The modified algorithm runs $\mathcal B$ with a step counter and lets it write its output into a buffer.
If $\mathcal B$ stops within $n^2$ steps, the modified algorithm returns the content of the buffer.
Otherwise it stops $\mathcal B$ after $n^2$ steps, discards the buffer, and computes an EMST by Prim's algorithm in the version that maintains, for every point outside the current tree, a nearest point of the tree; this version takes $O(n^2)$ time and uses no random bits.

The step counter increases the running time by a constant factor.
Hence there are constants $c$ and $c'$ such that the modified algorithm takes at most $cX$ steps if $X\le n^2$, and at most $cn^2+c'n^2\le(c+c')X$ steps otherwise.
Its running time is therefore at most $(c+c')n^2$ for every outcome of the random bits, and its expected running time is at most $(c+c')$ times the expected value of $X$.

\subsection{Proof of Corollary~\ref{cor:clustering}}

Let $P$ be the given sequence of $n$ points, and let $\mathcal T$ be an EMST of $P$, computed by the algorithm of \cref{thm:main}.
Points may coincide; points that coincide are different points of $P$.
All four parts use the following standard property of minimum spanning trees.
\begin{equation}\label{eq:pathproperty}
\text{For all $p,q\in P$, every edge on the path between $p$ and $q$ in $\mathcal T$ has length at most $\norm{p-q}$.}
\end{equation}
Otherwise, replacing such an edge by the edge $pq$ would give a shorter spanning tree.

\stepname{Part (a).}
Let $(x,y)$ be a closest red--blue pair.
The path between $x$ and $y$ in $\mathcal T$ starts at a red point and ends at a blue point, so that it contains an edge that joins a red point $x'$ and a blue point $y'$.
By \eqref{eq:pathproperty}, $\norm{x'-y'}\le\norm{x-y}$, so that $(x',y')$ is a closest red--blue pair as well.
Hence the shortest edge of $\mathcal T$ that joins a red point and a blue point is a closest red--blue pair, and it is found by inspecting the $n-1$ edges of $\mathcal T$.

\stepname{Part (b).}
We compare the squared distance of the pair of part (a) with $\varepsilon^2$; this answers both forms of the question.

\stepname{Part (c).}
Single-linkage clustering starts with $n$ clusters, each of which consists of one point, and repeatedly merges two clusters whose distance is smallest; the distance of two clusters is the smallest distance between a point of one and a point of the other.
The dendrogram is the binary tree of these merges, in which every merge is labeled with the distance of the two clusters; our algorithm outputs the squared distances, which requires no square roots.
If several pairs of clusters have the smallest distance, any of them may be merged.

Let $e_1,\dots,e_{n-1}$ be the edges of $\mathcal T$, sorted by length.
We claim that one obtains a dendrogram by merging, for $j=1,\dots,n-1$ in this order, the two clusters that contain the endpoints of $e_j$.
After the first $j-1$ merges, the clusters are the components of the forest with the edges $e_1,\dots,e_{j-1}$, and the endpoints of $e_j$ lie in different clusters.
Let $p$ and $q$ be points of two different clusters.
The path between $p$ and $q$ in $\mathcal T$ contains an edge $e_i$ with $i\ge j$, and $\norm{p-q}$ is at least the length of $e_i$ by \eqref{eq:pathproperty}, which is at least the length of $e_j$.
Hence the two clusters that are joined by $e_j$ have the smallest distance.
Sorting the edges takes $O(n\log n)$ time, and so do the merges if every cluster is stored as a list and the shorter list is appended to the longer one.

\stepname{Part (d).}
We use the definition of DBSCAN \citep{ester1996} in the form of \citet{gantao2015}.
A point $p\in P$ is a \emph{core point} if at least $\minpts$ points of $P$, including $p$ itself, lie within distance $\varepsilon$ of $p$.
Consider the graph on the core points in which two core points are adjacent if their distance is at most $\varepsilon$.
Every connected component of this graph defines a \emph{cluster}, which consists of the core points of the component and of all other points of $P$ that lie within distance $\varepsilon$ of one of them.
A point that is not a core point can belong to several clusters or to none.
The task is to compute the clusters.

Let $k=\minpts$, which is a constant.
If $n<k$, there are no core points and no clusters.
If $k=1$, all points are core points, and only the second of the following three steps is needed.
Assume now that $n\ge k\ge2$.
We first compute, for every point $p$, a list of $k-1$ nearest points among the other points of $P$.
If the points are pairwise distinct, this takes $O(n\log n)$ time for constant $k$ \citep{callahankosaraju1995}.
In general we sort the points and apply this algorithm to the set $P'$ of the distinct positions, which gives for every position its $\min\{k-1,|P'|-1\}$ nearest other positions.
The list of $p$ then consists of the first $k-1$ points of the following sequence: the other points at the position of $p$, the points at the nearest other position, the points at the second nearest one, and so on.
Every position holds at least one point and $n\ge k$, so that this sequence has at least $k-1$ points.
The point $p$ is a core point if and only if the farthest point of its list lies within distance $\varepsilon$ of $p$.

Next we compute an EMST $\mathcal T_c$ of the core points and delete its edges that are longer than $\varepsilon$.
The components of the remaining forest are the components of the graph on the core points: every edge of the forest is an edge of this graph, and if two core points are at distance at most $\varepsilon$, then by \eqref{eq:pathproperty} for $\mathcal T_c$ all edges on the path between them in $\mathcal T_c$ have length at most $\varepsilon$.

Finally, let $p$ be a point that is not a core point.
Fewer than $k-1$ other points lie within distance $\varepsilon$ of $p$, so that all of them belong to the list of $p$.
We inspect the list and add $p$ to the cluster of every core point in the list that lies within distance $\varepsilon$ of $p$.
The running time is dominated by the computation of $\mathcal T_c$.

\subsection{Proof of Corollary~\ref{cor:count}}

The proof has three steps: crossed chains, separated pairs, and arbitrary point sets.

\stepname{Crossed chains.}
Consider crossed chains of size $m$ whose cubes have side length $s$, and let $r$ be the smallest distance between a red and a blue point.
We claim that
\begin{equation}\label{eq:countchains}
\text{at most $9\bfun(m)+2m$ pairs $(x,y)\in R\times B$ satisfy $\norm{x-y}=r$.}
\end{equation}
The threshold $T=r^2$ is admissible: no red--blue pair has a squared distance less than $T$ by the choice of $r$, and $T>196s^2$ because all red--blue distances exceed $14s$ (\cref{sec:prelim}).
For $a\in\{0,1,2\}$ and a chain $z_1,\dots,z_\ell$, let $\mathcal P_a$ be the partition of the chain into intervals in which $z_i$ and $z_j$ lie in the same interval if and only if $\lfloor(i+a)/3\rfloor=\lfloor(j+a)/3\rfloor$.
If $2\le i\le\ell-1$ and $i+a\equiv1\pmod 3$, then the interval of $z_i$ in $\mathcal P_a$ is $\{z_{i-1},z_i,z_{i+1}\}$; we call $z_i$ a \emph{middle point} of $\mathcal P_a$.
The radius of a middle point is positive, because it is the distance to one of the two other points of its interval and the points of a chain are distinct.

Let $x_1,\dots,x_p$ be the red chain and $y_1,\dots,y_q$ the blue chain.
For $a,b\in\{0,1,2\}$, we partition the red chain by $\mathcal P_a$ and the blue chain by $\mathcal P_b$, and we let $M_{a,b}$ be the set of all pairs $(x,y)$ with $\norm{x-y}=r$ in which $x$ is a middle point of $\mathcal P_a$ and $y$ is a middle point of $\mathcal P_b$.
Such a pair is nearly tight with respect to these partitions and the threshold $T$: its tolerance is positive, and $\norm{x-y}^2-T=0$.
Every cell contains at most one pair of $M_{a,b}$, namely the pair of the middle points of its two intervals.
Hence $M_{a,b}$ is a marking, and $|M_{a,b}|\le\bfun(m)$.
For $2\le i\le p-1$ there is exactly one $a\in\{0,1,2\}$ with $i+a\equiv1\pmod3$, and likewise for the blue chain.
Thus every pair $(x_i,y_j)$ at distance $r$ with $2\le i\le p-1$ and $2\le j\le q-1$ belongs to one of the nine sets $M_{a,b}$.
Every other pair at distance $r$ contains one of the points $x_1$, $x_p$, $y_1$ and $y_q$, and there are at most $2q+2p=2m$ such pairs.
This proves \eqref{eq:countchains}.

\stepname{Separated pairs.}
Let $(R,B)$ be a separated pair of size $m$.
By \cref{lem:cover}, there are $O(m\log^2m)$ pairs in $R\times B$ and crossed chains $(R_i,B_i)$ with $R_i\subseteq R$, $B_i\subseteq B$ and $\sum_im_i=O(m\log^2m)$, where $m_i=|R_i|+|B_i|$, such that every closest red--blue pair of $(R,B)$ is one of these pairs or belongs to $R_i\times B_i$ for some $i$.
In the second case it is a closest red--blue pair of the crossed chains $(R_i,B_i)$, since no pair in $R_i\times B_i$ is closer.
By \eqref{eq:countchains} and by \cref{thm:count}, the number of closest red--blue pairs of $(R,B)$ is therefore at most
\[
O(m\log^2m)+\sum_i\bigl(9\bfun(m_i)+2m_i\bigr)
\ =\ O(m\log^2m)+O\bigl(\log^{18}m\bigr)\cdot\sum_im_i
\ =\ O(m\log^{20}m),
\]
where we used that $2\le m_i\le m$.

\stepname{Arbitrary point sets.}
Let $P$ and $r$ be as in \cref{cor:count}.
The distance $r$ is positive, because the points of $P$ are distinct.
Let $s=r/(10^4+2)$.
We consider the cubes $[k_1s,(k_1+1)s]\times[k_2s,(k_2+1)s]\times[k_3s,(k_3+1)s]$ with integers $k_1,k_2,k_3$, and we assign every point of $P$ to one of the cubes that contain it; the points of a cube are the points that are assigned to it.
Let $(x,y)$ be a pair of a red point $x$ and a blue point $y$ with $\norm{x-y}=r$, and let $Q$ and $Q'$ be the cubes of $x$ and $y$.
Every point of a cube is at distance at most $\sqrt3s/2$ from the center of the cube.
The distance between the centers of $Q$ and $Q'$ is therefore at least $r-\sqrt3s>10^4s$ and at most $r+\sqrt3s<(10^4+4)s$.
Hence the red points of $Q$ and the blue points of $Q'$ form, together with these two cubes, a separated pair, and $(x,y)$ is one of its closest red--blue pairs, because no red--blue pair of $P$ is closer than $r$.
We call $(Q,Q')$ a \emph{relevant} pair of cubes if $Q$ has a red point, $Q'$ has a blue point, and the distance between their centers is larger than $10^4s$ and less than $(10^4+4)s$.
Let $n_Q$ be the number of red points of $Q$ and $n'_{Q'}$ the number of blue points of $Q'$.
By the second step, the number of pairs of a red and a blue point at distance $r$ is at most
\[
\sum_{(Q,Q')\text{ relevant}}O\bigl((n_Q+n'_{Q'})\log^{20}n\bigr).
\]
A cube belongs to $O(1)$ relevant pairs as the first cube and to $O(1)$ relevant pairs as the second cube: the centers of the cubes form a grid of side length $s$, and only a bounded number of them lie at distance less than $(10^4+4)s$ from a given point.
The sum is therefore $O(\log^{20}n)\cdot O\bigl(\sum_Qn_Q+\sum_{Q'}n'_{Q'}\bigr)=O(n\log^{20}n)$, which proves \cref{cor:count}.

\section{Lower Envelopes of Planes}\label{app:envelopes}

This appendix proves \cref{prop:envelope} and two related statements that are used in \cref{app:cover}.
All of them are classical \citep{preparatahong1977,kirkpatrick1983,clarksonshor1989}.
We include the proofs for two reasons: our inputs are degenerate by nature, and we want to make sure that the algorithms use only arithmetic operations and comparisons of the input numbers.

\subsection{Statement}

Let $f_1,\dots,f_h$ be affine functions on $\RR^2$, given by their coefficients, and let $S$ be a closed axis-parallel square.
A point of $S$ at which several functions are smallest, or a function that occurs twice, would make the regions on which the single functions are smallest ill-defined.
We therefore work with perturbed functions.

\stepname{Perturbation.}
We replace $f_i(w_1,w_2)=a_iw_1+b_iw_2+c_i$ by
\[
\tilde f_i(w_1,w_2)=(a_i+\delta_{3i-2})\,w_1+(b_i+\delta_{3i-1})\,w_2+(c_i+\delta_{3i}),
\]
where $\delta_1,\delta_2,\dots,\delta_{3h}$ are positive numbers, each of which is much smaller than the preceding ones.
The algorithms never choose these numbers.
Whenever they need the sign of a polynomial expression in the coefficients of the perturbed functions, they expand it as a polynomial in the $\delta_l$ and take the sign that it has for all choices of the $\delta_l$ in which $\delta_1$ is sufficiently small and every $\delta_{l+1}$ is sufficiently small in comparison with $\delta_1,\dots,\delta_l$; this is the sign of the lexicographically first nonzero coefficient, in a suitable order of the monomials.
This is the simulation of simplicity of \citet{edelsbrunnermucke1990}.
Every expression that occurs involves a bounded number of functions and has bounded degree, so that its sign is found in constant time.
An algorithm evaluates finitely many signs, and hence there are actual numbers $\delta_l$, as small as we wish, for which all of them are correct.
When two families of functions are perturbed and their polygons are compared with each other, as in \cref{app:cover}, the perturbation numbers of the two families form one sequence, those of the first family first, and all signs are evaluated for this sequence.
We say that an object is computed \emph{symbolically} if it is represented by the functions that define it and all comparisons that involve it are evaluated in this way; a vertex, for instance, is represented by the three functions, or functions and sides of $S$, whose graphs meet in it.

\begin{proposition}[lower envelopes of planes, full version]\label{prop:envelope2}
Let $f_1,\dots,f_h$ and $S$ be as above, and let $\eta>0$.
For the perturbed functions $\tilde f_i$, with suitable sufficiently small numbers $\delta_l$, the following holds.
\begin{enumerate}[label=(\alph*),nosep,leftmargin=*]
\item $\abs{\tilde f_i-f_i}\le\eta$ on $S$ for all $i$.
\item For each $i$, let $C_i$ be the set of all $w\in S$ with $\tilde f_i(w)\le\tilde f_j(w)$ for all $j$. The sets $C_i$ that are not empty are convex polygons with interior points; their interiors are pairwise disjoint, their union is $S$, and they have $O(h)$ vertices in total. These polygons can be computed symbolically in $O(h\log(h+1))$ expected time.
\item Given $g$ points in the interior of $S$, one can find for each of them an index $i$ such that $f_i$, the original function, is smallest at this point, in $O\bigl((h+g)\log(h+g+1)\bigr)$ expected time.
\item Given pairwise disjoint closed convex polygons with interior points, explicitly or symbolically, with $N$ vertices in total, and given $g$ points, each of which is given explicitly or is a vertex of a polygon of a second family of this kind, one can find for each of the points the polygon that contains it, if there is one, in $O\bigl((N+g)\log(N+g+1)\bigr)$ expected time. A point on the boundary of a polygon, and in particular a point that coincides with one of its vertices, is contained in the polygon.
\end{enumerate}
\end{proposition}

\Cref{prop:envelope} is part (c), applied to the closure $S$ of the given open square; the algorithm does not depend on $\eta$.
In \cref{app:cover}, part (d) is applied to polygons that are obtained from the polygons of part (b) by an affine map and by clipping with a square; these operations keep the symbolic representation, with vertices that are defined by a bounded number of functions.

\subsection{Proof}

\stepname{General position.}
Let $H=1+\max_i\max_{w\in S}\abs{f_i(w)}$, and consider the convex polyhedron
\[
\mathcal P=\bigl\{(w,\zeta):\ w\in S,\ -H\le\zeta\le H,\ \zeta\le\tilde f_i(w)\text{ for all }i\bigr\}.
\]
Its bottom $\zeta=-H$ lies below all graphs, and its top $\zeta=H$ lies above them, so that the upper boundary of $\mathcal P$ is the graph of the minimum of the perturbed functions over $S$.
Each function $\tilde f_i$ has its own three perturbation numbers, which move the normal vector and the height of its graph independently.
Therefore the perturbed planes are in general position with respect to each other and to the six planes of the box: no four of all these planes have a common point, and the normal vectors of any three planes with a common point are linearly independent.
(Formally, each of these conditions is the nonvanishing of a determinant that is not identically zero as a polynomial in the $\delta_l$.)
Hence $\mathcal P$ and all polyhedra that are obtained from a subset of the functions are simple: every vertex lies on exactly three planes and has three edges.
By Euler's formula, a simple polyhedron with $j+6$ faces has $O(j+1)$ vertices and edges.
The faces of $\mathcal P$ on the graphs of the functions project to the sets $C_i$ of (b) that have interior points.
A set $C_i$ without interior points is empty: otherwise the graph of $\tilde f_i$ would meet the polyhedron of the other functions only in a vertex or along an edge, so that four of the planes would have a common point or three planes with a common point would have linearly dependent normal vectors.
Hence the sets $C_i$ have the stated properties; (a) holds if the $\delta_l$ are small enough.

\stepname{Randomized incremental construction.}
We construct $\mathcal P$ by adding the halfspaces $\zeta\le\tilde f_i(w)$ to the box in a uniformly random order, following \citet{clarksonshor1989}; the order is produced from fair random bits by rejection sampling, as in \cref{app:opt}, in $O(h\log(h+1))$ expected time.
The algorithm maintains the vertices, edges and faces of the current polyhedron and, for every vertex, the list of the halfspaces not yet added that do not contain it, its \emph{conflicts}; every halfspace has the list of its conflicts as well.
To add a halfspace, the algorithm removes the vertices in its conflict list, cuts the edges with exactly one removed endpoint, and joins the new vertices on every face that is cut, which is a convex polygon cut by a line.
The conflicts of a new vertex on an edge are found among the conflicts of the two endpoints of this edge, because a halfspace that contains both endpoints contains the edge.
The cost of a step is proportional to the number of removed vertices plus the sizes of the conflict lists of these vertices and of their neighbors.
We charge this cost to the edges that the step destroys, that is, to the edges with at least one removed endpoint: every removed vertex is an endpoint of three of them, and every list that is read belongs to an endpoint of one of them.
The analysis of \citet{clarksonshor1989} applies to the edges: an edge is defined by at most four of the halfspaces, namely the two whose boundaries contain it and one for each of its endpoints; a halfspace conflicts with an edge if it does not contain both endpoints; the expected number of edges after $j$ steps is $O(j+1)$; and every edge is destroyed at most once.
Hence the expected total cost is $O(h\log(h+1))$.
All tests are signs of determinants in the coefficients of at most four perturbed functions.

\stepname{Queries by a sweep.}
For (c) and (d) we sweep a vertical line over the plane from left to right.
The \emph{events} are the vertices of the polygons and the query points, sorted by their first coordinate.
The sweep maintains the edges that meet the vertical line, ordered by height, in a balanced search tree; at a vertex, the edges that end are deleted and the edges that begin are inserted, and since the polygons have disjoint interiors, the order of the other edges does not change.
An edge contains its two endpoints.
If a query point coincides with a vertex, the sweep first inserts the edges that begin at this vertex, then answers the query, and then deletes the edges that end there.
At a query point, the sweep finds the edge directly below it, which determines the answer as described below.
With $N$ edges and $g$ query points this takes $O((N+g)\log(N+g+1))$ time.

Ties are resolved symbolically, in the same way as above.
Events with the same first coordinate, and vertical edges, are separated by the shear $(w_1,w_2)\mapsto(w_1+\theta w_2,w_2)$ with a positive number $\theta$ that is much smaller than all $\delta_l$.
In (c), a query point is moved by $(\vartheta,\vartheta^2)$ with a positive number $\vartheta$ that is again much smaller, so that it lies on no edge; the polygon $C_i$ that is found then contains points arbitrarily close to the original query point $w$, and since $C_i$ is closed, $\tilde f_i(w)\le\tilde f_j(w)$ for all $j$.
This holds for arbitrarily small values of the numbers $\delta_l$, and therefore $f_i(w)\le f_j(w)$ for all $j$: the index $i$ is a correct answer for the original functions.
In (d), a query point is not moved: if it has the same height as an edge at its first coordinate, which includes the case that it coincides with an endpoint of the edge, it lies in the polygon of this edge; otherwise it lies in a polygon if and only if there is an edge below it and the edge directly below it belongs to the lower boundary of its polygon, and then it lies in this polygon, because the polygons are disjoint.
This completes the proof of \cref{prop:envelope2}.

\section{Further Related Work}\label{app:related}

\stepname{Exact algorithms and the role of BCP.}
\Citet{aesw1991} showed that an EMST of $N$ points in $\RR^d$ can be computed in $O(T_d(N,N)\log^dN)$ time, where $T_d(n,m)$ is the time needed for a closest pair between $n$ red and $m$ blue points, and that the logarithmic factor disappears if $T_d(N,N)=\Omega(N^{1+\varepsilon})$ for a fixed $\varepsilon>0$.
Conversely, an EMST contains a closest red--blue pair, so that the two problems are equivalent up to polylogarithmic factors.
\Citet{krznaric1997} showed that no logarithmic factor is needed at all: an EMST can be computed in $O(T_d(n,n))$ time.
For $d\ge4$ they obtained expected time $O(N^{2-2/(\lceil d/2\rceil+1)+\varepsilon})$ for the EMST, and \citet{chanzheng2022} obtained $O(n^{4/3})$ expected time for $d=3$ and $d=4$.
According to \citet{aesw1991}, the bound $O((N\log N)^{1.8})$ of \citet{yao1982} for $d=3$ can be reduced to $O((N\log N)^{1.5})$ with results on Voronoi diagrams.
For a near-linear bound the logarithmic factors of the reduction matter.
For this reason \cref{lem:wspd} produces pairs of linear total size, and for the endpoint test these pairs have to be far apart.

\stepname{From decision to optimization.}
\Citet{chan1999} gave a general randomized technique that reduces certain geometric optimization problems to their decision problems and increases the expected running time by only a constant factor.
The technique calls the decision algorithm with thresholds for which the answer is ``yes'' as well as with thresholds for which it is ``no''.
Our algorithm for the threshold decision is fast only in the second case, and the algorithm of \cref{lem:opt} therefore stops every call of the decision algorithm after a time budget and replaces a call that is stopped by a recursive call.
The budget contains a constant of the analysis, which the algorithm guesses by repeated doubling (\cref{app:opt}).

\stepname{Lower bounds.}
For Hopcroft's problem, which asks whether any of $n$ given points lies on any of $n$ given lines in the plane, \citet{erickson1996} proved a lower bound of $\Omega(n^{4/3})$ for a class of algorithms that he calls partitioning algorithms.
Such an algorithm covers the space by a constant number of regions, determines the points and lines that meet each region, and solves the resulting subproblems recursively.
\Citet{chanzheng2022} solve Hopcroft's problem in $O(n^{4/3})$ time and refer to $n^{4/3}$ as the conjectured lower bound.
\Citet{gantao2015} showed that the decision version of BCP in dimension $d\ge5$ is at least as hard as Hopcroft's problem.
For $d=3$ no such reduction is known; their statement that is quoted in \cref{sec:reductions} expresses a belief and is not a theorem.
\Cref{cor:clustering}(b) shows that the decision version of BCP in $\RR^3$ can be solved faster than this belief suggested.
It has no consequence for Hopcroft's problem.

\stepname{Approximation and practical algorithms.}
A $(1+\varepsilon)$-approximate EMST can be computed in $O(n\log n)$ time for fixed $\varepsilon$ and fixed dimension \citep{callahankosaraju1993,aryamount2016}.
The algorithms that are used in practice for the exact EMST, such as the dual-tree algorithm of \citet{march2010} and the parallel algorithms of \citet{wang2021}, are fast on typical inputs.
\Citet{march2010} bound the running time of their algorithm by an adaptive analysis, that is, in terms of parameters of the input other than its size.
Neither of these works improves the worst-case bounds of \cref{tab:history}.
For DBSCAN in $\RR^3$, \citet{gantao2015} gave an exact algorithm with expected running time $O((n\log n)^{4/3})$, which is based on the algorithm of \citet{aesw1991}.

\end{document}